\PassOptionsToClass{balance=false}{acmart}
\documentclass[sigconf,nonacm]{acmart}

\usepackage{enumitem}
\usepackage{booktabs}
\usepackage{tabularx}
\definecolor{referenceGray}{HTML}{A6A6A6}
\definecolor{referenceOlive}{HTML}{808000}
\definecolor{referenceOrange}{HTML}{E18B24}
\definecolor{referenceBlue}{HTML}{5799CE}
\definecolor{referenceTeal}{HTML}{32A79E}
\definecolor{referenceRed}{HTML}{C94236}
\definecolor{referenceForest}{HTML}{228B22}
\definecolor{referenceRoyal}{HTML}{4169E1}
\definecolor{referenceWarm}{HTML}{FF8C00}
\definecolor{inkGray}{HTML}{292929}
\colorlet{orangeTok}{referenceOrange}
\colorlet{blueTok}{referenceBlue}
\colorlet{greenTok}{referenceTeal}
\colorlet{taskPurple}{referenceRed}
\colorlet{grayTok}{referenceGray}
\colorlet{chosenGreen}{referenceForest}
\colorlet{rejectedRed}{referenceRed}
\usepackage{stfloats}
\usepackage{placeins}
\usepackage{colortbl}
\colorlet{tableHeader}{referenceBlue!15}
\colorlet{methodHighlight}{referenceBlue!11}
\definecolor{gainInk}{HTML}{006C60}
\definecolor{lossInk}{HTML}{A23E1B}
\definecolor{plotGray}{HTML}{4D5C6B}
\definecolor{gridGray}{HTML}{D4DCE2}
\definecolor{tablePositive}{HTML}{006C60}
\newcommand{\gain}[1]{\textcolor{gainInk}{\ensuremath{\uparrow\!#1}}}
\newcommand{\loss}[1]{\textcolor{lossInk}{\ensuremath{\downarrow\!#1}}}
\newcommand{\lowerbetter}[1]{\textcolor{gainInk}{\ensuremath{\downarrow\!#1}}}
\definecolor{tableMethod}{HTML}{164FA3}
\definecolor{tableOrderInk}{HTML}{252525}
\definecolor{tableOrderBg}{HTML}{FAEDDD}
\definecolor{tableClickBg}{HTML}{E2EDF8}
\definecolor{tableHistoryBg}{HTML}{E3F1E8}
\colorlet{tableStripe}{referenceGray!8}
\colorlet{cptBg}{referenceGray!12}
\colorlet{lvaBg}{tableOrderBg}
\colorlet{lvbBg}{tableClickBg}
\colorlet{lvcBg}{tableHistoryBg}
\colorlet{t1Bg}{tableClickBg}
\colorlet{t2Bg}{tableHistoryBg}
\newif\ifextendedstudies
\ifdefined\includeextendedstudies\extendedstudiestrue\else\extendedstudiesfalse\fi
\usepackage{amsmath}
\usepackage{graphicx}
\usepackage{subcaption}
\usepackage{multirow}
\usepackage{mathtools}
\usepackage{dsfont}

\DeclareMathOperator*{\argmax}{arg\,max}
\newcommand{\ind}{\mathds{1}}                 

\usepackage{algorithm}
\usepackage{algpseudocode}
\usepackage{pgfplots}
\pgfplotsset{compat=1.18}
\usepgfplotslibrary{groupplots}

\usetikzlibrary{arrows.meta,positioning,fit,calc,backgrounds,shapes.geometric}

\setcopyright{none}
\makeatletter
\renewcommand{\@mkauthors@iii}{%
  \let\and\relax
  \def\@author##1{\def\currentname{##1}}%
  \def\email##1##2{%
    \parbox[t]{\dimexpr\textwidth/\num@authors\relax}{\centering
      {\@authorfont\currentname\par}%
      \small\href{mailto:##2}{##2}\par}}%
  \def\affiliation##1##2{\par\smallskip{\large\normalfont ##2\par}}%
  \global\setbox\mktitle@bx=\vbox{%
    \unvbox\mktitle@bx\par\medskip
    \centering\noindent\addresses\par\bigskip}}
\makeatother

\begin{document}
\raggedbottom

\title[ColdCast: Operating an Audience Index for Commerce Videos]{ColdCast: Building and Operating a Generative Audience Index for Cold-Start Commerce Videos}
\author{Ling Li}
\email{liling.25@bytedance.com}
\author{Liu Chenxu}
\email{liuchenxu.123@bytedance.com}
\author{Chi Zhang}
\email{czhang.95@bytedance.com}
\author{Yusi Zhang}
\email{zhangyusi.rex@bytedance.com}
\affiliation{\institution{ByteDance}}
\renewcommand{\shortauthors}{Ling Li et al.}

\begin{abstract}
A new commerce video needs an audience before it can collect feedback. We present \textsc{ColdCast}, a deployed
system that predicts audiences from video transcripts, product details
and any early interactions. A language model generates audience codes
for a requested behaviour. We invert these predictions hourly so
requests can retrieve videos without running the model.
We replay the first prediction for 7,235 videos with no recorded
feedback at entry. Under immediate indexing, the share of videos
matching an audience that later clicked rose from $0.51\%$ with a
two-tower model to $0.78\%$ with \textsc{ColdCast}.
Across the full test set, the generator leads by $0.443$ percentage
points in click recall at equal storage. Matching list lengths by
audience and hour reduces this lead to $0.210$ points. In a replay
of one million inputs with immediate indexing, losses on competing
videos offset
$71\%$ of the gain at a limit of five videos per audience and $31\%$
at a limit of 70.
A separate 20-day two-sided experiment evaluated the full channel,
including two vector routes. The seven-day share of videos with a
sale rose $2.40\%$. Gross merchandise value per user rose $6.25\%$
in initial distribution and fell $0.57\%$ across recommended commerce
videos.
\end{abstract}


\maketitle

\section{Introduction}
\label{sec:intro}
Industrial recommenders typically retrieve items for a user
request~\cite{covington2016youtube,zhu2018tdm}. In short-video
commerce, the platform must also find an audience for each
new video. Those first impressions give creators a chance to
make a sale and provide feedback for later recommendations.

In our sample, most of the new videos had no recorded feedback
at entry. Their content can nevertheless suggest several
audiences. In Figure~\ref{fig:pipeline}, the description “The final
click felt amazing” and the product title “3D Puzzle Vase”
together suggest an appeal to puzzle enthusiasts as well as
shoppers looking for home decor. A retrieval system must
translate these cues into groups of viewers it can reach.

\input{sections/fig_pipeline}
We formulate this task as \emph{generative audience retrieval}.
TIGER predicts item codes from a user's history~\cite{rajput2023tiger}.
\textsc{ColdCast} reverses this mapping by predicting audience
codes from a video. We quantise behavioural embeddings into three-token
user semantic identifiers (USIDs) and fine-tune a language
model to generate these codes from transcripts, product
metadata, video descriptions and any early interactions.
Each hour, we index videos by their predicted USIDs so that
a request needs only a lookup in the direct index.

Videos targeting the same audience compete for limited
space in its list. Even at equal storage, two models can
return different numbers of candidates to the same user.
Higher recall may therefore reflect better targeting, a
longer list or both.

We make three contributions.
\begin{itemize}[leftmargin=1.3em,topsep=3pt,itemsep=2pt,parsep=0pt]
\item \textbf{Audience generation.} We deploy a model that
predicts audiences for clicks, carts and orders from a shared
video context. For 7,235 videos without feedback, we evaluate
the initial prediction until the next recorded update or
24 hours, whichever comes first.
\item \textbf{Index competition.} We match list lengths by
audience and hour. In a million-input replay, we switch
predictors for a subset of videos and quantify how much
of their gain is offset by losses on competing videos.
\item \textbf{Deployment.} We independently randomise users
and creators in a 20-day experiment to evaluate direct
lookup and two vector retrieval routes jointly.
\end{itemize}

The share of videos with a sale within seven days rose
$2.40\%$ relative to control, while gross merchandise value
per user fell $0.57\%$ across recommended commerce videos.
Helping more videos find buyers need not increase spending
per user.

\section{Related Work}
\label{sec:related}

\paragraph{Industrial retrieval.}
Industrial systems separate retrieval from ranking~\cite{covington2016youtube} and can organise the search
space as a tree~\cite{zhu2018tdm}. Sequential models such as
SASRec, BERT4Rec and HSTU use interaction histories to
represent user interests~\cite{kang2018sasrec,sun2019bert4rec,zhai2024hstu}.
\textsc{ColdCast} complements these approaches by identifying
potential audiences before a request arrives.

\paragraph{Generative retrieval and identifiers.}
DSI generates document identifiers~\cite{tay2022dsi}. TIGER generates semantic
item codes~\cite{rajput2023tiger}. VQ-VAE and residual quantisation underpin
discrete representations~\cite{oord2017vqvae,lee2022rqvae}. Indexing studies,
LC-Rec, and LETTER align codes with recommendation signals~\cite{hua2023indexing,zheng2023lcrec,wang2024letter}.
P5 uses task prompts~\cite{geng2022p5}, and PinRec conditions generation on
outcomes~\cite{botta2025pinrec}. OneRec and OneRec-V2 scale generative
recommendation~\cite{onerec2025,onerecv22025}. OneTrans-V2 and UniSGR connect
generation with ranking~\cite{cao2026onetransv2,sun2026unisgr}.
\textsc{ColdCast} generates behavioural audience codes from videos
and inverts these associations for user-side lookup.

\paragraph{Content-based cold start.}
VBPR uses visual features~\cite{he2016vbpr}. DropoutNet handles missing
preferences~\cite{volkovs2017dropoutnet}. Meta-learning, embedding adaptation,
and conditional generation address limited interaction evidence~\cite{lee2019melu,zhu2021mwuf,zhao2022cvar}.
Recformer learns from item text~\cite{li2023recformer}, while CLIP aligns
images and text~\cite{radford2021clip}. We adapt a generative model to connect content
understanding with a behavioural audience index.

\paragraph{Audience targeting.}
Look-alike methods expand an initial audience~\cite{liu2019ralm}. ColdLLM filters
users and simulates cold-item interactions~\cite{huang2025coldllm}.
GenAIR represents items through generated audience archetypes~\cite{li2026archetype}.
\textsc{ColdCast} maps new-video content directly to existing audience cells
without seed interactions.

We hold the audience vocabulary and input videos fixed to
measure how competition for index space and limited read
depth affect retrieval.

\section{Problem Formulation}
\label{sec:task}

\paragraph{Audience space.}
\label{sec:usid}
Each user $u\in\mathcal U$ has a behavioural embedding $\mathbf e_u\in\mathbb R^{64}$.
A fixed quantiser $\Phi$ maps this embedding to a user semantic identifier (USID),
$s_u=\Phi(\mathbf e_u)=(a,b,c)$. Users sharing an identifier form an audience cell in
\begin{equation}
\mathcal S=[N_1]\times[N_2]\times[N_3],\qquad |\mathcal S|=262{,}144,
\end{equation}
where $[N]=\{1,\ldots,N\}$. Every video uses the same vocabulary of behavioural groups.

\paragraph{Content and targets.}
Let $x_v$ contain the text and product metadata in
\S\ref{sec:inputs}, with optional keyframes for multimodal baselines.
Let $\mathcal E_v$ contain the video's logged click, cart, and order events within its
cold-start observation window. Projecting their users into $\mathcal S$ gives
\begin{equation}
\label{eq:target}
Y_v=\{\Phi(\mathbf e_u):(u,\alpha,t)\in\mathcal E_v\}.
\end{equation}
For behaviour $\kappa\in\{\mathrm{ord},\mathrm{clk}\}$, $Y_v^\kappa$ retains audiences with
order events or click/cart events, respectively. Target sets have no prescribed sequence and may overlap. An audience observed under both behaviours contributes to both targets. Training selects a
bounded number of targets from this logged pool (\S\ref{sec:sft}).
The three-prompt replay adds a dedicated cart prompt while
retaining carts in the click target.

\paragraph{Available information.}
We distinguish two input settings. \textsc{Type1} uses content alone, $z_v=x_v$, and applies
before any interaction with the video is observed. \textsc{Type2} uses content and prior
interactions, $z_v=(x_v,H_v)$, to predict audiences in a subsequent window. Both settings support behaviour conditioning during cold start.

\paragraph{Prediction task.}
Given $z_v$ and a requested behaviour, the model generates a set
$\hat Y_v^\kappa\subseteq\mathcal S$, by scoring the coordinates of each identifier autoregressively
\begin{equation}
\label{eq:task_conditional}
p_\theta(s\mid z_v,\kappa)
=\prod_{\ell=1}^{3}p_\theta(s_\ell\mid z_v,\kappa,s_{<\ell}),
\end{equation}
and retrieves the highest-scoring valid identifiers returned by beam search. Autoregression
orders coordinates within one identifier. We train separate branches for different audience targets, so the targets need no ordering.

\section{The ColdCast Framework}
\label{sec:arch}

The generator returns ranked USIDs. The serving system can
use any predictor that satisfies the same interface.
\subsection{Source Data and Model Inputs}
\label{sec:inputs}

\paragraph{Text inputs.}
The deployed Qwen3-VL-2B backbone~\cite{qwen2025qwen3vl} reads transcripts,
video descriptions and the first linked product's title, brand, category,
price, anchor title, description and SKU attributes. Field markers distinguish
these inputs. We dropped frames from the serving path because visual processing
limited batch throughput.

\subsection{Hierarchical Audience Representation}
\label{sec:tokenization}

User embeddings
are learned from co-engagement, ZCA-whitened, and $\ell_2$-normalised. Three residual $k$-means stages select the closest
centroid by cosine similarity and subtract its projection.
With $(128,64,32)$ centroids, $224$ coordinate tokens represent
$262{,}144$ cells. We add $15$ structural tokens including
\texttt{[ORDER]} and \texttt{[CLICK]}. The codebook stays fixed
across videos. Appendix~\ref{app:detail} shows the construction (Figure~\ref{fig:quantizer}).

\subsection{Audience Generation and Serving}
\label{sec:serving}
\label{sec:inference}
\label{app:deployment}

\paragraph{Asynchronous generation.}
\textsc{ColdCast} processes new videos and candidates with qualifying interactions hourly.
Type1 uses content alone. Type2 adds time-ordered click, cart, and order histories.
Behaviour-conditioned decoding assigns each video an audience set
$S_{v,\kappa}^{(K_\kappa)}$, with a separate retention budget for each enabled action $\kappa$.

\paragraph{Task selection at inference.}
The caller appends the requested task token after the assistant
prefix. For example, given the puzzle vase in Figure~\ref{fig:pipeline},
\texttt{[ORDER]} asks for likely buyers. Beam search produces
candidate triples $(a,b,c)$, each identifying one audience.
A separate call with \texttt{[CLICK]} uses the same video context.
If both calls return the same code, the video can appear in
both action lists. The two-task validation model groups carts
with clicks. The three-task replay models add \texttt{[CART]}
and keep carts in the click target.

\paragraph{Action-keyed retrieval.}
The shared USID space connects video-side predictions to user-side lookup
(Figure~\ref{fig:serving}). Each action has a posting list
\begin{equation}
\label{eq:index}
\mathcal I_\kappa(s)=\{(v,w_{v,s,\kappa}):s\in S_{v,\kappa}^{(K_\kappa)}\}.
\end{equation}
A request looks up the user's code $s_u$ across enabled actions and combines the lists
with action-specific weights. Impression filtering and applicable group filters restrict
the resulting candidate pool $\mathcal R_u$.

\paragraph{Hourly index maintenance.}
The deployment design prioritises each video's latest batch.
Older predictions for different cells can fill remaining space.
For a repeated video--cell pair, only the newest copy survives
within an action. Lists sort first by batch layer, then by
predicted rank and score. Our primary replay keeps the latest batch and tests
older predictions in \S\ref{sec:lag}.

\paragraph{Production estimates.}
Operators estimate about two hours from publication to first searchable
posting, including the batch wait, input assembly, decoding and index
publication.

\paragraph{Feedback availability at entry.}
We sampled inputs by hash before filtering on subsequent actions.
Updates comprised $84.73\%$ of inputs and new arrivals accounted
for $15.27\%$. Among new arrivals, $74.61\%$ had neither a
recorded history nor a positive action count. The remaining
$25.39\%$ already had feedback. We therefore report results
separately for videos with no feedback at entry.

\section{Audience-Oriented Training}
\label{sec:training_pipeline}

\textsc{ColdCast} first learns to represent audience codes. Supervised fine-tuning
(SFT) then maps video content and feedback to those codes.

\subsection{Stage 1: Continued Pre-Training}
\label{sec:backbone}
\label{sec:cpt}
The quantiser assigns each user a code. The language model must
learn to read and predict the tokens that represent it.
We adapt the Qwen3-VL backbone. The main experiments use its $2$B model with text-only
inputs (including ASR transcripts) and tied input/output embeddings. Multimodal reference
models additionally encode video keyframes. Continued pre-training (CPT) initialises the new
code representations using user profiles and behavioural text. We update only the new embedding and output rows.
The transformer and original vocabulary remain fixed during
this stage. Cross-entropy applies only at the three code positions. Forward templates condition the
identifier on profile text. In reverse templates the code precedes the profile,
so the model sees only the template when predicting the code.

\subsection{Stage 2: Behaviour-Conditioned SFT}
\label{sec:training}
\label{sec:sft}

\begin{figure*}[t]
\centering
\resizebox{\textwidth}{!}{%
\begin{tikzpicture}[
 font=\fontsize{8}{9}\selectfont\sffamily,
 ar/.style={-{Stealth[length=1.35mm]},draw=black!50,line width=.55pt},
 note/.style={align=center,text=black!85,font=\fontsize{8}{9}\selectfont\sffamily},
 title/.style={anchor=west,font=\fontsize{9}{10}\selectfont\sffamily\bfseries},
 code/.style={draw=#1,fill=#1!12,rounded corners=1pt,minimum width=.56cm,
              minimum height=.36cm,inner sep=1pt,line width=.55pt}]
\draw[black!16,line width=.4pt] (8.00,.10) -- (8.00,5.27);
\draw[black!16,line width=.4pt] (.08,2.84) -- (15.70,2.84);
\node[title] at (.08,5.55) {(a) Preserve overlapping behaviours};
\node[title] at (8.40,5.55) {(b) Expand independent target branches};
\draw[black!16,line width=.4pt] (.08,5.27) -- (7.62,5.27);
\draw[black!16,line width=.4pt] (8.40,5.27) -- (15.70,5.27);

\foreach \xx/\txt/\co in {1.10/Click/blueTok,2.05/Cart/greenTok,3.00/Order/taskPurple}{
 \node[note,text=\co!70!black] at (\xx,4.99) {\txt};}
\fill[blueTok!7,rounded corners=2pt] (.15,4.26) rectangle (3.41,4.78);
\foreach \yy/\id in {4.52/D,3.92/E,3.32/F}{
 \node[note] at (.40,\yy) {$s_{\id}$};
 \foreach \xx in {1.10,2.05,3.00}{
  \draw[black!18,fill=white,rounded corners=1pt] (\xx-.28,\yy-.21) rectangle (\xx+.28,\yy+.21);}}
\foreach \xx/\yy/\co in {1.10/4.52/blueTok,2.05/4.52/greenTok,3.00/4.52/taskPurple,1.10/3.92/blueTok,2.05/3.32/greenTok}{
 \fill[\co] (\xx,\yy) circle (.12);}
\foreach \xx/\yy in {2.05/3.92,3.00/3.92,1.10/3.32,3.00/3.32}{
 \draw[black!28] (\xx-.07,\yy) -- (\xx+.07,\yy);}
\draw[ar] (3.58,4.04) -- (4.15,4.04);
\node[note] at (5.85,4.54) {$Y^{\mathrm{ord}}=\{s_D\}$};
\node[note] at (5.85,3.92) {$Y^{\mathrm{clk}}=\{s_D,s_E,s_F\}$};
\draw[greenTok,fill=greenTok!7,rounded corners=2pt] (4.45,3.07) rectangle (7.30,3.51);
\node[note] at (5.87,3.29) {$s_D\in Y^{\mathrm{ord}}\cap Y^{\mathrm{clk}}$};

\node[note] at (9.46,4.99) {prefix};
\node[note] at (10.74,4.99) {task};
\node[note] at (13.00,4.99) {audience code};
\draw[draw=greenTok,fill=greenTok!10,rounded corners=2pt] (8.43,3.02) rectangle (8.86,4.79);
\node[note,rotate=90] at (8.65,3.90) {shared $z_v$};
\foreach \j/\yy/\task/\id/\co in {1/4.52/ORDER/D/taskPurple,2/4.04/CLICK/D/blueTok,3/3.56/CLICK/E/blueTok,4/3.08/CLICK/F/blueTok}{
 \fill[\co!4,rounded corners=1.5pt] (9.04,\yy-.21) rectangle (15.63,\yy+.21);
 \node[code=grayTok,minimum width=.70cm] (pre\j) at (9.46,\yy) {asst.};
 \node[code=\co,minimum width=1.15cm] (task\j) at (10.74,\yy) {\texttt{\task}};
 \node[code=orangeTok] (aa\j) at (12.00,\yy) {$a_{\id}$};
 \node[code=blueTok] (bb\j) at (13.00,\yy) {$b_{\id}$};
 \node[code=greenTok] (cc\j) at (14.00,\yy) {$c_{\id}$};
 \node[note] at (15.05,\yy) {$B_{\j}$};
 \draw[ar] (8.86,\yy) -- (pre\j.west);
 \draw[ar] (pre\j.east) -- (task\j.west);
 \draw[ar] (task\j.east) -- (aa\j.west);
 \draw[ar] (aa\j.east) -- (bb\j.west);
 \draw[ar] (bb\j.east) -- (cc\j.west);}
\foreach \yy in {4.52,4.04}{
 \draw[greenTok,densely dashed,rounded corners=1pt,line width=.6pt]
 (11.64,\yy-.21) rectangle (14.36,\yy+.21);}

\node[title] at (.08,2.57) {(c) Share context; isolate branches};
\begin{axis}[
 at={(0.73cm,.34cm)},anchor=south west,width=1.95cm,height=1.95cm,scale only axis,
 xmin=-.5,xmax=32.5,ymin=-.5,ymax=32.5,enlargelimits=false,axis on top,
 xtick={2,8,15,22,29},xticklabels={$z$,1,2,3,4},
 ytick={30,24,17,10,3},yticklabels={$z$,1,2,3,4},
 tick label style={font=\fontsize{8}{9}\selectfont\sffamily},tick style={draw=none},
 axis line style={black!40,line width=.4pt},
 colormap={maske}{color=(white) color=(blueTok)},point meta min=0,point meta max=1]
 \addplot[matrix plot*,mesh/cols=33,point meta=explicit]
 table[x=i,y=j,meta=v]{figures/mask_example_prefixshare.dat};
 \draw[black!22,line width=.3pt] (axis cs:4.5,-.5) -- (axis cs:4.5,32.5);
 \draw[black!22,line width=.3pt] (axis cs:11.5,-.5) -- (axis cs:11.5,32.5);
 \draw[black!22,line width=.3pt] (axis cs:18.5,-.5) -- (axis cs:18.5,32.5);
 \draw[black!22,line width=.3pt] (axis cs:25.5,-.5) -- (axis cs:25.5,32.5);
 \draw[black!22,line width=.3pt] (axis cs:-.5,6.5) -- (axis cs:32.5,6.5);
 \draw[black!22,line width=.3pt] (axis cs:-.5,13.5) -- (axis cs:32.5,13.5);
 \draw[black!22,line width=.3pt] (axis cs:-.5,20.5) -- (axis cs:32.5,20.5);
 \draw[black!22,line width=.3pt] (axis cs:-.5,27.5) -- (axis cs:32.5,27.5);
 \draw[greenTok,line width=.8pt] (axis cs:-.5,-.5) rectangle (axis cs:4.5,32.5);
\end{axis}
\node[note,anchor=west] at (3.28,2.13) {$B_j\rightarrow z_v,\ B_j^{\le t}\qquad B_j\nrightarrow B_{k\ne j}$};
\node[note,anchor=west] at (3.28,1.55) {Reset positions: $L,\ldots,L+6$};
\node[note,anchor=west] at (3.28,.99) {Packed length: $L+7m$};
\fill[blueTok] (3.30,.39) rectangle (3.49,.58);
\node[note,anchor=west] at (3.57,.49) {visible};
\draw[black!25,fill=white] (5.27,.39) rectangle (5.46,.58);
\node[note,anchor=west] at (5.54,.49) {masked};

\node[title] at (8.40,2.57) {(d) Reference target multiplicity};
\begin{axis}[
 at={(9.18cm,.36cm)},anchor=south west,width=6.18cm,height=1.78cm,scale only axis,
 ybar,bar width=15pt,symbolic x coords={{1},{2-4},{5-9},{10}},
 xtick=data,xticklabels={1,2--4,5--9,10},ymin=0,ymax=45,
 ytick={0,20,40},yticklabels={0,20,40},ylabel={share (\%)},
 ylabel style={font=\fontsize{8}{9}\selectfont\sffamily},
 tick label style={font=\fontsize{8}{9}\selectfont\sffamily},tick style={black!35,line width=.35pt},
 axis line style={black!40,line width=.4pt},axis x line*=bottom,axis y line*=left,
 ymajorgrids=true,grid style={black!12,line width=.3pt},enlarge x limits=.19,clip=false,
 nodes near coords={\pgfmathprintnumber[fixed,precision=1,zerofill]{\pgfplotspointmeta}},
 every node near coord/.append style={font=\fontsize{8}{9}\selectfont\sffamily,text=black!80}]
 \addplot[fill=blueTok!85,draw=blueTok,line width=.3pt]
 table[x=bucket,y expr=100*\thisrow{share}]{figures/m_dist.dat};
\end{axis}
\node[note] at (12.27,-.34) {Targets per video};
\end{tikzpicture}}
\caption{\textbf{ColdCast: behaviour-conditioned multi-target learning.}
(a,b) Synthetic audiences yield four branches while preserving $s_D$ in both tasks.
Each branch contains three assistant-prefix tokens, one task token, and three code tokens;
$L$ denotes context length. (c) Code-exported mask with $L=5$ and four branches.
(d) Original reference corpus: mean $5.2$ targets; $23.8\%$ reach its top-$10$ cap.}
\label{fig:arch}
\label{fig:mask}
\Description{Four aligned panels show a synthetic behaviour-membership matrix, four audience-prediction branches, the code-exported branch-isolated attention mask with position resets, and the original reference-corpus target-count histogram.}
\end{figure*}
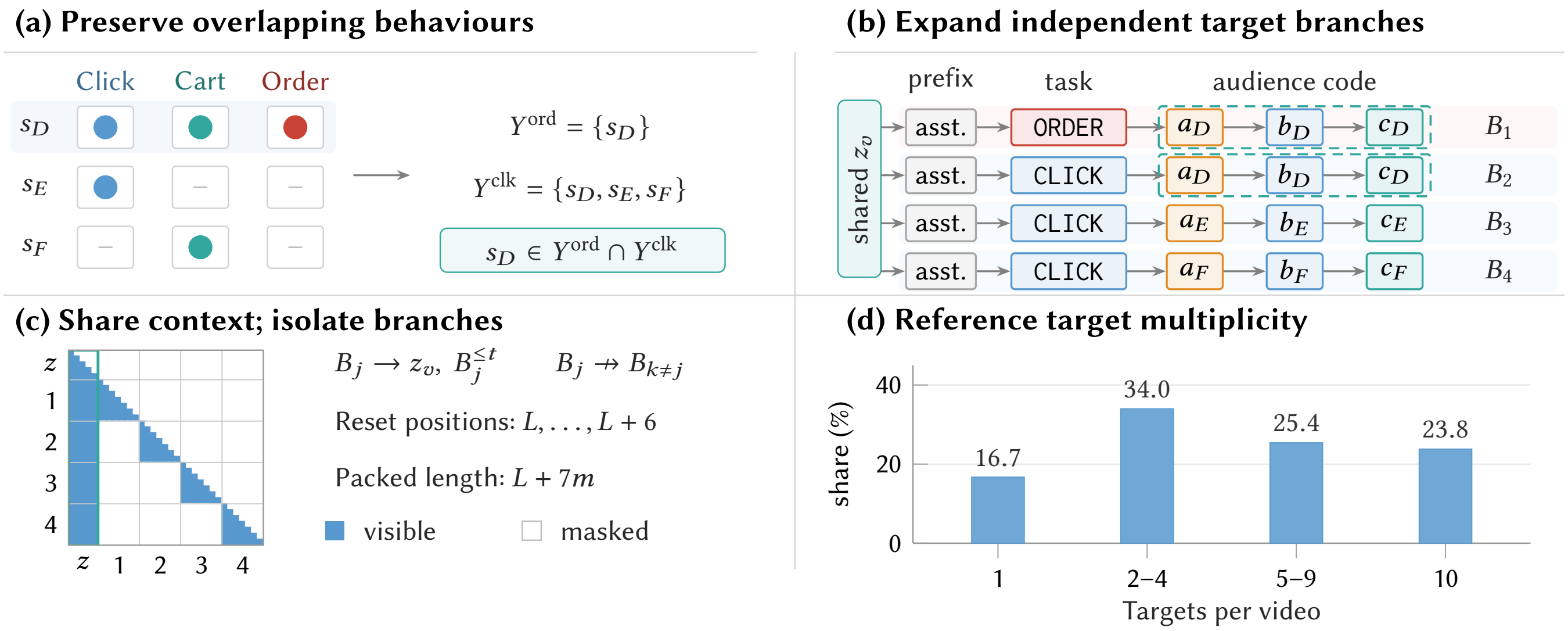

We give each audience one branch for each relevant behaviour
(Figure~\ref{fig:arch}). A purchase and a click by members
of the same cell thus supervise both prompts. For example,
$s_D$ in Figure~\ref{fig:arch} supplies both an order target
and a click target. The four branches share one video context,
saving $3L$ input positions for a context of length $L$
compared with encoding the video separately for each branch.

\label{sec:task_token}
\paragraph{Sharing context and isolating targets.}
We encode the context once. Each branch attends to it and its own
causal prefix, with positions restarting after the context
(Figure~\ref{fig:mask}c). Changing one branch left all other logits
unchanged in a deterministic check. We weight each code token by
$n_v^{-1/2}$ for $n_v$ original targets, and the behaviour token
by half as much. At most 16 targets yield 32 branches. The natural
recipe preserves the observed label mix. Appendix~\ref{app:loss}
details the mask and objective.

\paragraph{Input settings.}
Type1 uses content alone. Type2 adds history to predict a later window. We use the first three coordinates of the five-level source SID as the
model USID. To discourage copying, the builder removes a history event if
a selected target shares all five coordinates within the following hour.
It then samples the remaining history.
This offline filter uses future labels. Even with identical processed histories
across models, missing events may carry information. Type1 is unaffected. Production uses only past
events and refreshes histories hourly (\S\ref{sec:serving}).

\section{Offline Evaluation}
\label{sec:exp}
\subsection{Evaluation Design}
\begin{table}[!ht]
\centering\small
\caption{\textbf{Validation Recall@10 (\%).} The panel covers
16,226 videos. Click includes cart events. Neural baselines
average three seeds. Table~\ref{tab:shared_panel} gives all metrics.}
\label{tab:validation_summary}
\begin{tabular*}{\columnwidth}{@{\extracolsep{\fill}}lrrrr@{}}
\toprule
 & \multicolumn{2}{c}{Content only} & \multicolumn{2}{c}{With history}\\
\cmidrule(lr){2-3}\cmidrule(l){4-5}
\rowcolor{tableHeader}Model & Order & Click & Order & Click\\
\midrule
BM25 voting & 3.32 & 3.29 & 2.60 & 4.35\\
fastText-style & 5.59 & 4.43 & 6.94 & 6.18\\
DCN-V2 & 5.22 & 4.33 & 7.13 & 6.10\\
Hierarchical MLP & 5.39 & 4.45 & 7.16 & 6.26\\
DSSM & 5.83 & 4.25 & 7.16 & 6.19\\
\rowcolor{methodHighlight}\textbf{ColdCast} & \textbf{7.04} & \textbf{5.53} & \textbf{12.05} & \textbf{7.40}\\
$\Delta$ vs.\ DSSM (pp) & \gain{1.21} & \gain{1.29} & \gain{4.89} & \gain{1.21}\\
\bottomrule
\end{tabular*}
\end{table}

We first measure how well each model recovers the labelled
audiences for a given prompt. We then replay hourly indexing
to determine which videos remain retrievable under competition.
Videos with no subsequent interaction on record also compete
for space in the index.

\paragraph{Validation results.}
Table~\ref{tab:validation_summary} compares models trained on
34.65M examples from 32.58M videos. With content alone,
ColdCast improves order Recall@10 over DSSM by $1.21$
percentage points (pp), although DSSM leads on order Hit@1
($3.36\%$ versus $3.26\%$). With history, order recall rises
from $7.16\%$ to $12.05\%$. Removing history from the same
prompts in a separate constrained decoding test reduces order
recall by $4.14$ pp ($[3.03,5.27]$).

The validation results mainly concern new videos of familiar
products. Both models miss all seven content-only order examples
for unseen products. Further, future-dependent filtering changes
about half of the order histories (Appendix~\ref{app:legacy}).
The replay therefore uses histories recorded at prediction time.

\label{sec:probe}
\paragraph{Cost of predicting ten codes.}
At batch size 16 on the same hardware and prompts,
constrained beam ten takes $33.4\times$ as long as DSSM,
including input preparation for both models.
Loading and warmup are excluded. Production runs asynchronously
with different batching and prefix constraints.

\subsection{Index Capacity and Video Coverage}
\label{sec:full}
\begin{table}[ht]
\centering\small
\caption{\textbf{All test inputs compete.} Next-hour click recall
(\%) and Copy5 minus DSSM (pp) in each time window.}
\label{tab:all}
\begin{tabular*}{\columnwidth}{@{\extracolsep{\fill}}lrrrrr@{}}
\toprule
\rowcolor{tableHeader}& \multicolumn{2}{c}{168 hours} & \multicolumn{3}{c}{Gap by window (hours)}\\
Rule & DSSM & Copy5 & All & First 120 & Last 48\\
\midrule
No cap & 5.52 & 4.94 & $-0.58$ & $-0.59$ & $-0.56$\\
\rowcolor{methodHighlight}Cap five & 1.64 & 1.90 & $+0.25$ & $+0.25$ & $+0.25$\\
Equal, uniform & 1.61 & 0.96 & $-0.65$ & $-0.66$ & $-0.62$\\
Equal, newest & 1.63 & 1.36 & $-0.27$ & $-0.28$ & $-0.25$\\
Equal, rank & 1.63 & 0.75 & $-0.88$ & $-0.90$ & $-0.84$\\
\bottomrule
\end{tabular*}
\end{table}

Consider a low-cost alternative to generation. Copy5 promotes
up to five recent distinct cells and fills the other slots from a
two-tower scorer (DSSM, \S\ref{sec:main}). Both methods write
ten distinct cells per video. We freeze three DSSM checkpoints,
build an index per seed and average the resulting metrics.

\paragraph{Index before selecting outcomes.}
From one million sampled input records, a video hash assigns
79,679 records from 65,177 videos to test, including
records with no observed follow-up click. Each hour we retain
each video's latest batch within 24 hours. The reference
replay assumes immediate publication. Section~\ref{sec:lag}
introduces delay. Within a cell we
prefer newer batches, then better predicted ranks, then lower
video IDs. Only after trimming do we score the fraction of
each video's distinct next-hour clicking cells that retain it.
We average over 335,090 video-hours with observed clicks in 168
hours. Paired 95\% intervals cluster by video with competitors fixed.
Labels reflect historical exposure and incomplete follow-up.

\paragraph{Ranking reversal at equal storage.}
With a five-video cap per cell, Copy5 retains $1.94$ times
as many postings as DSSM and leads by $0.25$ percentage points
(pp, $[0.22,0.29]$). We then give every index the smallest of
the six hourly budgets. We sample uniformly in expectation,
or sort by freshness then rank or by rank then freshness.
Video ID breaks ties. At equal storage Copy5 trails by $0.27$ pp
with newest first ($[-0.30,-0.24]$). The reversal holds under
both other rules and in the final 48 hours (Table~\ref{tab:all}).

\begin{table}[!t]
\centering\small
\caption{\textbf{Video coverage at equal storage.} Each rule spends
the same hourly budget after cap five. Coverage is the share of
all active video-hours retaining any posting. Recall scores
335,090 with clicks. All values are percentages.}
\label{tab:reach}
\begin{tabular*}{\columnwidth}{@{\extracolsep{\fill}}lrrrr@{}}
\toprule
\rowcolor{tableHeader}&\multicolumn{2}{c}{DSSM}&\multicolumn{2}{c}{Copy5}\\
Priority & Coverage & Recall & Coverage & Recall\\
\midrule
Newest & 63.64 & 1.63 & 39.27 & 1.36\\
Rank & 64.41 & 1.63 & 88.10 & 0.75\\
Round robin & 65.50 & 1.62 & 91.63 & 0.72\\
\rowcolor{methodHighlight}Protect first & 65.50 & 1.63 & 91.63 & 1.23\\
\bottomrule
\end{tabular*}
\end{table}

\paragraph{Minimum video coverage.}
Call a video searchable if any posting survives. For Copy5,
newest-first trimming retains $39.27\%$ of videos. To improve
coverage, protect the first posting of every retained video.
Replace the lowest-priority unprotected posting with the
best posting of an uncovered video. Each swap adds one video,
so increasing coverage from $D$ to $F$ videos takes exactly
$F-D$ swaps whenever feasible. Reaching $60\%$ costs $8.75\%$
of slots and $0.03$ pp in recall. Protecting all feasible videos
gives $91.63\%$ coverage at $1.23\%$ recall versus $0.72\%$
for round robin (Table~\ref{tab:reach}).

\subsection{Generative Retrieval under Index Competition}
\label{sec:snapshots}
\begin{table}[!t]
\centering\small
\caption{\textbf{All 79,679 inputs, same storage.} Newest first at cap five.
Calls and coverage are percentages of inputs sent to a generator
and active video-hours retaining a posting, respectively. Click
and order are next-hour cell recall (\%) through the click
index. Hits count video-hours with a recovered click cell per
1,000 active video-hours, including those with no observed clicks.}
\label{tab:joint}
\begin{tabular*}{\columnwidth}{@{\extracolsep{\fill}}lrrrrr@{}}
\toprule
\rowcolor{tableHeader}Policy & Calls & Coverage & Click & Order & Hits\\
\midrule
DSSM & 0.0 & 63.64 & 1.63 & 1.45 & 10.11\\
Copy5 & 0.0 & 39.27 & 1.36 & 1.55 & 8.18\\
Base & 100.0 & 51.50 & 2.07 & 1.81 & 12.60\\
\rowcolor{methodHighlight}Adapted & 100.0 & 48.34 & 2.61 & 2.49 & 15.36\\
\midrule
Hash & 24.9 & 53.13 & 1.92 & 1.80 & 11.70\\
Short & 24.9 & 56.50 & 1.61 & 1.56 & 9.87\\
Long & 24.9 & 51.62 & 2.35 & 2.12 & 14.92\\
\bottomrule
\end{tabular*}
\end{table}

We rebuild the direct click index for all 79,679 inputs
(Table~\ref{tab:joint}). Test videos occur in neither natural
training nor adaptation training or validation. The three-prompt
2B Base checkpoint predates the replay window.
Adapted adds one epoch on 900,000
examples from other videos in the replay period. Free beam 20
returns a valid list for every input. All 17 indexes share the
hourly budget of Table~\ref{tab:all}. We trim newest first.

\begin{figure}[!t]
\centering
\begin{tikzpicture}[x=.91cm,y=1.84cm,font=\footnotesize\sffamily,every node/.style={inner sep=1pt}]
\node[anchor=west,font=\bfseries\footnotesize\sffamily] at (.02,1.58) {Click recall over DSSM (pp)};
\fill[tableMethod] (5,1.58) circle(2pt);
\node[right] at (5.1,1.58) {Base};
\fill[gainInk] (6.44,1.58) ++(-2pt,-2pt) rectangle ++(4pt,4pt);
\node[right] at (6.54,1.58) {Adapted};
\foreach \v in {0,.4,.8,1.2}{
\draw[gridGray] (.75,\v)--(7.85,\v);
\node[left] at (.75,\v) {$\v$};}
\foreach \i/\a/\b/\c/\d/\e/\f in {
1/0.4706/0.3694/0.5719/1.1526/1.0241/1.2810,
2/0.3916/0.3109/0.4722/0.9271/0.8249/1.0292,
3/0.4967/0.4083/0.5851/1.0336/0.9220/1.1453,
4/0.4643/0.3785/0.5502/1.0397/0.9312/1.1482,
5/0.4975/0.4082/0.5868/0.9755/0.8681/1.0828,
6/0.4559/0.3604/0.5514/0.9420/0.8202/1.0637,
7/0.3245/0.2366/0.4125/0.8012/0.6950/0.9073}{
\node[below] at (\i+.3,-.03) {\i};
\draw[tableMethod,|-|,thick] (\i+.16,\b)--(\i+.16,\c);
\fill[tableMethod] (\i+.16,\a) circle(2.1pt);
\draw[gainInk,|-|,thick] (\i+.44,\e)--(\i+.44,\f);
\fill[gainInk] (\i+.44,\d) ++(-2pt,-2pt) rectangle ++(4pt,4pt);}
\end{tikzpicture}
\caption{\textbf{Seven consecutive 24-hour blocks.} Gains over
DSSM at equal storage, with pointwise 95\% paired intervals.
Base predates all seven blocks. Adapted trained on other videos
during the same period.}
\Description{Base leads in every block. Its smallest gain is 0.32 percentage points in block seven. Adapted gains range from 0.80 to 1.15 points.}
\label{fig:days}
\end{figure}
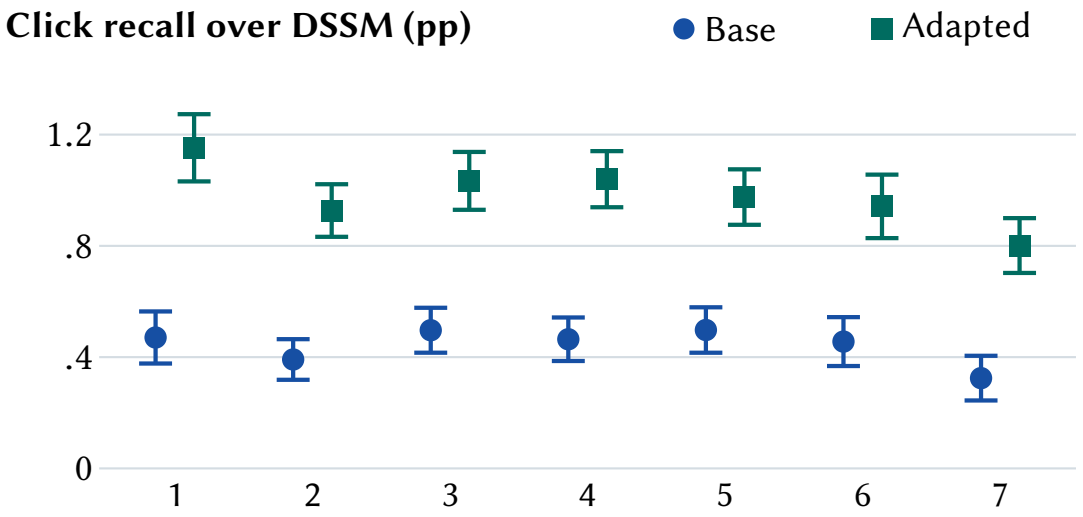
\paragraph{Out-of-time comparison.}
Base is our primary comparison because the checkpoint predates
the evaluation window. It recovers $2.07\%$ versus $1.63\%$ for
DSSM ($+0.44$ pp, $[0.41,0.48]$). Adapted gains
$0.98$ pp ($[0.94,1.02]$), including $0.36$ pp
($[0.26,0.46]$) on 16,714 video-hours with empty history.
Across seven 24-hour blocks, Base gains $0.32$ to $0.50$ pp
and Adapted gains $0.80$ to $1.15$ pp (Figure~\ref{fig:days}). On video-hours with orders,
Adapted gains $1.04$ pp ($[0.69,1.38]$) in recovering buying
cells through the same click index.
Intervals condition on the fitted models and competition.

Adapting only the frozen DSSM query with an affine layer on
the same records raises seed 42 recall from $1.62\%$ to $1.77\%$.
Adapted still leads by $0.83$ pp ($[0.79,0.88]$).

\begin{table}[!t]
\centering\small
\caption{\textbf{Equal list lengths for every request.} Each row
compares a policy with DSSM on their common prefix lengths.
Kept is the percentage of postings retained. Gains are paired
recall differences in pp at read depths one, two and five.
Orders use the same click index at depth five.}
\label{tab:common}
\begin{tabular*}{\columnwidth}{@{\extracolsep{\fill}}lrrrrr@{}}
\toprule
\rowcolor{tableHeader}Policy & Kept & Click 1 & Click 2 & Click 5 & Order 5\\
\midrule
Copy5 & 52.91 & \loss{0.055} & \loss{0.069} & \loss{0.071} & \gain{0.060}\\
\rowcolor{methodHighlight}Base & 70.50 & \gain{0.091} & \gain{0.132} & \gain{0.210} & \gain{0.340}\\
Adapted & 51.33 & \gain{0.099} & \gain{0.141} & \gain{0.240} & \gain{0.401}\\
\bottomrule
\end{tabular*}
\end{table}

\paragraph{Retrieval quality at matched list lengths.}
Equal storage still lets a model concentrate entries in busy
cells. For each hour and DSSM seed, compare two indexes from
Table~\ref{tab:joint}. At every cell $s$ truncate both lists to
$q_s=\min(n_s^{\rm DSSM},n_s^{\rm model})$, where $n_s$ counts
retained postings. A request reading up to $R$ entries now gets
exactly $\min(R,q_s)$ from either index, for any traffic mix.
We keep all outcome rows, including cells with $q_s=0$.

At depth five, Base retains $70.50\%$ of its slots and recovers
$1.567\%$ versus $1.357\%$ for DSSM. The gap is $0.210$ pp
($[0.184,0.236]$), including $0.133$ pp ($[0.064,0.201]$) on
empty histories. Base also leads on orders ($+0.340$ pp,
$[0.138,0.541]$) and when reading only one entry
(Table~\ref{tab:common}). The other $0.233$ pp of its original
click lead comes from positions outside the shared lengths.
We match direct candidate counts before filtering.

\paragraph{Coverage at fixed storage.}
Base covers $51.50\%$ of active video-hours. Protecting the first
posting lifts coverage to $74.61\%$ and recall from $2.07\%$ to
$2.09\%$ (Figure~\ref{fig:protect}).
Adapted moves from $48.34\%$ to $82.35\%$ coverage as recall
shifts from $2.61\%$ to $2.59\%$. Requiring an independent click
on another video in a retained cell gives $46.66\%$ versus
$69.26\%$ coverage. Newly covered videos add 1.20 hits per
1,000 active video-hours while others lose 1.32
(Table~\ref{tab:activity}). Activity is a proxy for demand.

\begin{figure}[!t]
\centering
\begin{tikzpicture}[x=.091cm,y=2.02cm,font=\footnotesize\sffamily]
\foreach \x in {40,50,60,70,80,90}{
  \draw[gridGray,thin] (\x,1.07)--(\x,2.82);
  \node[below] at (\x,1.07) {\x};}
\foreach \y in {1.2,1.6,2.0,2.4,2.8}{
  \draw[gridGray,thin] (35,\y)--(96,\y);
  \node[left] at (35,\y) {\y};}
\node[anchor=west] at (34,3.04) {Next-hour click recall (\%)};
\node[anchor=east] at (96,.76) {Video coverage (\%)};
\foreach \a/\b/\c/\d/\col/\labeltext in {
48.34/2.61/82.35/2.59/gainInk/Adapted,
51.62/2.35/71.10/2.35/tableMethod/Long,
51.50/2.07/74.61/2.09/referenceRoyal/Base,
63.64/1.63/65.50/1.63/plotGray/DSSM,
39.27/1.36/91.63/1.23/lossInk/Copy5}{
  \draw[\col,thick] (\a,\b)--(\c,\d);
  \draw[draw=\col,fill=white,thick] (\a,\b) circle(2pt);
  \fill[\col] (\c,\d) circle(2.25pt);
  \node[right,text=\col,font=\footnotesize\sffamily\bfseries] at (\c,\d) {\labeltext};}
\end{tikzpicture}
\caption{\textbf{Recovering video coverage at fixed storage.}
Open circles allocate by freshness. Filled circles protect the
first surviving posting of each video, then fill by freshness.
All points use the same hourly budget and five-video cell cap.}
\Description{Adapted moves from 48 to 82 percent coverage with a two-hundredths of a percentage point decrease in recall. Copy5 reaches more videos but has lower recall.}
\label{fig:protect}
\end{figure}
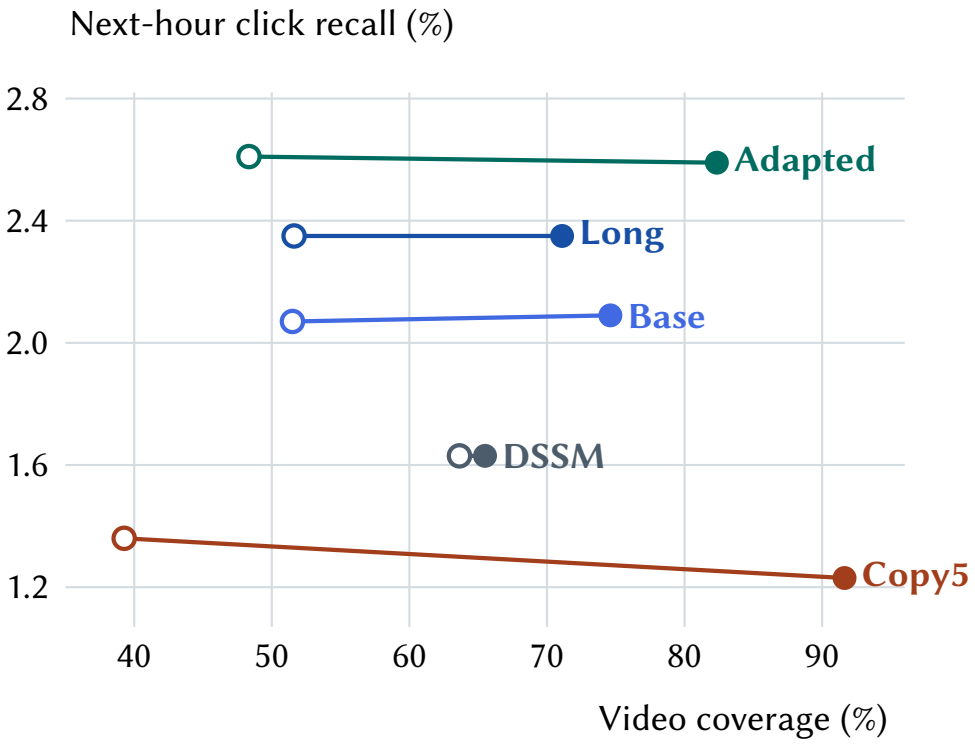
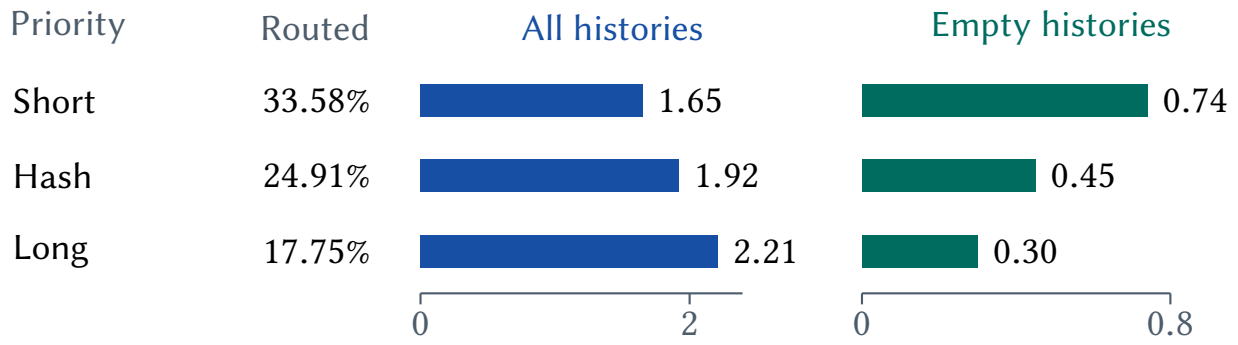
\begin{figure}[!ht]
\centering
\begin{tikzpicture}[x=1cm,y=.56cm,font=\footnotesize\sffamily,every node/.style={inner sep=1pt}]
\node[anchor=west,text=plotGray] at (0,3.7) {Priority};
\node[anchor=east,text=plotGray] at (2.47,3.7) {Routed};
\node[text=tableMethod] at (4.03,3.7) {All histories};
\node[text=gainInk] at (6.93,3.7) {Empty histories};
\foreach \y/\lab/\r/\all/\emptyrate in {
2.84/Short/33.58/1.65/0.74,
1.95/Hash/24.91/1.92/0.45,
1.06/Long/17.75/2.21/0.30}{
\node[anchor=west] at (.02,\y) {\lab};
\node[anchor=east] at (2.47,\y) {$\r\%$};
\fill[tableMethod] (2.76,\y-.19) rectangle (2.76+.89*\all,\y+.19);
\fill[gainInk] (5.68,\y-.19) rectangle (5.68+2.55*\emptyrate,\y+.19);
\node[anchor=west] at (2.82+.89*\all,\y) {$\all$};
\node[anchor=west] at (5.74+2.55*\emptyrate,\y) {$\emptyrate$};}
\foreach \x/\lab in {2.76/0,4.54/2,5.68/0,7.72/0.8}{
\draw[plotGray] (\x,.56)--(\x,.43);
\node[below,text=plotGray] at (\x,.43) {$\lab$};}
\draw[plotGray] (2.76,.56)--(4.89,.56) (5.68,.56)--(7.72,.56);
\end{tikzpicture}
\caption{\textbf{Routing under a common input token limit.}
Routed is the share sent to Adapted. Bars show next-hour click
recall (\%) on all and empty histories with separate scales.}
\Description{Long histories first maximises overall recall.
Short histories first maximises recall for empty histories.}
\label{fig:routing}
\end{figure}
\paragraph{Selective generation.}
We route a quarter of inputs by hash to Adapted and the rest
to DSSM. We then spend the same hourly input token allowance
on either the shortest or longest histories first. All three
policies use under $25\%$ of full generation input tokens.
Long first raises click recall over hash by $0.29$ pp
($[0.26,0.33]$) but loses $0.15$ pp on empty histories
($[-0.205,-0.094]$). Short first gains $0.29$ pp on that
subset ($[0.20,0.38]$) while losing $0.27$ pp overall
(Figure~\ref{fig:routing}). The preferred allocation depends
on the target population. Call counts and decoding costs
differ (Appendix~\ref{app:route}).

\subsection{First-Day Audience Matching}
\label{sec:supply}
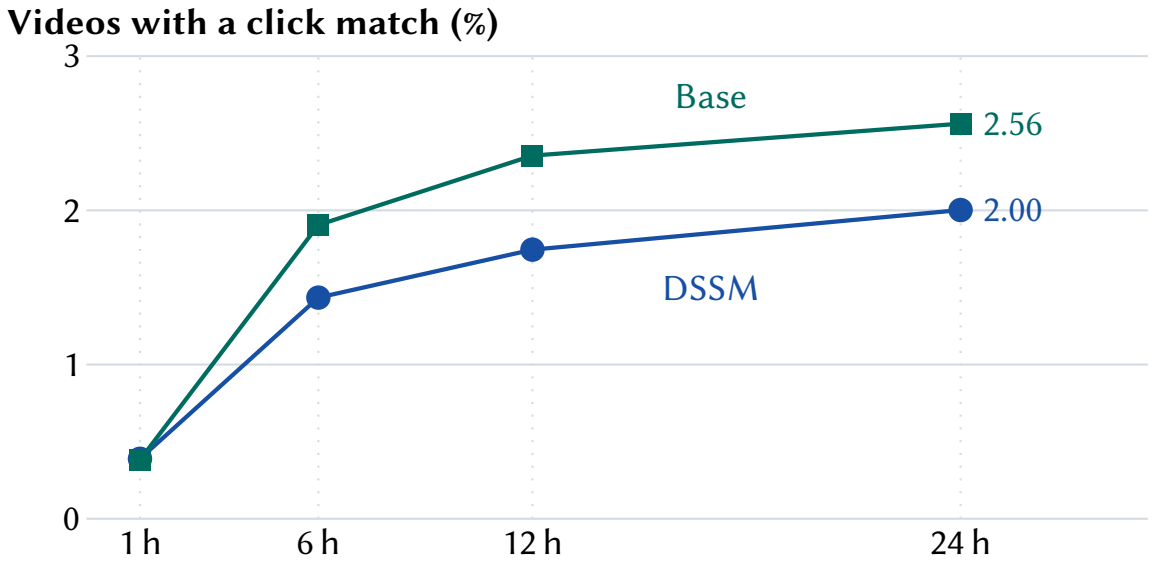
\begin{figure}[!t]
\centering
\begin{tikzpicture}[x=1.18cm,y=1.02cm,font=\footnotesize\sffamily,every node/.style={inner sep=1pt}]
\node[anchor=west,font=\bfseries\footnotesize\sffamily] at (-.18,3.2) {Videos with a click match (\%)};
\foreach \y in {0,1,2,3}{
 \draw[gridGray] (.30,\y)--(6.25,\y);
 \node[left] at (.3,\y) {\y};}
\foreach \x/\a/\b in {0.6/.389/.382,1.6/1.434/1.905,2.8/1.745/2.355,5.2/2.002/2.562}{
 \draw[gridGray,dotted] (\x,0)--(\x,3);
 \fill[tableMethod] (\x,\a) circle(2.3pt);
 \fill[gainInk] (\x,\b) ++(-2pt,-2pt) rectangle ++(4pt,4pt);}
\draw[tableMethod,thick] (.6,.389)--(1.6,1.434)--(2.8,1.745)--(5.2,2.002);
\draw[gainInk,thick] (.6,.382)--(1.6,1.905)--(2.8,2.355)--(5.2,2.562);
\node[text=gainInk,right=3pt] at (5.2,2.562) {2.56};
\node[text=tableMethod,right=3pt] at (5.2,2.002) {2.00};
\node[text=gainInk] at (3.8,2.74) {Base};
\node[text=tableMethod] at (3.8,1.50) {DSSM};
\foreach \x/\v in {.6/1,1.6/6,2.8/12,5.2/24}{
 \node[below] at (\x,-.02) {\v\,h};}
\end{tikzpicture}
\caption{\textbf{The first 24 hours after a new-video trigger.}
Each of 9,342 videos counts once at its first match to a
logged clicking cell. Both policies return the same number of
videos per cell and hour. Time starts at the input cutoff.}
\Description{The cumulative share of videos with a click match starts near 0.39 percent for both systems. By six hours Base reaches 1.91 percent versus 1.43 for DSSM.}
\label{fig:day_one}
\end{figure}
A few popular videos could account for many successful lookups.
We therefore count each video once. We recover the trigger type
from the source records and select 9,342 new-video triggers with
24 consecutive hours in the replay. Time starts at the first
sampled input. We count videos without a recorded click in this
window as misses. A match requires the video
to appear in a cell whose members clicked it in the next hour.

\paragraph{Coverage and matching.}
At equal list lengths as in Table~\ref{tab:common}, Base
lists fewer videos at least once than DSSM ($73.77\%$ versus
$74.78\%$). Yet more videos match a clicking audience by hour
24 ($2.56\%$ versus $2.00\%$, $+0.56$ pp, $[0.33,0.79]$).
For each DSSM seed, Base gains matches on 104--118 videos
and loses them on 55--63. The net gap is near zero in hour one
and positive by hour six
(Figure~\ref{fig:day_one}). Few videos have observed orders.
The order-match difference is $+0.018$ pp
($[-0.009,0.045]$).

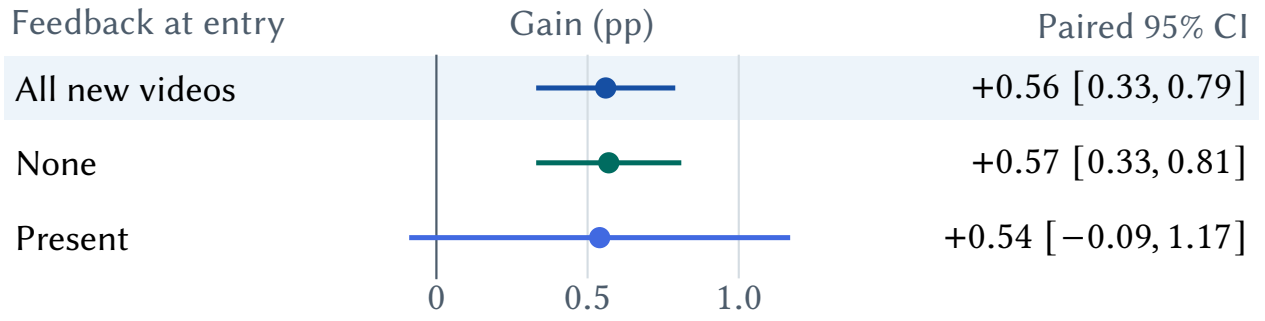
\begin{figure}[!ht]
\centering
\begin{tikzpicture}[x=1cm,y=.55cm,font=\footnotesize\sffamily,every node/.style={inner sep=1pt}]
\node[anchor=west,text=plotGray] at (0,3.90) {Feedback at entry};
\node[text=plotGray] at (3.82,3.90) {Gain (pp)};
\node[anchor=east,text=plotGray] at (8.28,3.90) {Paired 95\% CI};
\fill[methodHighlight] (0,2.77) rectangle (8.3,3.53);
\foreach \x in {0,0.5,1.0}{
 \draw[gridGray] (2.86+2*\x,.86)--(2.86+2*\x,3.55);
 \node[below,text=plotGray] at (2.86+2*\x,.85) {$\x$};}
\draw[plotGray] (2.86,.85)--(2.86,3.55);
\foreach \y/\name/\v/\lo/\hi/\col in {
3.15/All new videos/0.56/0.33/0.79/tableMethod,
2.25/None/0.57/0.33/0.81/gainInk,
1.35/Present/0.54/-0.09/1.17/referenceRoyal}{
 \node[anchor=west] at (.03,\y) {\name};
 \draw[\col,line width=.95pt] (2.86+2*\lo,\y)--(2.86+2*\hi,\y);
 \fill[\col] (2.86+2*\v,\y) circle(2pt);
 \node[anchor=east] at (8.28,\y) {$+\v\ [\lo,\hi]$};}
\end{tikzpicture}
\caption{\textbf{First-day click matches by entry state.}
Base minus DSSM, in percentage points. Of 9,342 videos,
7,235 enter without feedback and 2,107 with feedback.
Intervals are pointwise and account for pairing by video.}
\Description{Both groups gain about half a percentage point.
The interval for videos with feedback spans zero.}
\label{fig:cohorts}
\end{figure}
\paragraph{Heterogeneity by entry state.}
Among videos without feedback at entry, the first-day match
rate rises from $1.34\%$ to $1.90\%$ (Figure~\ref{fig:cohorts}).
The gain is similar for videos arriving with feedback, but
the interval is wider and includes zero. Both comparisons
allow later feedback. We next isolate the initial prediction.

\paragraph{The first prediction without feedback.}
Unlike the full-day measure, this comparison gives no credit
for matches after a new input arrives.
For 7,235 videos with no history or prior actions at entry,
we check the full refresh log. It reveals an earlier update
than the sample for 4,065 videos. We stop at the first recorded
refresh or 24 hours, whichever comes first. Under immediate
indexing, Base matches a clicking audience for $0.783\%$ of
videos versus $0.507\%$ for DSSM
($+0.28$ pp, $[0.11,0.44]$). Stopping only at sampled updates
would inflate both rates to $1.40\%$ and $0.96\%$.
This correction applies to the initial prediction. Competitors
and the full-day comparison still use sampled updates.

\begin{table}[!ht]
\centering\small
\caption{\textbf{One replacement per eligible cell.}
Next-hour recall (\%) through the click index. Original retains
all entries. Tower and Base replace the same last positions.
The gap compares Base with Tower in pp (paired 95\% CI).
Empty denotes clicks on empty histories.}
\label{tab:swap}
\setlength{\tabcolsep}{2pt}
\begin{tabular*}{\columnwidth}{@{\extracolsep{\fill}}lrrrr@{}}
\toprule
\rowcolor{tableHeader}Target & Original & Tower & Base & Gap [95\% CI]\\
\midrule
Click & 1.627 & 1.594 & 1.661 & $+0.067\ [0.056,0.078]$\\
\rowcolor{methodHighlight}Empty & 0.288 & 0.311 & 0.354 & $+0.042\ [0.007,0.077]$\\
Order & 1.454 & 1.482 & 1.611 & $+0.130\ [0.023,0.237]$\\
\bottomrule
\end{tabular*}
\end{table}

\paragraph{Addition versus replacement.}
We return to next-hour recall over all test video-hours with
clicks. Here an empty history means that the latest input has
no recorded history codes. We compare Base and a second DSSM as supplements to an
incumbent DSSM. Deduplication within each cell retains $69.57\%$
of Base postings and $55.50\%$ of the second tower's. Matching
additions by cell gives $0.542$ versus $0.413$ pp of additional
click recall ($+0.129$ pp, $[0.113,0.145]$). Preserving all
incumbents and limiting the merged list to five reduces the
gap to $0.042$ pp ($[0.034,0.050]$). On empty histories it is
$0.007$ pp ($[-0.012,0.026]$).

We then keep each original list length fixed. Where both
alternatives offer a new video, we replace the last incumbent
with the highest-ranked new video from each alternative in
separate runs (Table~\ref{tab:swap}). This changes $15.72\%$
of entries. Base gains $0.034$ pp ($[0.020,0.048]$) in click
recall over the intact index and $0.067$ pp over the second
tower. On empty histories the latter gap is $0.042$ pp
($[0.007,0.077]$), positive in all six seed pairs.
Thus priority at the list boundary matters even without
additional positions. The comparison holds lookup volume fixed
(Appendix~\ref{app:supply}).

\subsection{Publication Delay and Index Competition}
\label{sec:lag}
\begin{table}[!t]
\centering\small
\caption{\textbf{Effective lifetime of the first prediction.}
Percentage of 7,235 initially empty videos with a click match.
Both indexes arrive equally late. Early expiry stops credit at
the next recorded input. Replacement stops it when the new
batch would arrive. Intervals are paired, in pp.}
\label{tab:refresh}
\begin{tabular*}{\columnwidth}{@{\extracolsep{\fill}}llrrr@{}}
\toprule
\rowcolor{tableHeader}Lag & Expiry & DSSM & Base & Gap [95\% CI]\\
\midrule
\rowcolor{methodHighlight}0 h & Either & 0.507 & 0.783 & $+0.28\ [0.11,0.44]$\\
1 h & Early & 0.502 & 0.788 & $+0.29\ [0.13,0.44]$\\
2 h & Early & 0.516 & 0.617 & $+0.10\ [-0.02,0.23]$\\
\midrule
1 h & Replacement & 0.733 & 1.133 & $+0.40\ [0.21,0.59]$\\
2 h & Replacement & 0.958 & 1.262 & $+0.30\ [0.11,0.49]$\\
\bottomrule
\end{tabular*}
\end{table}

We delay each hourly index by one or two hours, keeping
the outcome clock and 24-hour deadline fixed. If the first
prediction expires as soon as another input arrives, the
interval for the two-hour gap on empty histories spans zero
(Table~\ref{tab:refresh}). Against an immediate tower, the
two-hour Base gap is $+0.11$ pp ($[-0.07,0.29]$).

If the prediction instead remains readable until the next
batch arrives, the matched two-hour advantage is $0.30$ pp.
The two hours here run from input cutoff. The operational
estimate starts earlier, at publication. Delays shift the
available click opportunities. A separate simulation finds
that filling vacant positions increases readable entries by
$5.93\%$ at depth two (Appendix~\ref{app:lag_extra}).

\paragraph{First-day recall with retained batches.}
We also replay the documented layer ordering, keeping distinct
older predictions behind current ones. We cap lists at five
and match lengths by cell before lookup. With a two-hour lag
on both indexes, $1.77\%$ of initially empty videos match a
clicking audience over the day versus $1.19\%$ for DSSM
($+0.58$ pp, $[0.35,0.81]$). The gain is similar with only
the latest layer. This comparison allows later feedback.
It measures the entire day, unlike the initial prediction in
Table~\ref{tab:refresh}.

\paragraph{Displacement across the full index.}
To count matches lost by competing videos, we add 920,321
background inputs to the 79,679 test inputs. We switch only
the test videos from DSSM to Base and match list lengths
by audience and hour. With immediate indexing,
background losses offset $71\%$ of the test gain at a cap of
five videos per audience and $31\%$ at a cap of 70. With a
two-hour wait the offsets rise to $85\%$ and $43\%$.
We can preserve every background rank by replacing only
positions already held by test videos. With this restriction
and a two-hour wait, the interval for the click recall gain on test
videos lies above zero at cap 70 and spans zero at five
(Appendix~\ref{app:displacement}).

The replay measures retrieval opportunities under historical
exposure. We next examine spending per user and the distribution
of sales across videos after ranking.

\section{Online Experiment}
\label{sec:online_results}
\subsection{Two-Sided Randomised Design}
\begin{figure}[!ht]
\centering
\begin{tikzpicture}[x=1cm,y=1cm,font=\footnotesize\sffamily,
 group/.style={rounded corners=2pt,minimum height=.60cm,
 align=center,inner sep=2.5pt},
 route/.style={-{Stealth[length=4pt]},line width=.9pt}]
\node[text=plotGray] at (1.07,2.87) {By creator ID};
\node[text=plotGray] at (4.12,2.87) {Cold-start retrieval};
\node[text=plotGray] at (7.16,2.87) {By user ID};
\foreach \y/\g/\col/\sys in {2.32/Control/tableMethod/Existing channels,
1.32/Treatment/gainInk/Existing + ColdCast}{
\node[group,fill=\col!10,text=\col,minimum width=2.08cm] (a) at (1.07,\y) {\g\ creators};
\node[group,draw=\col!75,minimum width=2.62cm] (b) at (4.12,\y) {\sys};
\node[group,fill=\col!10,text=\col,minimum width=2.05cm] (c) at (7.16,\y) {\g\ users};
\draw[route,\col] (a.east)--(b.west);
\draw[route,\col] (b.east)--(c.west);}
\draw[plotGray,dashed] (.05,.78)--(8.18,.78);
\node[align=center,text=black!80] at (4.12,.34)
 {Outside cold start, users can see videos from either group.};
\end{tikzpicture}
\caption{\textbf{Two-sided assignment.} We randomise creators
and users independently. Arrows show eligible video flow within
cold start. A video can cross group boundaries after it exits.}
\label{fig:assignment}
\Description{Control creators supply control users and treatment
creators supply treatment users. Only the latter path adds ColdCast.
Ordinary recommendations can cross arms.}
\end{figure}
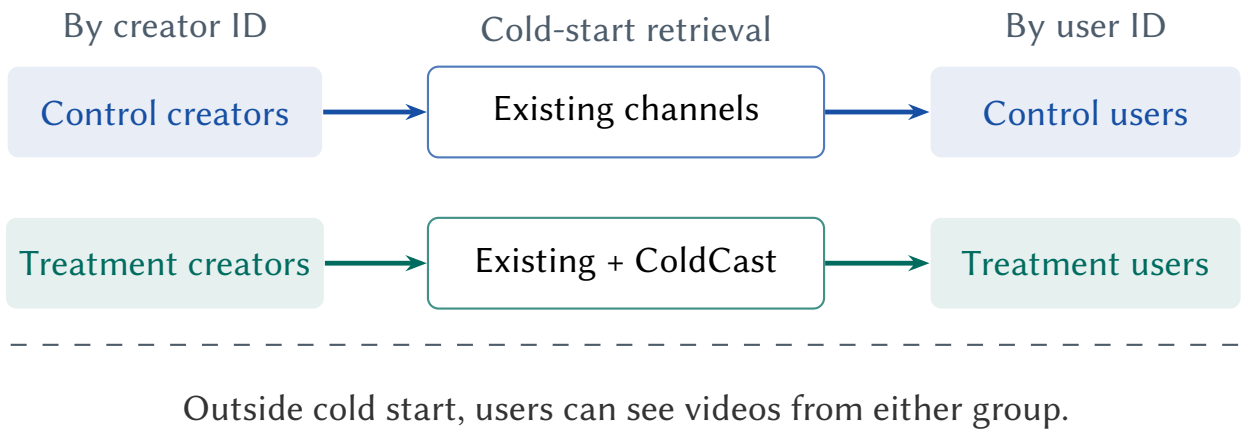

Cold-start eligibility depends on age, impressions and orders.
With user-only randomisation, a purchase in treatment could
move a video out of cold start before a control user sees it.
To reduce this interference we randomised users and creators
independently by ID and restricted cold-start delivery to pairs
in the same arm (Figure~\ref{fig:assignment}). Ordinary
recommendations remained shared, allowing spillovers.

The experiment ran for 20 days with $10\%$ of traffic per arm.
Control used existing retrievers. Treatment added direct
lookup and click and order
nearest-neighbour search throughout cold start. We report the
initial distribution stage, which allocates the first exposure
opportunities. The experiment estimates the combined effect of
all three routes. The offline replay evaluates direct lookup
alone. Its Adapted checkpoint postdates launch.

\subsection{User and Creator Metrics}
\paragraph{User outcomes.}
We track impressions, product clicks, paid orders and gross merchandise value (GMV) per
user from exposure to purchase. Completion and orders per
impression measure efficiency as volume changes. We also track
orders and GMV per user across all recommended commerce videos
to assess whether gains extend beyond initial distribution.

\paragraph{Creator outcomes.}
To distinguish broad participation from repeat sales on popular
videos, we weight each upload equally. At 24 hours, 48 hours
and seven days after publication, we measure the shares of videos
with no views, at least one sale or cumulative GMV above a fixed
threshold $g_0$. We assign creators to arms and measure outcomes
per video.

\subsection{Online Results}
\begin{table}[!ht]
\centering\small
\caption{\textbf{Initial distribution in the two-sided experiment.}
Relative changes (\%) versus control. Completion is the reported video completion
rate. Other rates divide per-user totals by impressions per user.}
\label{tab:field}
\renewcommand{\arraystretch}{1.10}
\begin{tabular*}{\columnwidth}{@{\extracolsep{\fill}}lrlr@{}}
\toprule
\rowcolor{tableHeader}Per user & Change & Per impression & Change\\
\midrule
Impressions & \gain{3.53} & Completion & \loss{2.79}\\
Product clicks & \gain{2.87} & Product clicks & \loss{0.64}\\
Paid orders & \gain{3.77} & Paid orders & \gain{0.23}\\
GMV & \gain{6.25} & GMV & \gain{2.63}\\
\bottomrule
\end{tabular*}
\end{table}

\begin{figure}[!ht]
\centering
\begin{tikzpicture}[x=.428cm,y=.62cm,font=\footnotesize\sffamily,
 every node/.style={inner sep=1pt}]
\fill[methodHighlight] (-12.65,-.17) rectangle (6.4,1.04);
\foreach \x/\col/\name in {-9.0/tableMethod/Zero views,-2.27/gainInk/Any sale,3.6/referenceRoyal/GMV $>g_0$}{
  \fill[\col] (\x-2.62,4.06) rectangle ++(.34,.26);
  \node[text=\col] at (\x+.18,4.19) {\name};}
\draw[plotGray] (-.4,-.05)--(-.4,3.68);
\foreach \h/\age/\z/\s/\t in {
3.10/24 h/7.60/3.62/4.08,
1.79/48 h/6.51/3.07/3.87,
.47/7 days/6.45/2.40/3.39}{
\node[anchor=west,font=\footnotesize\sffamily\bfseries] at (-12.55,\h) {\age};
\fill[tableMethod!85] (-.4,\h-.15) rectangle (-.4-.93*\z,\h+.15);
\node[left,text=tableMethod] at (-.52-.93*\z,\h) {$-\z$};
\fill[gainInk] (-.4,\h+.09) rectangle (-.4+.93*\s,\h+.41);
\node[right,text=gainInk] at (-.31+.93*\s,\h+.25) {$+\s$};
\fill[referenceRoyal] (-.4,\h-.41) rectangle (-.4+.93*\t,\h-.09);
\node[right,text=referenceRoyal] at (-.31+.93*\t,\h-.25) {$+\t$};}
\end{tikzpicture}
\caption{\textbf{From exposure to sales in the first week.}
Relative changes in video shares (\%) versus control in the
two-sided test. Each row measures outcomes since publication.
The GMV threshold $g_0$ is fixed.}
\label{fig:creators}
\Description{At seven days, the share of videos without a view falls 6.45 percent. The share with a sale rises 2.40 percent and the share exceeding the fixed GMV threshold rises 3.39 percent.}
\end{figure}
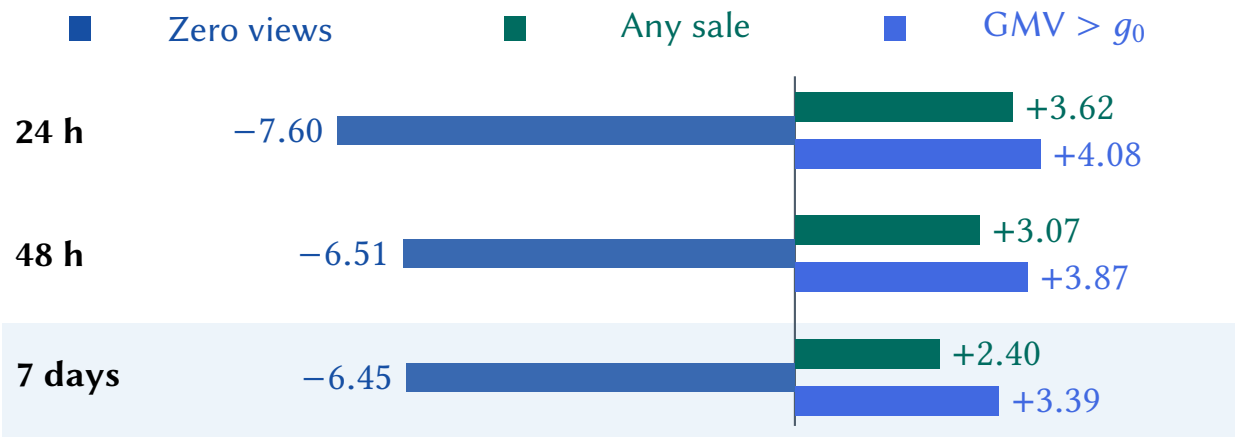
Online results are point estimates of relative changes against
concurrent control, without confidence intervals. Paid orders and
GMV per user rose $3.77\%$ and $6.25\%$ in initial distribution
(Table~\ref{tab:field}) and fell $0.33\%$ and $0.57\%$ across
all recommended commerce videos. The two scopes overlap.

On the creator side, the share of videos with a sale was
$3.62\%$ higher at 24 hours and $2.40\%$ higher at seven days
(Figure~\ref{fig:creators}). At seven days, the zero-view rate
fell $6.45\%$ and the share of videos with GMV above $g_0$
rose $3.39\%$. Delivery guarantee success at 24 hours rose $6.19\%$
(Appendix~\ref{app:decision}).

\subsection{Analysis of Online Outcomes}
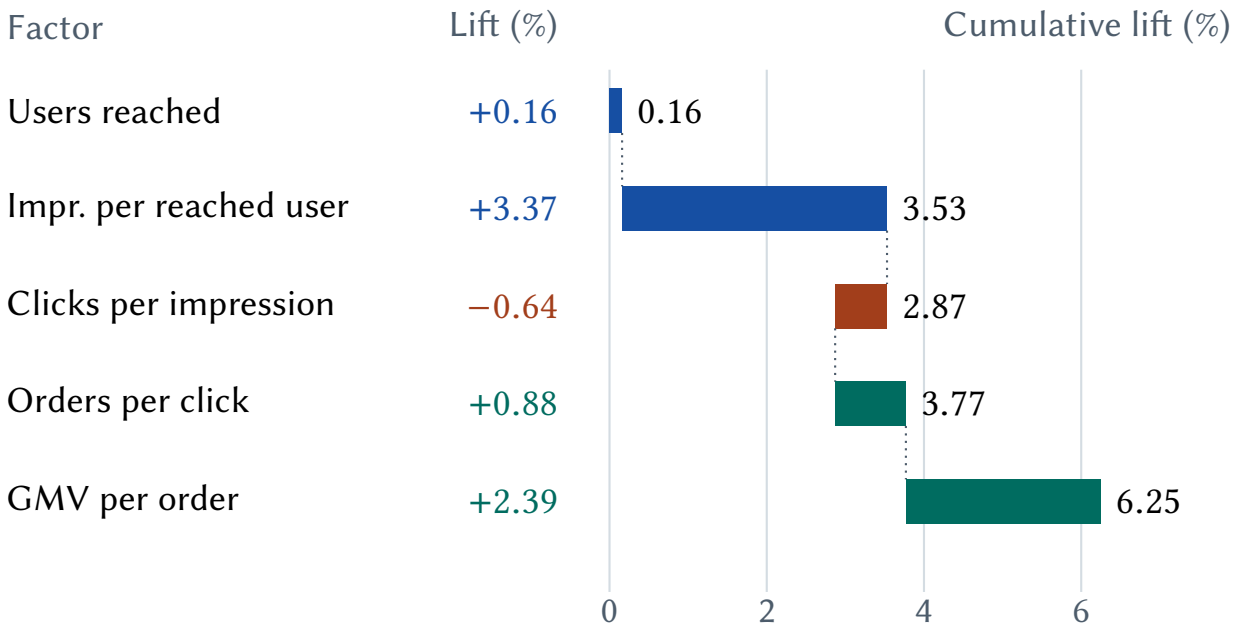
\begin{figure}[!ht]
\centering
\begin{tikzpicture}[x=1cm,y=.68cm,font=\footnotesize\sffamily,every node/.style={inner sep=1pt}]
\node[anchor=west,text=plotGray] at (0,5.97) {Factor};
\node[anchor=east,text=plotGray] at (3.73,5.97) {Lift (\%)};
\node[anchor=east,text=plotGray] at (8.18,5.97) {Cumulative lift (\%)};
\foreach \n in {0,2,4,6}{
 \draw[gridGray] (4.03+.52*\n,.47)--(4.03+.52*\n,5.55);
 \node[below,text=plotGray] at (4.03+.52*\n,.46) {\n};}
\foreach \y/\lab/\a/\b/\change/\col in {
5.15/Users reached/0/0.16/+0.16/tableMethod,
4.20/Impr. per reached user/0.16/3.53/+3.37/tableMethod,
3.25/Clicks per impression/3.53/2.87/-0.64/lossInk,
2.30/Orders per click/2.87/3.77/+0.88/gainInk,
1.35/GMV per order/3.77/6.25/+2.39/gainInk}{
 \node[anchor=west] at (0,\y) {\lab};
 \node[anchor=east,text=\col] at (3.73,\y) {$\change$};
 \fill[\col] (4.03+.52*\a,\y-.215) rectangle (4.03+.52*\b,\y+.215);
 \ifdim\y pt>1.4pt
   \draw[plotGray,densely dotted] (4.03+.52*\b,\y-.215)--(4.03+.52*\b,\y-.735);
 \fi
 \node[anchor=west] at ({4.09+.52*max(\a,\b)},\y) {$\b$};}
\end{tikzpicture}
\caption{\textbf{GMV per user in initial distribution.}
Successive products of treatment-to-control ratios give
cumulative changes in reach, impressions, product clicks,
paid orders and GMV per user. Values use unrounded inputs.}
\Description{Frequency and order value make the largest positive
contributions. Lower click-through partially offsets them.}
\label{fig:value}
\end{figure}
\paragraph{Exposure and conversion.}
The share of users reached rose $0.16\%$ and impressions per
reached user rose $3.37\%$ (Figure~\ref{fig:value}). Product
clicks per impression fell $0.64\%$, while paid orders per
click rose $0.88\%$. Orders per impression therefore rose only
$0.23\%$. Higher GMV per order ($2.39\%$)
accounts for most of the $2.63\%$ gain in GMV per impression.

\paragraph{Beyond the first sale.}
If both measures cover the same videos and exceeding $g_0$
requires a sale, the share of selling videos with GMV above
$g_0$ rose $0.96\%$ at seven days. The analogous
changes at 24 and 48 hours were $0.44\%$ and $0.78\%$. Each arm uses its
own set of selling videos at each horizon.

\paragraph{Economic trade-off.}
A buyer switching videos can generate a first sale without
increasing total purchases. Assume equal traffic, fixed supply
and complete attribution. For each additional video with a
sale by day seven, the GMV shortfall across recommended
commerce videos is $0.239$ times the control GMV per selling
video. This ratio uses the unrounded relative changes and
excludes compute costs.
For initial distribution alone, the ratio of the GMV lift to
the impression lift is $6.2534/3.5292=1.77$. Under one-for-one
displacement, the extra GMV would cover the foregone value if
the displaced impressions were worth at most $1.77$ times the
control average in this stage.
Appendix~\ref{app:decision} examines how follow-up time affects
the seven-day comparison and derives the break-even value
of displaced impressions.

\section{Conclusion}
\label{sec:conclusion}
Matching list lengths by audience and hour removes over half
the click recall advantage observed at equal storage. For
videos without feedback, the generator outperforms a second
tower when both can replace an existing entry. When both can only fill
vacancies, the interval for the difference spans zero.

In the million-input replay, losses on competing videos
offset most of the gain at the tighter cap. Restricting
replacements to positions held by videos switching models
preserves every other video's rank. Under a fixed input token
budget, prioritising long histories gives the highest overall
recall, while prioritising short histories gives the highest
recall for videos without feedback.

The deployment study illustrates why both sides of the market
matter. A larger share of videos found buyers, yet GMV per
user fell across recommended commerce videos.

\FloatBarrier
\bibliographystyle{ACM-Reference-Format}
\bibliography{refs}


\begin{thebibliography}{33}


\ifx \showCODEN    \undefined \def \showCODEN     #1{\unskip}     \fi
\ifx \showISBNx    \undefined \def \showISBNx     #1{\unskip}     \fi
\ifx \showISBNxiii \undefined \def \showISBNxiii  #1{\unskip}     \fi
\ifx \showISSN     \undefined \def \showISSN      #1{\unskip}     \fi
\ifx \showLCCN     \undefined \def \showLCCN      #1{\unskip}     \fi
\ifx \shownote     \undefined \def \shownote      #1{#1}          \fi
\ifx \showarticletitle \undefined \def \showarticletitle #1{#1}   \fi
\ifx \showURL      \undefined \def \showURL       {\relax}        \fi
\providecommand\bibfield[2]{#2}
\providecommand\bibinfo[2]{#2}
\providecommand\natexlab[1]{#1}
\providecommand\showeprint[2][]{arXiv:#2}
\makeatletter
\@ifundefined{NAT@parse@date}{}{\let\NAT@parse@date@orig\NAT@parse@date}
\@ifundefined{NAT@parse@date}{}{\def\NAT@parse@date#1#2#3#4#5#6@@{\NAT@parse@date@orig#1#2#3#4#5#6@@\def\NAT@tempyear{0000}\def\NAT@tempexlab{{?}}\ifx\NAT@year\NAT@tempyear\ifx\NAT@exlab\NAT@tempexlab\def\NAT@date{[n.\,d.]}\else\edef\NAT@date{[n.\,d.]\NAT@exlab}\fi\fi}}
\makeatother

\bibitem[Bai et~al\mbox{.}(2025)]%
        {qwen2025qwen3vl}
\bibfield{author}{\bibinfo{person}{Shuai Bai}, \bibinfo{person}{Yuxuan Cai},
  \bibinfo{person}{Ruizhe Chen}, {et~al\mbox{.}}}
  \bibinfo{year}{2025}\natexlab{}.
\newblock \showarticletitle{{Qwen3-VL Technical Report}}.
\newblock \bibinfo{journal}{\emph{arXiv preprint arXiv:2511.21631}}
  (\bibinfo{year}{2025}).
\newblock
\href{https://doi.org/10.48550/arXiv.2511.21631}{doi:\nolinkurl{10.48550/arXiv.2511.21631}}


\bibitem[Botta et~al\mbox{.}(2025)]%
        {botta2025pinrec}
\bibfield{author}{\bibinfo{person}{Edoardo Botta}, \bibinfo{person}{Jaewon
  Yang}, \bibinfo{person}{Yi-Ping Hsu}, \bibinfo{person}{Laksh Bhasin},
  \bibinfo{person}{Yilin Chen}, \bibinfo{person}{Prabhat Agarwal},
  \bibinfo{person}{Anirudhan Badrinath}, \bibinfo{person}{Jiajing Xu}, {and}
  \bibinfo{person}{Charles Rosenberg}.} \bibinfo{year}{2025}\natexlab{}.
\newblock \showarticletitle{{PinRec}: Unified Generative Retrieval for
  {Pinterest} Recommender Systems}.
\newblock \bibinfo{journal}{\emph{arXiv preprint arXiv:2504.10507}}
  (\bibinfo{year}{2025}).
\newblock
\href{https://doi.org/10.48550/arXiv.2504.10507}{doi:\nolinkurl{10.48550/arXiv.2504.10507}}


\bibitem[Cao et~al\mbox{.}(2026)]%
        {cao2026onetransv2}
\bibfield{author}{\bibinfo{person}{Hannan Cao}, \bibinfo{person}{Jun Guo},
  \bibinfo{person}{Haolei Pei}, \bibinfo{person}{Zhaoqi Zhang},
  \bibinfo{person}{Tianyu Wang}, \bibinfo{person}{Ziyang Wang},
  \bibinfo{person}{Youchen Sun}, \bibinfo{person}{Yue Xue},
  \bibinfo{person}{Yucheng Mao}, \bibinfo{person}{Lintao Yan},
  \bibinfo{person}{Yufei Feng}, \bibinfo{person}{Shaowei Liu},
  \bibinfo{person}{Rongkun Xing}, \bibinfo{person}{Feiling Gong},
  \bibinfo{person}{Xinyu Chenli}, \bibinfo{person}{Cong Xu},
  \bibinfo{person}{Mingge Zhang}, \bibinfo{person}{Yunjia Zhu},
  \bibinfo{person}{Yajing Zhang}, \bibinfo{person}{Pengfei Ren}, {and}
  \bibinfo{person}{Yue Lin}.} \bibinfo{year}{2026}\natexlab{}.
\newblock \showarticletitle{{OneTrans-V2}: Unifying Retrieval, Pre-rank, and
  Fine-rank with One Transformer in Industrial Recommender}.
\newblock \bibinfo{journal}{\emph{arXiv preprint arXiv:2609.28589}}
  (\bibinfo{year}{2026}).
\newblock
\urldef\tempurl%
\url{https://arxiv.org/abs/2609.28589}
\showURL{%
\tempurl}


\bibitem[Covington et~al\mbox{.}(2016)]%
        {covington2016youtube}
\bibfield{author}{\bibinfo{person}{Paul Covington}, \bibinfo{person}{Jay
  Adams}, {and} \bibinfo{person}{Emre Sargin}.}
  \bibinfo{year}{2016}\natexlab{}.
\newblock \showarticletitle{Deep Neural Networks for {YouTube}
  Recommendations}. In \bibinfo{booktitle}{\emph{Proceedings of the ACM
  Conference on Recommender Systems}}.
\newblock
\href{https://doi.org/10.1145/2959100.2959190}{doi:\nolinkurl{10.1145/2959100.2959190}}


\bibitem[Geng et~al\mbox{.}(2022)]%
        {geng2022p5}
\bibfield{author}{\bibinfo{person}{Shijie Geng}, \bibinfo{person}{Shuchang
  Liu}, \bibinfo{person}{Zuohui Fu}, \bibinfo{person}{Yingqiang Ge}, {and}
  \bibinfo{person}{Yongfeng Zhang}.} \bibinfo{year}{2022}\natexlab{}.
\newblock \showarticletitle{Recommendation as Language Processing: A Unified
  Pretrain, Personalized Prompt and Predict Paradigm}. In
  \bibinfo{booktitle}{\emph{Proceedings of the ACM Conference on Recommender
  Systems}}.
\newblock


\bibitem[He and McAuley(2016)]%
        {he2016vbpr}
\bibfield{author}{\bibinfo{person}{Ruining He} {and} \bibinfo{person}{Julian
  McAuley}.} \bibinfo{year}{2016}\natexlab{}.
\newblock \showarticletitle{VBPR: Visual Bayesian Personalized Ranking from
  Implicit Feedback}. In \bibinfo{booktitle}{\emph{Proceedings of the AAAI
  Conference on Artificial Intelligence}}.
\newblock


\bibitem[Hua et~al\mbox{.}(2023)]%
        {hua2023indexing}
\bibfield{author}{\bibinfo{person}{Wenyue Hua}, \bibinfo{person}{Shuyuan Xu},
  \bibinfo{person}{Yingqiang Ge}, {and} \bibinfo{person}{Yongfeng Zhang}.}
  \bibinfo{year}{2023}\natexlab{}.
\newblock \showarticletitle{How to Index Item IDs for Recommendation Foundation
  Models}. In \bibinfo{booktitle}{\emph{Proceedings of the Annual International
  ACM SIGIR Conference on Research and Development in Information Retrieval in
  the Asia Pacific Region}}.
\newblock


\bibitem[Huang et~al\mbox{.}(2025)]%
        {huang2025coldllm}
\bibfield{author}{\bibinfo{person}{Feiran Huang}, \bibinfo{person}{Yuanchen
  Bei}, \bibinfo{person}{Zhenghang Yang}, \bibinfo{person}{Junyi Jiang},
  \bibinfo{person}{Hao Chen}, \bibinfo{person}{Qijie Shen},
  \bibinfo{person}{Senzhang Wang}, \bibinfo{person}{Fakhri Karray}, {and}
  \bibinfo{person}{Philip~S. Yu}.} \bibinfo{year}{2025}\natexlab{}.
\newblock \showarticletitle{Large Language Model Simulator for Cold-Start
  Recommendation}. In \bibinfo{booktitle}{\emph{Proceedings of the ACM
  International Conference on Web Search and Data Mining}}.
\newblock
\urldef\tempurl%
\url{https://arxiv.org/abs/2402.09176}
\showURL{%
\tempurl}


\bibitem[Huang et~al\mbox{.}(2013)]%
        {dssm2013}
\bibfield{author}{\bibinfo{person}{Po-Sen Huang}, \bibinfo{person}{Xiaodong
  He}, \bibinfo{person}{Jianfeng Gao}, \bibinfo{person}{Li Deng},
  \bibinfo{person}{Alex Acero}, {and} \bibinfo{person}{Larry Heck}.}
  \bibinfo{year}{2013}\natexlab{}.
\newblock \showarticletitle{Learning Deep Structured Semantic Models for Web
  Search Using Clickthrough Data}. In \bibinfo{booktitle}{\emph{CIKM}}.
  \bibinfo{pages}{2333--2338}.
\newblock


\bibitem[Joulin et~al\mbox{.}(2017)]%
        {fasttext2017}
\bibfield{author}{\bibinfo{person}{Armand Joulin}, \bibinfo{person}{Edouard
  Grave}, \bibinfo{person}{Piotr Bojanowski}, {and} \bibinfo{person}{Tomas
  Mikolov}.} \bibinfo{year}{2017}\natexlab{}.
\newblock \showarticletitle{Bag of Tricks for Efficient Text Classification}.
  In \bibinfo{booktitle}{\emph{EACL}}. \bibinfo{pages}{427--431}.
\newblock
\href{https://doi.org/10.18653/v1/E17-2068}{doi:\nolinkurl{10.18653/v1/E17-2068}}


\bibitem[Kang and McAuley(2018)]%
        {kang2018sasrec}
\bibfield{author}{\bibinfo{person}{Wang-Cheng Kang} {and}
  \bibinfo{person}{Julian McAuley}.} \bibinfo{year}{2018}\natexlab{}.
\newblock \showarticletitle{Self-Attentive Sequential Recommendation}. In
  \bibinfo{booktitle}{\emph{Proceedings of the IEEE International Conference on
  Data Mining}}.
\newblock


\bibitem[Lee et~al\mbox{.}(2022)]%
        {lee2022rqvae}
\bibfield{author}{\bibinfo{person}{Doyup Lee}, \bibinfo{person}{Chiheon Kim},
  \bibinfo{person}{Saehoon Kim}, \bibinfo{person}{Minsu Cho}, {and}
  \bibinfo{person}{Wook-Shin Han}.} \bibinfo{year}{2022}\natexlab{}.
\newblock \showarticletitle{Autoregressive Image Generation using Residual
  Quantization}. In \bibinfo{booktitle}{\emph{Proceedings of the IEEE/CVF
  Conference on Computer Vision and Pattern Recognition}}.
\newblock


\bibitem[Lee et~al\mbox{.}(2019)]%
        {lee2019melu}
\bibfield{author}{\bibinfo{person}{Hoyeop Lee}, \bibinfo{person}{Jinbae Im},
  \bibinfo{person}{Seongwon Jang}, \bibinfo{person}{Hyunsouk Cho}, {and}
  \bibinfo{person}{Sehee Chung}.} \bibinfo{year}{2019}\natexlab{}.
\newblock \showarticletitle{MeLU: Meta-Learned User Preference Estimator for
  Cold-Start Recommendation}. In \bibinfo{booktitle}{\emph{Proceedings of the
  ACM SIGKDD International Conference on Knowledge Discovery and Data Mining}}.
\newblock


\bibitem[Li et~al\mbox{.}(2023)]%
        {li2023recformer}
\bibfield{author}{\bibinfo{person}{Jiacheng Li}, \bibinfo{person}{Ming Wang},
  \bibinfo{person}{Jin Li}, \bibinfo{person}{Jinmiao Fu}, \bibinfo{person}{Xin
  Shen}, \bibinfo{person}{Jingbo Shang}, {and} \bibinfo{person}{Julian
  McAuley}.} \bibinfo{year}{2023}\natexlab{}.
\newblock \showarticletitle{Text Is All You Need: Learning Language
  Representations for Sequential Recommendation}. In
  \bibinfo{booktitle}{\emph{Proceedings of the ACM SIGKDD International
  Conference on Knowledge Discovery and Data Mining}}.
\newblock


\bibitem[Li et~al\mbox{.}(2026)]%
        {li2026archetype}
\bibfield{author}{\bibinfo{person}{Yifan Li}, \bibinfo{person}{Jiahong Liu},
  \bibinfo{person}{Xinni Zhang}, \bibinfo{person}{Hao Chen},
  \bibinfo{person}{Yankai Chen}, \bibinfo{person}{Wenhao Yu},
  \bibinfo{person}{Jianting Chen}, {and} \bibinfo{person}{Irwin King}.}
  \bibinfo{year}{2026}\natexlab{}.
\newblock \showarticletitle{Generative Archetype-Grounded Item Representations
  for Sequential Recommendation}. In \bibinfo{booktitle}{\emph{Proceedings of
  the ACM Web Conference}}.
\newblock


\bibitem[Liu et~al\mbox{.}(2019)]%
        {liu2019ralm}
\bibfield{author}{\bibinfo{person}{Yudan Liu}, \bibinfo{person}{Kaikai Ge},
  \bibinfo{person}{Xu Zhang}, {and} \bibinfo{person}{Leyu Lin}.}
  \bibinfo{year}{2019}\natexlab{}.
\newblock \showarticletitle{Real-time Attention Based Look-alike Model for
  Recommender System}. In \bibinfo{booktitle}{\emph{Proceedings of the ACM
  SIGKDD International Conference on Knowledge Discovery and Data Mining}}.
\newblock


\bibitem[Radford et~al\mbox{.}(2021)]%
        {radford2021clip}
\bibfield{author}{\bibinfo{person}{Alec Radford}, \bibinfo{person}{Jong~Wook
  Kim}, \bibinfo{person}{Chris Hallacy}, \bibinfo{person}{Aditya Ramesh},
  \bibinfo{person}{Gabriel Goh}, \bibinfo{person}{Sandhini Agarwal},
  \bibinfo{person}{Girish Sastry}, \bibinfo{person}{Amanda Askell},
  \bibinfo{person}{Pamela Mishkin}, \bibinfo{person}{Jack Clark},
  \bibinfo{person}{Gretchen Krueger}, {and} \bibinfo{person}{Ilya Sutskever}.}
  \bibinfo{year}{2021}\natexlab{}.
\newblock \showarticletitle{{Learning Transferable Visual Models From Natural
  Language Supervision}}. In \bibinfo{booktitle}{\emph{Proceedings of the
  International Conference on Machine Learning}}.
\newblock


\bibitem[Rajput et~al\mbox{.}(2023)]%
        {rajput2023tiger}
\bibfield{author}{\bibinfo{person}{Shashank Rajput}, \bibinfo{person}{Nikhil
  Mehta}, \bibinfo{person}{Anima Singh}, \bibinfo{person}{Raghunandan
  Keshavan}, \bibinfo{person}{Trung Vu}, \bibinfo{person}{Lukasz Heldt},
  \bibinfo{person}{Lichan Hong}, \bibinfo{person}{Yi Tay},
  \bibinfo{person}{Vinh~Q. Tran}, \bibinfo{person}{Jonah Samost},
  \bibinfo{person}{Maciej Kula}, \bibinfo{person}{Ed~H. Chi}, {and}
  \bibinfo{person}{Maheswaran Sathiamoorthy}.} \bibinfo{year}{2023}\natexlab{}.
\newblock \showarticletitle{Recommender Systems with Generative Retrieval}. In
  \bibinfo{booktitle}{\emph{Proceedings of the Conference on Neural Information
  Processing Systems}}.
\newblock


\bibitem[Robertson and Zaragoza(2009)]%
        {bm25framework}
\bibfield{author}{\bibinfo{person}{Stephen Robertson} {and}
  \bibinfo{person}{Hugo Zaragoza}.} \bibinfo{year}{2009}\natexlab{}.
\newblock \showarticletitle{The Probabilistic Relevance Framework: {BM25} and
  Beyond}.
\newblock \bibinfo{journal}{\emph{Foundations and Trends in Information
  Retrieval}} \bibinfo{volume}{3}, \bibinfo{number}{4} (\bibinfo{year}{2009}),
  \bibinfo{pages}{333--389}.
\newblock
\href{https://doi.org/10.1561/1500000019}{doi:\nolinkurl{10.1561/1500000019}}


\bibitem[Sun et~al\mbox{.}(2019)]%
        {sun2019bert4rec}
\bibfield{author}{\bibinfo{person}{Fei Sun}, \bibinfo{person}{Jun Liu},
  \bibinfo{person}{Jian Wu}, \bibinfo{person}{Changhua Pei},
  \bibinfo{person}{Xiao Lin}, \bibinfo{person}{Wenwu Ou}, {and}
  \bibinfo{person}{Peng Jiang}.} \bibinfo{year}{2019}\natexlab{}.
\newblock \showarticletitle{BERT4Rec: Sequential Recommendation with
  Bidirectional Encoder Representations from Transformer}. In
  \bibinfo{booktitle}{\emph{Proceedings of the ACM International Conference on
  Information and Knowledge Management}}.
\newblock


\bibitem[Sun et~al\mbox{.}(2026)]%
        {sun2026unisgr}
\bibfield{author}{\bibinfo{person}{Jiawei Sun}, \bibinfo{person}{Jun Yang},
  \bibinfo{person}{Ziyue Guo}, \bibinfo{person}{Dongyue Xu},
  \bibinfo{person}{Jianan Yan}, \bibinfo{person}{Lifang Deng}, {and}
  \bibinfo{person}{Xiaoyi Zeng}.} \bibinfo{year}{2026}\natexlab{}.
\newblock \showarticletitle{{UniSGR}: Unified Framework for Semantic {ID}
  Generation and Ranking}.
\newblock \bibinfo{journal}{\emph{arXiv preprint arXiv:2607.04068}}
  (\bibinfo{year}{2026}).
\newblock
\href{https://doi.org/10.48550/arXiv.2607.04068}{doi:\nolinkurl{10.48550/arXiv.2607.04068}}


\bibitem[Tay et~al\mbox{.}(2022)]%
        {tay2022dsi}
\bibfield{author}{\bibinfo{person}{Yi Tay}, \bibinfo{person}{Vinh~Q. Tran},
  \bibinfo{person}{Mostafa Dehghani}, \bibinfo{person}{Jianmo Ni},
  \bibinfo{person}{Dara Bahri}, \bibinfo{person}{Harsh Mehta},
  \bibinfo{person}{Zhen Qin}, \bibinfo{person}{Kai Hui}, \bibinfo{person}{Zhe
  Zhao}, \bibinfo{person}{Jai Gupta}, \bibinfo{person}{Tal Schuster},
  \bibinfo{person}{William~W. Cohen}, {and} \bibinfo{person}{Donald Metzler}.}
  \bibinfo{year}{2022}\natexlab{}.
\newblock \showarticletitle{Transformer Memory as a Differentiable Search
  Index}. In \bibinfo{booktitle}{\emph{Proceedings of the Conference on Neural
  Information Processing Systems}}.
\newblock


\bibitem[van~den Oord et~al\mbox{.}(2017)]%
        {oord2017vqvae}
\bibfield{author}{\bibinfo{person}{Aaron van~den Oord}, \bibinfo{person}{Oriol
  Vinyals}, {and} \bibinfo{person}{Koray Kavukcuoglu}.}
  \bibinfo{year}{2017}\natexlab{}.
\newblock \showarticletitle{{Neural Discrete Representation Learning}}. In
  \bibinfo{booktitle}{\emph{Proceedings of the Conference on Neural Information
  Processing Systems}}.
\newblock


\bibitem[Volkovs et~al\mbox{.}(2017)]%
        {volkovs2017dropoutnet}
\bibfield{author}{\bibinfo{person}{Maksims Volkovs}, \bibinfo{person}{Guangwei
  Yu}, {and} \bibinfo{person}{Tomi Poutanen}.} \bibinfo{year}{2017}\natexlab{}.
\newblock \showarticletitle{{DropoutNet}: Addressing Cold Start in Recommender
  Systems}. In \bibinfo{booktitle}{\emph{Proceedings of the Conference on
  Neural Information Processing Systems}}.
\newblock
\urldef\tempurl%
\url{https://papers.nips.cc/paper_files/paper/2017/hash/dbd22ba3bd0df8f385bdac3e9f8be207-Abstract.html}
\showURL{%
\tempurl}


\bibitem[Wang et~al\mbox{.}(2021)]%
        {dcnv22021}
\bibfield{author}{\bibinfo{person}{Ruoxi Wang}, \bibinfo{person}{Rakesh
  Shivanna}, \bibinfo{person}{Derek~Z. Cheng}, \bibinfo{person}{Sagar Jain},
  \bibinfo{person}{Dong Lin}, \bibinfo{person}{Lichan Hong}, {and}
  \bibinfo{person}{Ed~H. Chi}.} \bibinfo{year}{2021}\natexlab{}.
\newblock \showarticletitle{{DCN V2}: Improved Deep \& Cross Network and
  Practical Lessons for Web-scale Learning to Rank Systems}. In
  \bibinfo{booktitle}{\emph{WWW}}. \bibinfo{pages}{1785--1797}.
\newblock


\bibitem[Wang et~al\mbox{.}(2024)]%
        {wang2024letter}
\bibfield{author}{\bibinfo{person}{Wenjie Wang}, \bibinfo{person}{Honghui Bao},
  \bibinfo{person}{Xinyu Lin}, \bibinfo{person}{Jizhi Zhang},
  \bibinfo{person}{Yongqi Li}, \bibinfo{person}{Fuli Feng},
  \bibinfo{person}{See-Kiong Ng}, {and} \bibinfo{person}{Tat-Seng Chua}.}
  \bibinfo{year}{2024}\natexlab{}.
\newblock \showarticletitle{Learnable Item Tokenization for Generative
  Recommendation}. In \bibinfo{booktitle}{\emph{Proceedings of the ACM
  International Conference on Information and Knowledge Management}}.
\newblock
\urldef\tempurl%
\url{https://arxiv.org/abs/2405.07314}
\showURL{%
\tempurl}


\bibitem[Zhai et~al\mbox{.}(2024)]%
        {zhai2024hstu}
\bibfield{author}{\bibinfo{person}{Jiaqi Zhai}, \bibinfo{person}{Lucy Liao},
  \bibinfo{person}{Xing Liu}, \bibinfo{person}{Yueming Wang},
  \bibinfo{person}{Rui Li}, \bibinfo{person}{Xuan Cao}, \bibinfo{person}{Leon
  Gao}, \bibinfo{person}{Zhaojie Gong}, \bibinfo{person}{Fangda Gu},
  \bibinfo{person}{Jiayuan He}, \bibinfo{person}{Yinghai Lu}, {and}
  \bibinfo{person}{Yu Shi}.} \bibinfo{year}{2024}\natexlab{}.
\newblock \showarticletitle{Actions Speak Louder than Words: Trillion-Parameter
  Sequential Transducers for Generative Recommendations}. In
  \bibinfo{booktitle}{\emph{Proceedings of the International Conference on
  Machine Learning}}.
\newblock


\bibitem[Zhao et~al\mbox{.}(2022)]%
        {zhao2022cvar}
\bibfield{author}{\bibinfo{person}{Xu Zhao}, \bibinfo{person}{Yi Ren},
  \bibinfo{person}{Ying Du}, \bibinfo{person}{Shenzheng Zhang}, {and}
  \bibinfo{person}{Nian Wang}.} \bibinfo{year}{2022}\natexlab{}.
\newblock \showarticletitle{Improving Item Cold-start Recommendation via
  Model-agnostic Conditional Variational Autoencoder}. In
  \bibinfo{booktitle}{\emph{Proceedings of the International ACM SIGIR
  Conference on Research and Development in Information Retrieval}}.
\newblock


\bibitem[Zheng et~al\mbox{.}(2024)]%
        {zheng2023lcrec}
\bibfield{author}{\bibinfo{person}{Bowen Zheng}, \bibinfo{person}{Yupeng Hou},
  \bibinfo{person}{Hongyu Lu}, \bibinfo{person}{Yu Chen},
  \bibinfo{person}{Wayne~Xin Zhao}, \bibinfo{person}{Ming Chen}, {and}
  \bibinfo{person}{Ji-Rong Wen}.} \bibinfo{year}{2024}\natexlab{}.
\newblock \showarticletitle{Adapting Large Language Models by Integrating
  Collaborative Semantics for Recommendation}. In
  \bibinfo{booktitle}{\emph{Proceedings of the IEEE International Conference on
  Data Engineering}}.
\newblock


\bibitem[Zhou et~al\mbox{.}(2025a)]%
        {onerec2025}
\bibfield{author}{\bibinfo{person}{Guorui Zhou}, \bibinfo{person}{Jiaxin Deng},
  \bibinfo{person}{Jinghao Zhang}, {et~al\mbox{.}}}
  \bibinfo{year}{2025}\natexlab{a}.
\newblock \showarticletitle{{OneRec Technical Report}}.
\newblock \bibinfo{journal}{\emph{arXiv preprint arXiv:2506.13695}}
  (\bibinfo{year}{2025}).
\newblock
\href{https://doi.org/10.48550/arXiv.2506.13695}{doi:\nolinkurl{10.48550/arXiv.2506.13695}}


\bibitem[Zhou et~al\mbox{.}(2025b)]%
        {onerecv22025}
\bibfield{author}{\bibinfo{person}{Guorui Zhou}, \bibinfo{person}{Hengrui Hu},
  \bibinfo{person}{Hongtao Cheng}, {et~al\mbox{.}}}
  \bibinfo{year}{2025}\natexlab{b}.
\newblock \showarticletitle{{OneRec-V2 Technical Report}}.
\newblock \bibinfo{journal}{\emph{arXiv preprint arXiv:2508.20900}}
  (\bibinfo{year}{2025}).
\newblock
\href{https://doi.org/10.48550/arXiv.2508.20900}{doi:\nolinkurl{10.48550/arXiv.2508.20900}}


\bibitem[Zhu et~al\mbox{.}(2018)]%
        {zhu2018tdm}
\bibfield{author}{\bibinfo{person}{Han Zhu}, \bibinfo{person}{Xiang Li},
  \bibinfo{person}{Pengye Zhang}, \bibinfo{person}{Guozheng Li},
  \bibinfo{person}{Jie He}, \bibinfo{person}{Han Li}, {and}
  \bibinfo{person}{Kun Gai}.} \bibinfo{year}{2018}\natexlab{}.
\newblock \showarticletitle{Learning Tree-based Deep Model for Recommender
  Systems}. In \bibinfo{booktitle}{\emph{Proceedings of the ACM SIGKDD
  International Conference on Knowledge Discovery and Data Mining}}.
\newblock
\urldef\tempurl%
\url{https://arxiv.org/abs/1801.02294}
\showURL{%
\tempurl}


\bibitem[Zhu et~al\mbox{.}(2021)]%
        {zhu2021mwuf}
\bibfield{author}{\bibinfo{person}{Yongchun Zhu}, \bibinfo{person}{Ruobing
  Xie}, \bibinfo{person}{Fuzhen Zhuang}, \bibinfo{person}{Kaikai Ge},
  \bibinfo{person}{Ying Sun}, \bibinfo{person}{Xu Zhang}, \bibinfo{person}{Leyu
  Lin}, {and} \bibinfo{person}{Juan Cao}.} \bibinfo{year}{2021}\natexlab{}.
\newblock \showarticletitle{Learning to Warm Up Cold Item Embeddings for
  Cold-start Recommendation with Meta Scaling and Shifting Networks}. In
  \bibinfo{booktitle}{\emph{Proceedings of the International ACM SIGIR
  Conference on Research and Development in Information Retrieval}}.
\newblock


\end{thebibliography}

\FloatBarrier
\appendix
\section{Validation and Training Diagnostics}
\label{app:legacy}
\begin{table*}[!t]
\centering\small
\caption{\textbf{Offline retrieval on 16,226 videos.} H, R and N denote Hit, Recall and NDCG (\%). All baselines and natural SFT use the same 32.58M training videos. Neural baselines average three seeds. Bold marks column maxima. Arrows show the change from full-data DSSM to natural SFT in percentage points (pp), computed before rounding.}
\label{tab:shared_panel}
\setlength{\tabcolsep}{5.4pt}\renewcommand{\arraystretch}{1.04}
\begin{tabular*}{\textwidth}{@{\extracolsep{\fill}}l*{12}{r}@{}}
\toprule
\rowcolor{tableHeader}\textbf{Model} & \multicolumn{6}{c}{\textbf{Content only (Type1)}} & \multicolumn{6}{c}{\textbf{With history (Type2)}} \\
\cmidrule(lr){2-7}\cmidrule(l){8-13}
 & \multicolumn{3}{c}{\cellcolor{tableOrderBg}\textbf{Order}} & \multicolumn{3}{c}{\cellcolor{tableClickBg}\textbf{Click/cart}} & \multicolumn{3}{c}{\cellcolor{tableOrderBg}\textbf{Order}} & \multicolumn{3}{c}{\cellcolor{tableClickBg}\textbf{Click/cart}} \\
 & H@1 & R@10 & N@10 & H@1 & R@10 & N@10 & H@1 & R@10 & N@10 & H@1 & R@10 & N@10 \\
\midrule
Behaviour popularity & 0.00 & 0.71 & 0.30 & 0.43 & 1.04 & 0.64 & 0.05 & 0.78 & 0.33 & 0.50 & 0.89 & 0.63 \\
BM25 voting & 2.33 & 3.32 & 2.49 & 2.13 & 3.29 & 2.43 & 0.63 & 2.60 & 1.55 & 3.17 & 4.35 & 3.35 \\
fastText-style & 2.79 & 5.59 & 3.82 & 2.27 & 4.43 & 3.05 & 2.19 & 6.94 & 4.26 & 3.67 & 6.18 & 4.55 \\
DCN-V2 & 2.84 & 5.22 & 3.68 & 2.21 & 4.33 & 2.94 & 2.38 & 7.13 & 4.31 & 3.72 & 6.10 & 4.53 \\
MLP (31M) & 3.05 & 5.42 & 3.76 & 2.20 & 4.34 & 2.96 & 2.10 & 7.06 & 4.18 & 3.70 & 6.06 & 4.48 \\
MLP (62M) & 2.95 & 5.19 & 3.68 & 2.26 & 4.38 & 2.99 & 2.19 & 6.86 & 4.16 & 3.71 & 6.07 & 4.51 \\
Hierarchical MLP & 3.20 & 5.39 & 3.76 & 2.35 & 4.45 & 3.07 & 2.29 & 7.16 & 4.27 & 3.93 & 6.26 & 4.66 \\
DSSM two-tower & 3.36 & 5.83 & 4.04 & 2.34 & 4.25 & 3.00 & 2.28 & 7.16 & 4.33 & 3.95 & 6.19 & 4.62 \\
\midrule
Original SFT & 2.33 & 4.81 & 3.20 & 2.47 & 4.30 & 3.10 & 3.57 & 9.02 & 6.06 & 3.46 & 6.11 & 4.50 \\
Text-only SFT & 1.86 & 5.23 & 3.41 & 2.45 & 4.45 & 3.20 & 3.68 & 8.96 & 5.91 & 3.80 & 6.32 & 4.71 \\
Conditioned (original data) & 2.79 & 5.64 & 3.85 & 2.45 & 4.46 & 3.18 & 4.04 & 10.53 & 6.99 & 4.05 & 6.47 & 4.80 \\
Conditioned (30\% order) & \textbf{3.72} & 6.37 & 4.53 & 2.78 & 5.10 & 3.58 & 5.72 & \textbf{12.11} & 8.46 & 4.64 & 7.02 & 5.29 \\
Conditioned (60\% order) & \textbf{3.72} & 6.40 & 4.60 & 2.12 & 4.01 & 2.78 & 5.46 & 11.41 & 8.11 & 3.98 & 6.20 & 4.61 \\
\rowcolor{methodHighlight}
\textcolor{tableMethod}{\textbf{ColdCast (natural SFT)}} & 3.26 & \textbf{7.04} & \textbf{4.92} & \textbf{3.05} & \textbf{5.53} & \textbf{3.87} & \textbf{5.93} & 12.05 & \textbf{8.57} & \textbf{4.93} & \textbf{7.40} & \textbf{5.62} \\
$\Delta$ vs.\ DSSM (pp) & \loss{0.10} & \gain{1.21} & \gain{0.89} & \gain{0.71} & \gain{1.29} & \gain{0.87} & \gain{3.66} & \gain{4.89} & \gain{4.24} & \gain{0.98} & \gain{1.21} & \gain{1.01} \\
\bottomrule
\end{tabular*}
\end{table*}

\subsection{Data and Evaluation Metrics}
\label{sec:settings}

\paragraph{Offline evaluation.}
We hash video IDs (SHA-256, seed 42, $2\%$ validation), grouping
all windows of a video. Time, creator, product and SKU can overlap.
From the first 10,000 validation rows per input type we exclude
3,016 of 19,242 videos present in earlier training exports. The
16,226 retained videos form a common panel. We score each
behaviour on its nonempty target rows. Targets may overlap.
We select and evaluate generative checkpoints on this same split. Paired 95\%
intervals resample whole videos 4,000 times.

\paragraph{Offline metrics.}
We retain up to 16 cells, prioritising buyers before carts and clicks.
Type2 uses purchase-preferred cuts and up to 15 subsequent events.
Recall excludes dropped targets. $P_{10}$ holds up to ten distinct
complete USIDs in rank order.
Hit@1 tests whether the first code belongs to the logged target set $Y$.
Recall@10 is $|P_{10}\cap Y|/|Y|$. NDCG@10 uses binary relevance, logarithmic
discounts and ideal-ranking normalisation. We report row means in percent.
These metrics measure logged-target recovery under historical exposure,
without propensity weighting or stratification by exposure support.

\subsection{Predicting Audience Codes}
\label{sec:task_results}
\label{sec:main}

\paragraph{Full-data comparison.}
We predict audiences for videos over the same 262,144 cells.
Table~\ref{tab:shared_panel} uses all 34,648,535 natural training
rows from 32,584,707 videos for natural SFT and every baseline.
Popularity ranks weighted labels. BM25~\cite{bm25framework}
transfers labels from similar records. Learned alternatives include
mean-pooling (fastText-style~\cite{fasttext2017}), DCN-V2~\cite{dcnv22021},
flat and hierarchical MLPs and a DSSM-style two-tower
scorer~\cite{dssm2013}. We average three seeds after scoring each.
The six Qwen3-VL-2B configurations use text at test time and free
beam 20. Original SFT trained with images. The conditioned model adds
task tokens, overlapping branches and task supervision. Revised recipes
change text completeness, history and sampling.

\paragraph{Effect of two-tower model size.}
In Figure~\ref{fig:scaling}a, training DSSM on all videos instead of a $10\%$ hash sample raises
Type2 order Recall@10 from $6.12$ to $7.16\%$. Natural SFT reaches
$12.05\%$, a $4.89$ percentage point (pp) gain ($[3.73,6.09]$).
On Type1 the gap is narrower ($+1.21$ pp, $[0.01,2.45]$).
For click/cart, gains over the hierarchical MLP are $1.08$ and
$1.14$ pp. The 18.4M-parameter DSSM also competes at the very first position
($3.36\%$ versus $3.26\%$ order Hit@1 on Type1). The offline comparison spans models with different
pretraining, capacity and optimisation. Pointwise intervals
condition on the selected checkpoints.

Both models miss all seven Type1 order rows with unseen
products. The results primarily concern new videos of known
products (Appendix~\ref{app:detail}).

\paragraph{Writable codes.}
Free beam 100 produces only 49.49 distinct valid codes on average.
Its disadvantage to DSSM reverses when DSSM is truncated to
the same per-input length (Figure~\ref{fig:reversal} and
Table~\ref{tab:budget}). The matching step uses the length observed after decoding.

\paragraph{Training choices.}
\label{sec:ablations}
\label{sec:design_results}
\label{sec:sampling}
\label{sec:configuration_results}

On the original data the conditioning recipe gains $1.57$ pp
in Type2 order recall ($[0.70,2.51]$). Natural sampling leads
NDCG@10 in all four settings (Appendix~\ref{app:loss}).

\subsection{History and Copying on Validation}

\begin{figure*}[!t]
\centering
\begin{tikzpicture}[x=1cm,y=1cm,font=\sffamily\footnotesize,every node/.style={inner sep=1pt}]
\node[anchor=west,font=\sffamily\small\bfseries] at (0,2.72) {(a) Training volume and Recall@10 (\%)};
\node[anchor=west,font=\sffamily\small\bfseries] at (8.86,2.72) {(b) Effect of retaining history on Recall@10 (pp)};
\draw[gridGray] (8.55,-.05)--(8.55,2.9);
\foreach \x in {0,3,6,9,12}{
 \draw[gridGray] ({2.05+.39*\x},.33)--({2.05+.39*\x},2.05);
 \node[below] at ({2.05+.39*\x},.30) {\x};}
\foreach \x in {0,1,2,3,4,5}{
 \draw[gridGray] ({10.67+.706*\x},.33)--({10.67+.706*\x},2.05);
 \node[below] at ({10.67+.706*\x},.30) {\x};}
\draw[plotGray] (10.67,.33)--(10.67,2.05);
\node[anchor=west,text=plotGray] at (0,2.28) {$\circ$ DSSM 10\%};
\node[anchor=west,text=tableMethod] at (2.25,2.28) {$\blacksquare$ DSSM 100\%};
\node[anchor=west,text=gainInk] at (4.84,2.28) {$\blacklozenge$ ColdCast 100\%};
\node[anchor=west,text=plotGray] at (8.86,2.28) {Type2, constrained beam 10};
\node[anchor=east,text=plotGray] at (16.98,2.28) {Gain [95\% CI]};
\node[anchor=west] at (0,1.87) {T1 order};
\draw[plotGray!70,line width=.9pt] (4.08306961,1.87)--(4.79402674,1.87);
\draw[plotGray,fill=white,line width=.7pt] (4.08306961,1.87) circle (1.55pt);
\fill[tableMethod] (4.32193876,1.87) ++(-1.55pt,-1.55pt) rectangle ++(3.1pt,3.1pt);
\fill[gainInk] (4.79402674,1.87) ++(0,2.45pt)--++(2.45pt,-2.45pt)--++(-2.45pt,-2.45pt)--++(-2.45pt,2.45pt)--cycle;
\node[anchor=west,text=gainInk,font=\bfseries\sffamily\footnotesize] at (4.934026739999999,1.87) {7.04};
\node[anchor=west] at (0,1.4200000000000002) {T2 order};
\draw[plotGray!70,line width=.9pt] (4.436288319999999,1.4200000000000002)--(6.74930734,1.4200000000000002);
\draw[plotGray,fill=white,line width=.7pt] (4.436288319999999,1.4200000000000002) circle (1.55pt);
\fill[tableMethod] (4.84410196,1.4200000000000002) ++(-1.55pt,-1.55pt) rectangle ++(3.1pt,3.1pt);
\fill[gainInk] (6.74930734,1.4200000000000002) ++(0,2.45pt)--++(2.45pt,-2.45pt)--++(-2.45pt,-2.45pt)--++(-2.45pt,2.45pt)--cycle;
\node[anchor=west,text=gainInk,font=\bfseries\sffamily\footnotesize] at (6.889307339999999,1.4200000000000002) {12.05};
\node[anchor=west] at (0,0.9700000000000001) {T1 click/cart};
\draw[plotGray!70,line width=.9pt] (3.6227705500000003,0.9700000000000001)--(4.20805486,0.9700000000000001);
\draw[plotGray,fill=white,line width=.7pt] (3.6227705500000003,1.0510000000000002) circle (1.55pt);
\fill[tableMethod] (3.70676641,0.8890000000000001) ++(-1.55pt,-1.55pt) rectangle ++(3.1pt,3.1pt);
\fill[gainInk] (4.20805486,0.9700000000000001) ++(0,2.45pt)--++(2.45pt,-2.45pt)--++(-2.45pt,-2.45pt)--++(-2.45pt,2.45pt)--cycle;
\node[anchor=west,text=gainInk,font=\bfseries\sffamily\footnotesize] at (4.3480548599999995,0.9700000000000001) {5.53};
\node[anchor=west] at (0,0.52) {T2 click/cart};
\draw[plotGray!70,line width=.9pt] (4.34133892,0.52)--(4.93757131,0.52);
\draw[plotGray,fill=white,line width=.7pt] (4.34133892,0.601) circle (1.55pt);
\fill[tableMethod] (4.46452861,0.439) ++(-1.55pt,-1.55pt) rectangle ++(3.1pt,3.1pt);
\fill[gainInk] (4.93757131,0.52) ++(0,2.45pt)--++(2.45pt,-2.45pt)--++(-2.45pt,-2.45pt)--++(-2.45pt,2.45pt)--cycle;
\node[anchor=west,text=gainInk,font=\bfseries\sffamily\footnotesize] at (5.07757131,0.52) {7.40};
\node[anchor=west] at (8.86,1.87) {Order};
\draw[tableMethod,thick] (12.812150848,1.87) -- (14.393128418,1.87);
\draw[tableMethod] (12.812150848,1.7950000000000002)--(12.812150848,1.945) (14.393128418,1.7950000000000002)--(14.393128418,1.945);
\fill[tableMethod] (13.592401574,1.87) circle (2pt);
\node[anchor=east] at (16.98,1.87) {\gain{4.14} [3.03, 5.27]};
\node[anchor=west] at (8.86,1.4200000000000002) {Cart};
\draw[tableMethod,thick] (11.037260494,1.4200000000000002) -- (11.965576364,1.4200000000000002);
\draw[tableMethod] (11.037260494,1.3450000000000002)--(11.037260494,1.495) (11.965576364,1.3450000000000002)--(11.965576364,1.495);
\fill[tableMethod] (11.496680816,1.4200000000000002) circle (2pt);
\node[anchor=east] at (16.98,1.4200000000000002) {\gain{1.17} [0.52, 1.84]};
\node[anchor=west] at (8.86,0.9700000000000001) {Click};
\draw[tableMethod,thick] (11.120005106,0.9700000000000001) -- (11.491610324,0.9700000000000001);
\draw[tableMethod] (11.120005106,0.8950000000000001)--(11.120005106,1.0450000000000002) (11.491610324,0.8950000000000001)--(11.491610324,1.0450000000000002);
\fill[tableMethod] (11.307774984,0.9700000000000001) circle (2pt);
\node[anchor=east] at (16.98,0.9700000000000001) {\gain{0.90} [0.64, 1.16]};
\node[anchor=west] at (8.86,0.52) {Click/cart};
\draw[tableMethod,thick] (11.12651019,0.52) -- (11.47296204,0.52);
\draw[tableMethod] (11.12651019,0.445)--(11.12651019,0.595) (11.47296204,0.445)--(11.47296204,0.595);
\fill[tableMethod] (11.295768042,0.52) circle (2pt);
\node[anchor=east] at (16.98,0.52) {\gain{0.89} [0.65, 1.14]};
\end{tikzpicture}
\caption{\textbf{Training scale and history ablation.}
(a) Table~\ref{tab:shared_panel} with an additional 10\% DSSM training subset.
(b) Paired changes when restoring the filtered history on the same prompts.
The beam-ten diagnostic uses a different decoding rule from panel (a).}
\label{fig:scaling}
\Description{Increasing the two-tower training sample improves all four recall rates.
Keeping history with weights fixed gives the largest gain for orders, 4.14 percentage points.}
\end{figure*}
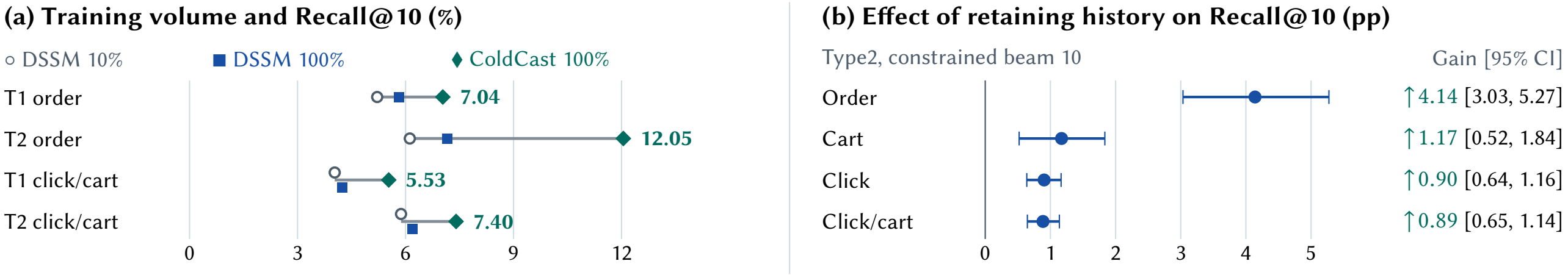

\paragraph{Interaction history ablation.}
We remove only the history from each Type2 prompt,
holding weights and targets fixed and returning ten distinct codes
with constrained beam ten. Keeping history (Figure~\ref{fig:scaling}b) raises order recall from
$8.71$ to $12.85\%$ ($+4.14$ pp, $[3.03,5.27]$) and click/cart from
$6.93$ to $7.81\%$ ($+0.89$ pp, $[0.65,1.14]$). Removal can shift the input distribution.
In the separate free-beam test, crediting only hits absent from
history while retaining all targets gives $5.11/6.26\%$ order and
click/cart recall. Future-dependent filtering changes about half of the
order histories, motivating a replay with stored inputs.

\paragraph{Recent audience reuse with a two-tower model.}
On filtered histories Copy5 raises DSSM order recall from
$7.16$ to $10.76\%$ but lowers click/cart recall from $6.19$
to $5.70\%$ (Figure~\ref{fig:copybudget}).

\section{Behaviour-Conditioned Data and Evaluation}
\label{app:task_repro}\label{app:inputs}
\begin{table*}[t]
\centering
\small
\setlength{\tabcolsep}{5pt}
\caption{\textbf{Additional retrieval coverage.} Hit@10 and Recall@20 (\%), rescored from the same frozen predictions and common evaluation subset as Table~\ref{tab:shared_panel}. T1/T2 denote content-only/history-conditioned inputs. Bold marks maxima. Shading denotes natural SFT.}
\label{tab:retrieval_coverage}
\begin{tabularx}{\textwidth}{@{}>{\hsize=2.6\hsize\linewidth=\hsize\raggedright\arraybackslash}X*{8}{>{\hsize=.8\hsize\linewidth=\hsize\raggedleft\arraybackslash}X}@{}}
\toprule
\rowcolor{tableHeader} Model & \multicolumn{4}{c}{Order} & \multicolumn{4}{c}{Click/cart} \\
\cmidrule(lr){2-5}\cmidrule(l){6-9}
& \multicolumn{2}{c}{Hit@10 $\uparrow$} & \multicolumn{2}{c}{Recall@20 $\uparrow$} & \multicolumn{2}{c}{Hit@10 $\uparrow$} & \multicolumn{2}{c}{Recall@20 $\uparrow$} \\
& T1 & T2 & T1 & T2 & T1 & T2 & T1 & T2 \\
\midrule
Behaviour popularity & 1.55 & 0.89 & 1.10 & 1.53 & 2.46 & 2.74 & 1.71 & 1.43 \\
MLP (31M) & 9.66 & 9.00 & 7.42 & 9.60 & 9.22 & 15.98 & 6.29 & 8.60 \\
Hierarchical MLP & 9.46 & 9.09 & 7.97 & 10.49 & 9.51 & 16.39 & \textbf{6.43} & \textbf{8.94} \\
DSSM two-tower & 10.13 & 9.09 & \textbf{8.37} & 10.04 & 9.28 & 16.25 & 6.42 & 8.87 \\
Original SFT & 8.68 & 11.13 & 5.46 & 9.69 & 9.34 & 16.26 & 4.87 & 6.92 \\
Text-only SFT & 9.30 & 11.08 & 5.79 & 9.93 & 9.58 & 16.60 & 4.96 & 7.12 \\
\addlinespace[3pt]
Conditioned (original data) & 9.77 & 12.82 & 6.10 & 11.15 & 9.59 & 16.88 & 5.04 & 7.24 \\
Conditioned (30\% order) & 10.85 & \textbf{14.86} & 7.65 & 12.80 & 10.52 & 18.06 & 5.68 & 7.83 \\
Conditioned (60\% order) & 11.16 & 14.02 & 6.92 & 12.50 & 8.89 & 16.05 & 4.66 & 6.97 \\
\rowcolor{methodHighlight}
\textbf{ColdCast (natural SFT)} & \textbf{12.09} & 14.76 & 7.78 & \textbf{12.82} & \textbf{11.33} & \textbf{18.76} & 5.99 & 8.19 \\
\bottomrule
\end{tabularx}
\end{table*}

\begin{table*}[t]
\centering
\small
\setlength{\tabcolsep}{3pt}
\renewcommand{\arraystretch}{1.12}
\caption{\textbf{Training-design effects on the original data.} Conditioned model minus Text-only SFT, in percentage points with paired 95\% intervals. The combined treatment adds behaviour conditioning, overlapping-label expansion, and auxiliary task supervision. Bold positive differences have intervals excluding zero; absolute scores are in Table~\ref{tab:shared_panel}.}
\label{tab:training_design}
\begin{tabular*}{\textwidth}{@{\extracolsep{\fill}}ll*{3}{rr}@{}}
\toprule
\rowcolor{tableHeader}
\textbf{Behaviour} & \textbf{Input} & \multicolumn{2}{c}{\cellcolor{tableOrderBg}$\boldsymbol{\Delta}$\textbf{Hit@1} [95\% CI]} & \multicolumn{2}{c}{\cellcolor{tableClickBg}$\boldsymbol{\Delta}$\textbf{Recall@10} [95\% CI]} & \multicolumn{2}{c}{\cellcolor{tableHistoryBg}$\boldsymbol{\Delta}$\textbf{NDCG@10} [95\% CI]} \\
\midrule
\textbf{Order} & Content only & +0.93 & $[-0.16,\,+2.02]$ & +0.40 & $[-0.54,\,+1.38]$ & +0.44 & $[-0.15,\,+1.08]$ \\
 & $+$ history & +0.37 & $[-0.32,\,+1.07]$ & \textcolor{tablePositive}{\textbf{+1.57}} & $[+0.70,\,+2.51]$ & \textcolor{tablePositive}{\textbf{+1.07}} & $[+0.54,\,+1.65]$ \\
\addlinespace[2pt]
\textbf{Click/cart} & Content only & +0.00 & $[-0.18,\,+0.18]$ & +0.01 & $[-0.18,\,+0.20]$ & -0.03 & $[-0.13,\,+0.07]$ \\
 & $+$ history & +0.25 & $[-0.02,\,+0.54]$ & +0.15 & $[-0.06,\,+0.34]$ & +0.09 & $[-0.04,\,+0.21]$ \\
\bottomrule
\end{tabular*}
\end{table*}

\begin{table*}[t]
\centering
\small
\setlength{\tabcolsep}{3pt}
\renewcommand{\arraystretch}{1.10}
\caption{\textbf{Sampling-recipe tradeoffs.} Natural minus each order-enriched comparator, in percentage points with paired 95\% intervals. Positive values favour natural; bold gains have intervals excluding zero. All recipes use the revised corpus construction and unit tier weights, with one-epoch schedules and different update budgets.}
\label{tab:sampling_effects}
\begin{tabular*}{\textwidth}{@{\extracolsep{\fill}}lll*{2}{rr}@{}}
\toprule
\rowcolor{tableHeader}
\textbf{Comparator} & \textbf{Behaviour} & \textbf{Input} & \multicolumn{2}{c}{\cellcolor{tableClickBg}$\boldsymbol{\Delta}$\textbf{Recall@10} [95\% CI]} & \multicolumn{2}{c}{\cellcolor{tableHistoryBg}$\boldsymbol{\Delta}$\textbf{NDCG@10} [95\% CI]} \\
\midrule
30\% target & \textbf{Order} & Content only & +0.67 & $[-0.13,\,+1.51]$ & +0.39 & $[-0.13,\,+0.94]$ \\
 &  & $+$ history & -0.06 & $[-0.67,\,+0.59]$ & +0.11 & $[-0.22,\,+0.46]$ \\
\addlinespace[2pt]
 & \textbf{Click/cart} & Content only & \textcolor{tablePositive}{\textbf{+0.43}} & $[+0.19,\,+0.69]$ & \textcolor{tablePositive}{\textbf{+0.29}} & $[+0.16,\,+0.42]$ \\
 &  & $+$ history & \textcolor{tablePositive}{\textbf{+0.38}} & $[+0.14,\,+0.63]$ & \textcolor{tablePositive}{\textbf{+0.34}} & $[+0.20,\,+0.48]$ \\
\midrule
60\% target & \textbf{Order} & Content only & +0.64 & $[-0.38,\,+1.69]$ & +0.32 & $[-0.26,\,+0.93]$ \\
 &  & $+$ history & \textcolor{tablePositive}{\textbf{+0.64}} & $[+0.004,\,+1.31]$ & \textcolor{tablePositive}{\textbf{+0.46}} & $[+0.07,\,+0.87]$ \\
\addlinespace[2pt]
 & \textbf{Click/cart} & Content only & \textcolor{tablePositive}{\textbf{+1.52}} & $[+1.18,\,+1.88]$ & \textcolor{tablePositive}{\textbf{+1.09}} & $[+0.88,\,+1.30]$ \\
 &  & $+$ history & \textcolor{tablePositive}{\textbf{+1.21}} & $[+0.91,\,+1.52]$ & \textcolor{tablePositive}{\textbf{+1.02}} & $[+0.81,\,+1.22]$ \\
\bottomrule
\end{tabular*}
\end{table*}

\paragraph{Training and checkpoint selection.}
All generative task-token runs use Qwen3-VL-2B, the $128\times64\times32$ codebook, text-only inputs,
learning rate $3\times10^{-5}$, effective batch size $64$, input limit $4096$, and one epoch.
Up to $16$ original targets expand into $32$ two-task branches; auxiliary task weight and
target-count exponent are both $0.5$. We evaluate validation-selected checkpoints.
The original source exports each contain millions of examples with aligned video identifiers
and recipe-specific behavioural annotations. The revised natural and 30\% corpora each
contain tens of millions of training examples and hundreds of thousands of validation
examples, counted at the exported-example level. Each recipe runs for one epoch, with
the update budget determined by its corpus size. Original SFT supplies tens of millions of branches, mostly for clicks.
We count branches after label construction and sampling.

\paragraph{History construction and copy suppression.}
Revised inputs combine complete textual fields with sampled histories. To discourage
short-range copying, the offline builder removes a history event when a selected target
shares its full five-level source SID and occurs within one hour after that event.
It then samples natural, recent, and sliding context windows with proportions
$0.5$, $0.25$, and $0.25$, respectively. Every compared model receives the same processed
contexts. Type1 uses content alone; production Type2 inputs collect observed events up to
the hourly cutoff.

\paragraph{Fixed evaluation protocol.}
We freeze the first $10{,}000$ validation rows per task from the revised natural corpus.
We project behaviour labels separately for each input type. Empty-view targets are excluded identically; overlapping USIDs remain in
both views. Generative models use text inputs, a $4096$-token limit, unconstrained beam width $20$,
and at most four generated tokens. Recall@10 uses the first ten parsed, deduplicated USIDs.
Task models decode with \texttt{[ORDER]} or \texttt{[CLICK]} for the matching view, including
the model archived as ``ORDER''; ordinary SFT uses its native prompt.
The image-trained SFT reference is evaluated text-only; the original-data comparison instead
uses text-only SFT as control.

\paragraph{Additional ranking metrics.}
Table~\ref{tab:retrieval_coverage} reports Hit@10 (at least one target among ten candidates)
and Recall@20 on the same retained videos, target sets, and ranked predictions as
Table~\ref{tab:shared_panel}. Metrics use aligned video rows, target sets, and predictions.

\paragraph{Behaviour-conditioned popularity baseline.}
\label{app:popularity}
For each behaviour $b$, the prior scores a complete audience code $a$ by
\[
s_b(a)=\sum_{r\in\mathcal{D}_{\mathrm{train}}}
|Y_r|^{-1/2}\mathbf{1}[a\in Y_r^{(b)}].
\]
Here $Y_r$ is the row's original target set and $Y_r^{(b)}$ its behavioural projection.
The weight matches natural SFT's unit tier weights and target-count normalisation;
overlapping audiences contribute to both behaviours. We scan the entire natural
training export and rank codes by descending score, breaking ties by code order.
The prior uses neither video content nor history; the same per-behaviour ranking
is evaluated on both input settings. No validation targets enter its counts.
Every training video is checked against the validation split and retained evaluation
videos. Predictions use the same target projections, exclusion mask, and metric
implementation as Table~\ref{tab:shared_panel}.

\paragraph{Full-data controls.}
Neural baselines reuse the tokenizer and learn from scratch on the same
34,648,535 rows (seeds 42--44, two epochs, AdamW, batch 512, learning
rate 0.003). We pool token and hashed bigram embeddings separately
for content and history, append a 16-dimensional behaviour embedding
and use weighted targets. Flat MLPs with widths 32, 64, 128 and 256
(16--123M parameters) achieve Type1 order Recall@10 of
$4.99$, $5.42$, $5.19$ and $5.07\%$.

\paragraph{Changing only the output head.}
At width 128 we fix initial encoder weights, batches and training.
The flat head uses one softmax over codes. The hierarchical head
normalises each coordinate given its prefix and ranks all leaves by
the product of the three probabilities. The latter gains $0.19$ pp
on Type2 click/cart ($[0.06,0.33]$) and $0.30$ pp on orders
($[-0.11,0.70]$). Hierarchy alone explains little of the observed gap
in this family.

\paragraph{Audience concentration.}
On Type2 orders, using ten codes from constrained beam 100,
natural SFT returns 7,463 distinct cells versus 4,130 for DSSM (seed
mean). Their 100 most frequent predictions account for $13.62$ and
$20.93\%$ of slots. Rank cells by weighted order frequency in training.
Outside the top decile, the two methods recover $3.79$ and $0.12\%$
of 818 seen target occurrences. In the top percentile they recover
$23.67$ and $20.12\%$ of 714. These micro averages describe target
frequency.

\paragraph{Paired statistical estimation.}
Tables~\ref{tab:training_design} and~\ref{tab:sampling_effects} report the training
and sampling contrasts. For the MLP we compare against the per-row seed mean.
We use a fixed seed for $4{,}000$ paired bootstrap replicates, resampling video identifiers
within each task/view while retaining all rows per sampled video. This estimates row-weighted
differences while accounting for repeated temporal cuts. We report pointwise $95\%$ intervals
without multiplicity adjustment for the fixed, validation-selected checkpoints. Selection and
evaluation use validation data; metrics are aggregated separately for each task and input view.

\paragraph{Video-level evaluation split.}
We exclude $3{,}016$ videos appearing in the original SFT, local SFT, or two-task annotated
training exports from the panel's $19{,}242$ videos. The common evaluation subset contains $16{,}226$
videos.
For revised natural, 30\%, and 60\% corpora, every panel video belongs to the builder's
SHA-256 validation partition (seed $42$, fraction $0.02$). The shared exclusion mask depends
only on video membership, and all models' predictions are scored on the retained subset.

\paragraph{Product membership audit.}
We joined the original product metadata by video ID to all natural SFT training
videos and the retained panel. The training and validation sets share no video IDs.
A product is seen if its first-record ID occurs as the first product of any training
video, across both input types. This definition follows the text formatter.
We use IDs only for the audit.
Of $16{,}226$ videos, $14{,}615$ have a seen product, $334$ an unseen product,
and $1{,}277$ lack a usable ID. In Type1 click/cart evaluation, pointwise $95\%$
intervals from $4{,}000$ product-cluster bootstrap samples are $[5.59,6.52]\%$
for seen and $[3.02,9.27]\%$ for unseen products.

\paragraph{Behavioural composition.}
The natural recipe preserves the label mix after preprocessing.
The $30\%$ and $60\%$ labels denote the target shares of order
branches for the two resampling recipes.

\subsection{First-Week Outcome Sensitivity}
\label{app:decision}
\paragraph{Relative and absolute differences.}
Let $c_t$ be the control share at video age $t$ and $l_t$ the
reported relative lift as a fraction. The absolute difference
is $c_t l_t$. With comparable cohorts, a larger absolute
difference at seven days than at one day requires
$c_7/c_1 > l_1/l_7$. For a sale the threshold is
$3.6219/2.4029=1.507$. For GMV above $g_0$ it is
$4.0804/3.3863=1.205$.

\paragraph{Sensitivity of the seven-day comparison.}
Suppose each arm counts every eligible video and missed sales
are recorded as zeros. Let $a_T$ and $a_C$ be the fractions of
truly selling videos correctly identified in each arm, with no
false positives. The seven-day selling-share ratio would then be
$1.024029\,a_C/a_T$. Equal ascertainment preserves the reported
contrast. A relative reporting advantage of $2.40\%$ in treatment
could erase it.

\paragraph{Sensitivity to unequal follow-up.}
A 20-day test allows seven days of follow-up for the first 13
days of uploads even if observation ends with the test.
Consider a common video cohort definition across outcomes
and strata $j$ of available follow-up with positive shares
$p_{Tj}$ and $p_{Cj}$ in both arms. Suppose the only difference
is the mix of these strata. For outcome $k$, let $r_{kj}$ be
its common within-stratum rate. The observed ratio is then
\[
 R_k=\frac{\sum_j p_{Tj}r_{kj}}{\sum_j p_{Cj}r_{kj}}
 =\sum_j\frac{p_{Cj}r_{kj}}{\sum_i p_{Ci}r_{ki}}\,
 \frac{p_{Tj}}{p_{Cj}}.
\]
Each ratio is a weighted average of the same stratum ratios
$w_j=p_{Tj}/p_{Cj}$. Thus $\max w_j\geq 1.033863$ for
GMV above $g_0$ and $\min w_j\leq 0.935487$ for zero views.
It follows that $\max w_j/\min w_j$ must be at least $1.105$.

For intuition, suppose 65\% of control videos have full
follow-up and the remaining 35\% form a single shorter stratum.
If sales accumulate and zero views decline with time, treatment
would need at least
$\max(0.65\times1.033863,1-0.35\times0.935487)=67.26\%$
with full follow-up. This implies a minimum difference
of 2.26 percentage points. The example assumes uniform control
uploads and observation ending with the experiment. These bounds describe
the imbalance required for follow-up alone to explain the observed
ratios, holding within-stratum rates fixed.

\paragraph{Scope of the financial measures.}
The broader 14-day short-video GMV measure fell $0.40\%$.
A separate capped live-commerce measure fell $3.47\%$.
We report both separately from GMV per user on recommended
commerce videos.

\paragraph{Break-even value of displaced impressions.}
Let $g$ denote control GMV per impression in initial distribution.
Suppose each additional impression displaces one worth $h$.
At equal user counts and with no spillovers, the observed lift
in GMV would cover the displaced value if
$h/g\leq 6.2534/3.5292=1.77$.

\paragraph{Creator outcomes in the two-sided experiment.}
Table~\ref{tab:creator_outcomes} uses the same GMV threshold
$g_0$ at all three horizons. The sensitivity analysis above treats
follow-up for late uploads as a variable.

\begin{table}[!ht]
\centering
\small
\caption{Two-sided experiment, creator side. Relative changes (\%) versus the concurrent
control. A dash indicates an unreported comparison.}
\label{tab:creator_outcomes}
\begin{tabular*}{\columnwidth}{@{\extracolsep{\fill}}lrrr@{}}
\toprule
\rowcolor{tableHeader}Metric & 24 h & 48 h & 7 days \\
\midrule
Share of videos with a sale & \gain{3.62} & \gain{3.07} & \gain{2.40} \\
Share with GMV above $g_0$ & \gain{4.08} & \gain{3.87} & \gain{3.39} \\
Zero-view rate & \lowerbetter{7.60} & \lowerbetter{6.51} & \lowerbetter{6.45} \\
Delivery guarantee success rate & \gain{6.19} & --- & --- \\
\bottomrule
\end{tabular*}
\end{table}

\section{Snapshot Replay Protocol}
\label{app:asof}
The input export has one row per recorded video and business hour. We
count by the hour inside each row because the daily partition path always
ends in hour zero.

\paragraph{Snapshot sampling.}
We split a sample of one million snapshots by video and build two tasks
within each split. For the first task we split events at a
random timestamp boundary and predict the suffix. For the second task we keep all recorded events through $T$ and collect later events
in the next 24 hours, deduplicating on timestamp, action and USID. This
may merge distinct events. We retain examples with an observed target.
The adaptation mix includes $270{,}000$ within-snapshot and $630{,}000$
cross-snapshot examples. Only the cross-snapshot test rows enter
Table~\ref{tab:asof}. The video split covers a common date range.
The median last matching snapshot is 18 hours after $T$, and $17{,}167$
test rows have under 12 hours of follow-up. The labels thus favour
videos with observable subsequent activity.

\paragraph{Adaptation and scoring.}
We use text, the same three-level vocabulary and three prompts. The click
branch trains on clicks or carts, the additional cart branch on carts.
We evaluate clicks and carts separately. We train with effective batch
64 and learning rate $5\times10^{-6}$ for 14,063 updates. We decode up
to four tokens with unconstrained beam 20 and an 8,192-token input limit.
For $n$ paired row differences $d_i$ on $G$ videos, we report
$\bar d \pm 1.96\sqrt{G/(G-1)\sum_g(\sum_{i\in g}(d_i-\bar d))^2}/n$.
These intervals fix rankings, seed averages and competitors.
Each DSSM seed builds a separate index. Only the two 2B models
support the cart prompt. Cart recall increases from
$5.31$ to $6.74\%$ ($+1.44$ pp, $[1.23,1.64]$).

\paragraph{History availability.}
Of the $56{,}000$ inputs, $4{,}569$ contain no history codes. On these inputs, click recall rises from $2.16$ to $2.78\%$
and cart recall from $2.02$ to $3.10\%$.
On order rows with history, DSSM and Adapted recover
$5.02$ and $7.62\%$. The corresponding click recall scores
are $4.87$ and $7.20\%$. Truncating DSSM per row to Adapted's actual
lengths (means 9.30 and 9.43) leaves Adapted ahead by $2.84$ pp
on orders and $2.46$ pp on clicks across all nonempty targets.

\section{Alternative Predictors and Decoding}
BM25 scores content and available history tokens with $k_1=1.2$ and
$b=0.75$. We drop tokens in over $2\%$ of records and aggregate the
top 100 training records' label weights multiplied by retrieval scores.
Popularity fills empty slots. The neural alternatives use the MLP
optimisation and content/history pooling protocol, with a linear head,
two full-matrix cross layers followed by an MLP, a plain MLP or a
two-tower scorer. DSSM encodes the video with a 128--64 MLP.
The audience tower maps the three coordinate embeddings and a full-code
embedding (16 dimensions each) to 64 dimensions. Scores are 30 times
cosine similarity plus a learned cell bias.

\begin{table}[!ht]
\centering\small
\caption{Recall@100 on the shared panel. Both generation runs use identical
natural SFT weights and beam 100. Matched rows truncate each ranking to
the number of distinct codes in the corresponding free generation.}
\label{tab:budget100}
\begin{tabular*}{\columnwidth}{@{\extracolsep{\fill}}lrrrr@{}}
\toprule
 & \multicolumn{2}{c}{Order} & \multicolumn{2}{c}{Click/cart}\\
 & Type1 & Type2 & Type1 & Type2\\
\midrule
DSSM & 16.17 & 21.45 & 14.33 & 18.70\\
Matched DSSM & 11.69 & 14.69 & 9.91 & 13.20\\
Free generation & 13.91 & 21.73 & 12.03 & 15.86\\
Free + popularity & 14.30 & 22.43 & 12.87 & 16.70\\
Free + DSSM & 18.04 & 26.74 & 16.00 & 20.50\\
Matched legal & 14.28 & 21.79 & 12.12 & 16.05\\
\rowcolor{methodHighlight}
\textbf{Legal coordinates} & 20.32 & 28.59 & 17.56 & 22.15\\
\bottomrule
\end{tabular*}
\end{table}
The mean free lengths in column order are 49.92, 45.81, 51.22 and 48.55.
Free decoding allows up to four new tokens, parses triples and removes
duplicates. Constrained decoding generates three tokens in disjoint
coordinate vocabularies. We compare the two decoding recipes at
fixed beam width using the distinct codes retained after parsing.

Backfill keeps the free list intact. We append unseen codes from the
full training prior or each DSSM seed separately, then average seed
recalls. All filled lists contain 100 distinct codes.

\begin{figure}[!ht]
\centering
\begin{tikzpicture}[x=1cm,y=.52cm,font=\sffamily\footnotesize,every node/.style={inner sep=1pt}]
\node[anchor=west] at (0,4.8) {Cap};
\node[anchor=west] at (.94,4.8) {Recall change (pp)};
\node[anchor=east] at (5.70,4.8) {Estimate};
\node[anchor=east] at (8.13,4.8) {Fewer entries};
\foreach \x/\v in {1/{-0.12},2/{-0.08},3/{-0.04},4/{0}}{
\draw[gridGray] (\x,.52)--(\x,4.28);
\node[below] at (\x,.45) {$\v$};}
\draw[plotGray] (4,.52)--(4,4.28);
\node[anchor=west] at (0,3.86) {1};
\draw[lossInk,line width=.95pt] (3.4801557895337,3.86)--(3.698883430423979,3.86);
\fill[lossInk] (3.5872592400884735,3.86) circle (1.8pt);
\node[anchor=east,text=lossInk] at (5.7,3.86) {$ -0.017$};
\fill[tableMethod!75] (6.02,3.6799999999999997) rectangle (6.7326652977456085,4.04);
\node[anchor=east] at (8.13,3.86) {1.19\%};
\node[anchor=west] at (0,2.88) {5};
\draw[lossInk,line width=.95pt] (2.9463674798247075,2.88)--(3.2757346388909774,2.88);
\fill[lossInk] (3.1120805360530794,2.88) circle (1.8pt);
\node[anchor=east,text=lossInk] at (5.7,2.88) {$ -0.036$};
\fill[tableMethod!75] (6.02,2.6999999999999997) rectangle (6.810916057808315,3.06);
\node[anchor=east] at (8.13,2.88) {1.32\%};
\node[anchor=west] at (0,1.9) {20};
\draw[lossInk,line width=.95pt] (2.1298599818242323,1.9)--(2.558999545222947,1.9);
\fill[lossInk] (2.3530833193559992,1.9) circle (1.8pt);
\node[anchor=east,text=lossInk] at (5.7,1.9) {$ -0.066$};
\fill[tableMethod!75] (6.02,1.72) rectangle (6.904541023727294,2.08);
\node[anchor=east] at (8.13,1.9) {1.47\%};
\node[anchor=west] at (0,0.9199999999999999) {All};
\draw[lossInk,line width=.95pt] (0.9066074491169327,0.9199999999999999)--(1.4124073570338864,0.9199999999999999);
\fill[lossInk] (1.164378471226478,0.9199999999999999) circle (1.8pt);
\node[anchor=east,text=lossInk] at (5.7,0.9199999999999999) {$ -0.113$};
\fill[tableMethod!75] (6.02,0.74) rectangle (7.074980195447418,1.0999999999999999);
\node[anchor=east] at (8.13,0.9199999999999999) {1.76\%};
\end{tikzpicture}
\caption{\textbf{Replacing a video's list discards useful associations.}
Next-hour click recall relative to retaining each pair's latest timestamp
(95\% paired intervals). Bars show the relative reduction in retained
entries. All removes the per-cell cap.}
\label{fig:replacement}
\Description{Across all four caps, replacement saves between 1 and 2 percent of entries but reduces next-hour recall.}
\end{figure}
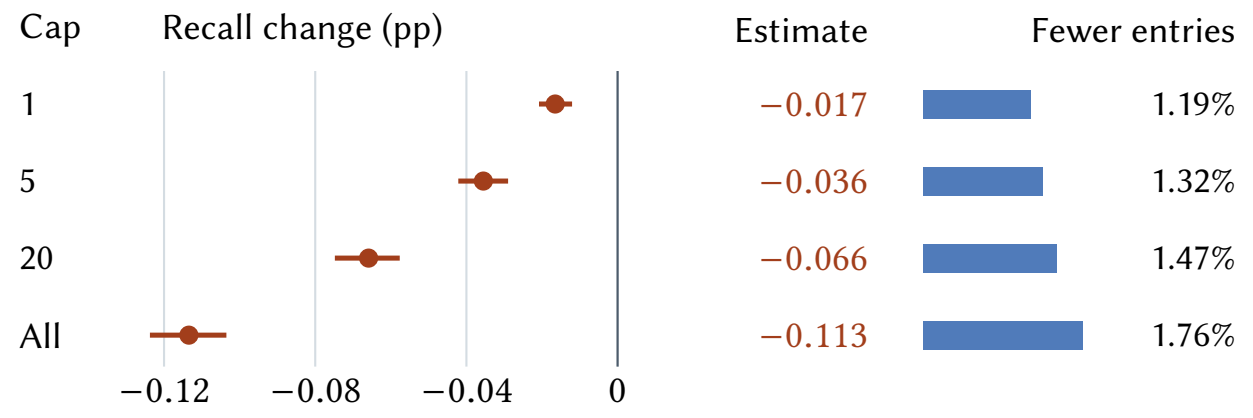
\begin{table}[!t]
\centering\small
\caption{\textbf{Type1 recall before eligibility filters (\%).}
Both decoders use beam 100. $L_i$ is the free list length. A cap
of 50 retains $\min(50,L_i)$ free codes. Bars share a 0--21\% scale.}
\label{tab:budget}
\newcommand{\budgetbar}[2]{\tikz[baseline=-.15ex]{\fill[gridGray!45] (0,0) rectangle (23pt,4.6pt);\fill[#1] (0,0) rectangle ({23*#2/21*1pt},4.6pt);}\,\makebox[2.42em][r]{#2}}
\newcommand{\pairbars}[2]{\budgetbar{plotGray!78}{#1}&\budgetbar{plotGray!78}{#2}}
\newcommand{\legalbars}[2]{\budgetbar{gainInk}{#1}&\budgetbar{gainInk}{#2}}
\setlength{\tabcolsep}{3pt}
\begin{tabular*}{\columnwidth}{@{\extracolsep{\fill}}llrr@{}}
\toprule
\rowcolor{tableHeader}Budget & Ranking & Order & Click/cart\\
\midrule
$L_i$ & DSSM & \pairbars{11.69}{9.91}\\
 & Free & \pairbars{13.91}{12.03}\\
 & Constrained & \legalbars{14.28}{12.12}\\
\midrule
50 & DSSM & \pairbars{12.22}{10.35}\\
 & Free & \pairbars{13.35}{11.48}\\
 & Constrained & \legalbars{14.63}{12.69}\\
\midrule
100 & DSSM & \pairbars{16.17}{14.33}\\
 & Free (unfilled) & \pairbars{13.91}{12.03}\\
 & Free + popularity & \pairbars{14.30}{12.87}\\
 & Free + DSSM & \pairbars{18.04}{16.00}\\
 & \textbf{Constrained} & \legalbars{20.32}{17.56}\\
\bottomrule
\end{tabular*}
\end{table}

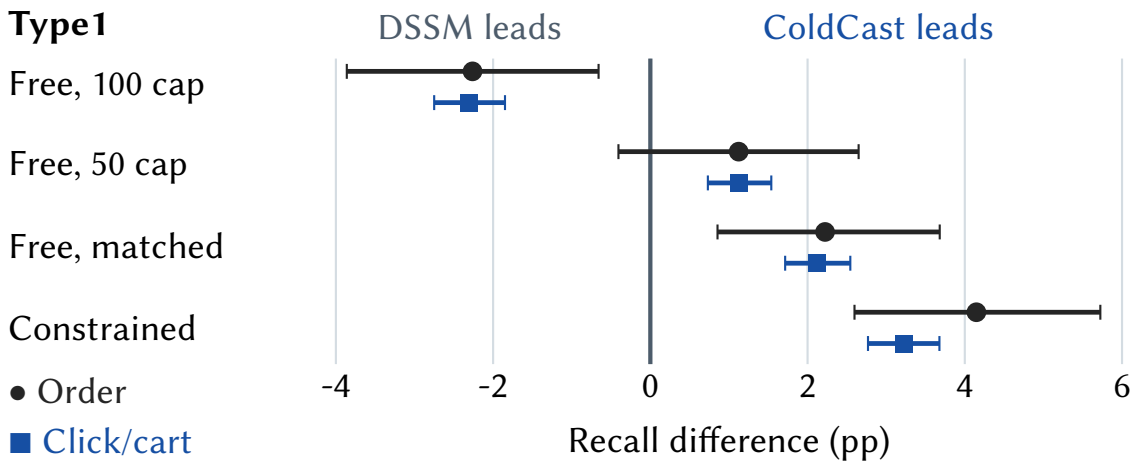
\begin{figure}[!b]
\centering
\begin{tikzpicture}[x=.52cm,y=.47cm,font=\sffamily\footnotesize,
 every node/.style={inner sep=1pt}]
\node[anchor=west,font=\footnotesize\sffamily\bfseries] at (-8.25,4.4) {Type1};
\node[text=plotGray] at (-2.3,4.4) {DSSM leads};
\node[text=tableMethod] at (2.9,4.4) {ColdCast leads};
\foreach \x in {-4,-2,0,2,4,6}{
  \draw[gridGray] (\x,-.35)--(\x,3.95);
  \node[below] at (\x,-.40) {\x};}
\draw[plotGray,thick] (0,-.35)--(0,3.95);
\node[below] at (1,-1.13) {Recall difference (pp)};
\node[anchor=west] at (-8.25,3.55) {Free, 100 cap};
\draw[tableOrderInk,line width=.9pt] (-3.8610401728618777,3.77) -- (-0.6584263407422322,3.77);
\draw[tableOrderInk,thin] (-3.8610401728618777,3.665)--(-3.8610401728618777,3.875);
\draw[tableOrderInk,thin] (-0.6584263407422322,3.665)--(-0.6584263407422322,3.875);
\fill[tableOrderInk] (-2.2617845117845117,3.77) circle (1.85pt);
\draw[tableMethod,line width=.9pt] (-2.7496280243962405,3.3299999999999996) -- (-1.8487950442960546,3.3299999999999996);
\draw[tableMethod,thin] (-2.7496280243962405,3.2249999999999996)--(-2.7496280243962405,3.4349999999999996);
\draw[tableMethod,thin] (-1.8487950442960546,3.2249999999999996)--(-1.8487950442960546,3.4349999999999996);
\fill[tableMethod] (-2.301435912811165,3.3299999999999996) ++(-1.65pt,-1.65pt) rectangle ++(3.3pt,3.3pt);
\node[anchor=west] at (-8.25,2.42) {Free, 50 cap};
\draw[tableOrderInk,line width=.9pt] (-0.4056246993746991,2.64) -- (2.6493733477260615,2.64);
\draw[tableOrderInk,thin] (-0.4056246993746991,2.535)--(-0.4056246993746991,2.745);
\draw[tableOrderInk,thin] (2.6493733477260615,2.535)--(2.6493733477260615,2.745);
\fill[tableOrderInk] (1.123606869730901,2.64) circle (1.85pt);
\draw[tableMethod,line width=.9pt] (0.7317017954981526,2.1999999999999997) -- (1.538574590770597,2.1999999999999997);
\draw[tableMethod,thin] (0.7317017954981526,2.0949999999999998)--(0.7317017954981526,2.3049999999999997);
\draw[tableMethod,thin] (1.538574590770597,2.0949999999999998)--(1.538574590770597,2.3049999999999997);
\fill[tableMethod] (1.1317966463277294,2.1999999999999997) ++(-1.65pt,-1.65pt) rectangle ++(3.3pt,3.3pt);
\node[anchor=west] at (-8.25,1.29) {Free, matched};
\draw[tableOrderInk,line width=.9pt] (0.8544628641527867,1.51) -- (3.6810015296933916,1.51);
\draw[tableOrderInk,thin] (0.8544628641527867,1.405)--(0.8544628641527867,1.615);
\draw[tableOrderInk,thin] (3.6810015296933916,1.405)--(3.6810015296933916,1.615);
\fill[tableOrderInk] (2.222527974465959,1.51) circle (1.85pt);
\draw[tableMethod,line width=.9pt] (1.7148105576170773,1.07) -- (2.543648820616015,1.07);
\draw[tableMethod,thin] (1.7148105576170773,0.9650000000000001)--(1.7148105576170773,1.175);
\draw[tableMethod,thin] (2.543648820616015,0.9650000000000001)--(2.543648820616015,1.175);
\fill[tableMethod] (2.118432896395573,1.07) ++(-1.65pt,-1.65pt) rectangle ++(3.3pt,3.3pt);
\node[anchor=west] at (-8.25,0.16000000000000014) {Constrained};
\draw[tableOrderInk,line width=.9pt] (2.5969043517493136,0.3800000000000001) -- (5.723964310882916,0.3800000000000001);
\draw[tableOrderInk,thin] (2.5969043517493136,0.27500000000000013)--(2.5969043517493136,0.4850000000000001);
\draw[tableOrderInk,thin] (5.723964310882916,0.27500000000000013)--(5.723964310882916,0.4850000000000001);
\fill[tableOrderInk] (4.147418257883374,0.3800000000000001) circle (1.85pt);
\draw[tableMethod,line width=.9pt] (2.7685604360244804,-0.05999999999999986) -- (3.6772313477747036,-0.05999999999999986);
\draw[tableMethod,thin] (2.7685604360244804,-0.16499999999999987)--(2.7685604360244804,0.04500000000000014);
\draw[tableMethod,thin] (3.6772313477747036,-0.16499999999999987)--(3.6772313477747036,0.04500000000000014);
\fill[tableMethod] (3.221367270903702,-0.05999999999999986) ++(-1.65pt,-1.65pt) rectangle ++(3.3pt,3.3pt);
\node[anchor=west,text=tableOrderInk] at (-8.25,-.72) {$\bullet$ Order};
\node[anchor=west,text=tableMethod] at (-8.25,-1.43) {$\blacksquare$ Click/cart};
\end{tikzpicture}
\caption{\textbf{The write budget changes which model leads.}
Content-only generation minus a full-data two-tower model (DSSM).
Constrained decoding fills 100 slots. Free lists can leave slots empty. Matching truncates DSSM to each
free length. Whiskers show paired 95\% intervals.}
\label{fig:reversal}
\Description{At a cap of 100, free generation trails DSSM on both
behaviours. Matching actual list lengths reverses both differences.
At a cap of 50 the order interval crosses zero.}
\end{figure}

\paragraph{Count the codes that can be written.}
Free beam 100 returns a mean of 49.49 distinct valid triples across
the evaluation panel. Let $L_i$ denote the count on row $i$.
At 100 slots, free decoding trails DSSM by $2.26$ pp for orders
and $2.30$ pp for click/cart. Truncating DSSM to $L_i$ reverses both
gaps (Figure~\ref{fig:reversal}, Table~\ref{tab:budget}). This diagnostic
requires knowing $L_i$. A fixed cap of 50 also favours free decoding
on click/cart ($+1.13$ pp, $[0.73,1.54]$). The order interval crosses
zero ($[-0.41,2.65]$).

Under a fixed 100-code budget, constrained search also beats
backfilling free lists with DSSM by $2.28$ pp on orders and
$1.55$ pp on clicks/carts (Appendix~\ref{app:detail}).

\paragraph{Storage and recall under batch replacement.}
With Adapted at cap five, keeping each pair's latest timestamp
until expiry gives $3.66\%$ recall versus $3.58\%$ for its first
timestamp ($+0.08$ pp, $[0.07,0.09]$). Replacing each video's
entire list saves $1.32\%$ of entries versus latest-pair retention
but costs $0.036$ pp ($[0.029,0.042]$).

\paragraph{Paired replay comparisons.}
For the refresh comparison we group the click rows by the input
cutoff timestamp. The first 23 hours initialise the rolling index.
We score 168 subsequent cutoffs. The model supplies the same lists to
all policies. The two pair policies retain associations for the
window. The replacement policy first drops every superseded batch,
then applies identical ranking and caps. Figure~\ref{fig:replacement}
compares replacement with the latest-pair rule across 309,236
video-hours. For this policy comparison we resample
videos 4,000 times with rankings fixed. This conditions on competition
in the recorded index and excludes uncertainty across traffic days.
For each indexed snapshot at or before $T$ we take recorded follow-up
clicks in $(T,T+1\,\mathrm{h}]$. We deduplicate across those snapshots
by video, cell and scoring hour.
A video with a snapshot at $T$ counts as updated even if its codes repeat.

\paragraph{Competition sensitivity.}
We hash videos into four folds. Each fold is scored against itself,
then with its cyclic neighbour, then with all folds, at cap five.
Every target video-hour is scored once per setting. With latest-pair
retention, $12.25$, $17.48$ and $23.39\%$ of nonempty cell-hours reach
the cap. Trimming retains $66.97$, $55.12$ and $42.95\%$ of pairs.
Recall is $5.81$, $4.74$ and $3.66\%$, versus $5.75$, $4.69$ and $3.62\%$
for batch replacement. This varies competition inside the labelled
sample only.

\section{Code Construction and Additional Comparisons}
\label{app:detail}
\input{sections/fig_quantizer}
\paragraph{Marginal recall of additional codes.}
With weights fixed, free decoding parses up to four tokens while
constrained decoding uses three legal coordinates before production
filters. At $L_i$, the order gain is $0.37$ pp ($[-0.73,1.45]$).
Keeping the rest adds $6.04$ pp ($[4.50,7.71]$). The corresponding
click/cart changes are $0.09$ and $5.43$ pp. Filling free lists to
100 with unseen DSSM codes in rank order narrows the gap, yet constrained
search leads by $2.28$ pp on orders ($[1.03,3.55]$) and $1.55$ pp
on click/cart ($[1.20,1.92]$). The lists have equal length and different compute costs.

\paragraph{Residual quantisation.}
Three residual
$k$-means codebooks assign a hierarchical code. Each level selects the unit centroid with maximum cosine similarity
and subtracts its projection from the residual:
\begin{align}
\label{eq:quantise}
k_\ell&=\argmax_{i\in[N_\ell]}
\frac{\langle\mathbf r_{\ell-1},\mathbf c_i^{(\ell)}\rangle}{\|\mathbf r_{\ell-1}\|_2},\\
\label{eq:residual}
\mathbf r_\ell&=\mathbf r_{\ell-1}
-\langle\mathbf r_{\ell-1},\mathbf c_{k_\ell}^{(\ell)}\rangle\mathbf c_{k_\ell}^{(\ell)},
\end{align}
Here $\mathbf r_0=\mathbf e_u$ and each centroid has unit norm.
The main codebook sizes are $(128,64,32)$, giving
$s_u=(k_1,k_2,k_3)$. A longer prefix identifies a finer partition of the user population.
We hold $\Phi$ fixed across videos and version it jointly with the tokenizer, model, and index.
The reference codebook uses $64^3$ cells, with the same total capacity.

\paragraph{Identifier vocabulary.}
Each coordinate becomes a dedicated token in a disjoint vocabulary group:
\begin{equation}
\label{eq:vocab}
\mathcal V=\mathcal V_{\mathrm{base}}\cup\mathcal V_A\cup\mathcal V_B\cup\mathcal V_C
\cup\mathcal V_{\mathrm{struct}}.
\end{equation}
A USID is serialised as $(\mathrm{uga}_a,\mathrm{ugb}_b,\mathrm{ugc}_c)$.
The three groups and $15$ structural markers add $239$ vocabulary entries, representing
$262{,}144$ possible cells. Structural markers include \texttt{[ORDER]} and \texttt{[CLICK]},
which are reused for behaviour conditioning without adding a task-specific output head.

\paragraph{Controlling for audience popularity.}
We uniformly permute Type1 prediction lists within action and
actual length $l$ at cutoff ten. This preserves every video and
cell count. For $N_l$ lists, of which $f_l(s)$ contain $s$,
expected recall is $\sum_{s\in Y} f_l(s)/(N_l|Y|)$.
Order recall falls from $7.04$ to $0.24\%$ in expectation,
and click/cart recall from $5.53$ to $0.38\%$.
The permutation preserves marginal popularity.

\paragraph{Holding product identity fixed.}
We repeat the permutation within first-product ID and actual list length,
retaining only groups with multiple videos. On 507 click/cart videos covering
227 products, observed recall is $4.43\%$ versus $3.59\%$ expected
($+0.84$ pp, $95\%$ interval $[0.25,1.48]$ from 4,000 product bootstrap
replicates). The residual signal could reflect video content or differences in exposure. None of the four eligible order videos
has a hit.

\paragraph{Capacity stress test.}
On videos with both labels, keeping five videos per cell by
within-video rank (averaging ties) retains about $83\%$ of order
and $76\%$ of click/cart entries. Recall is $6.56$ and
$4.73\%$ versus $5.94$ and $4.28\%$ under uniform trimming.

\paragraph{Joint and separate action prompts.}
On dual-label rows we allow ten distinct video--cell pairs in one
shared list. A pair counts once here and twice if stored under both
actions in Eq.~\eqref{eq:index}.
We compare a single shared list from either prompt against interleaving
order and click/cart predictions, starting with orders and skipping duplicates.
All lists use the same legal beam 100. On Type1 rows, the order prompt
alone achieves $7.42\%$ order and $6.31\%$ click/cart recall. Mixing gives
$7.37\%$ and $6.14\%$. On Type2 rows, order-only, click-only and mixed
lists respectively achieve $12.77/7.76$, $9.20/8.79$ and $12.32/8.58\%$.
Mixing gains $3.13$ pp in order recall over click-only ($[2.22,4.09]$)
with a $-0.22$ pp click/cart difference ($[-0.68,0.23]$).
These conditional comparisons depend on dual-label selection
and offline history filtering.

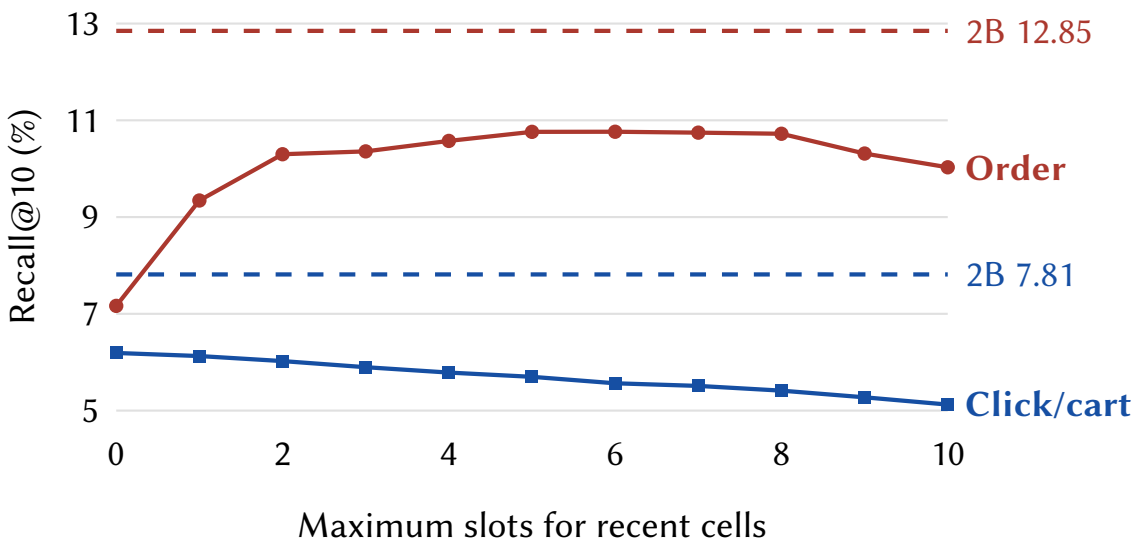
\begin{figure}[!t]
\centering
\begin{tikzpicture}[x=.55cm,y=.32cm,font=\sffamily\footnotesize]
\foreach \y in {5,7,9,11,13}{
\draw[black!12] (0,\y) -- (10,\y);
\node[anchor=east] at (0,\y) {\y};}
\foreach \x in {0,2,4,6,8,10}{
\node[anchor=north] at (\x,4.7) {\x};}
\node[rotate=90] at (-1.1,9) {Recall@10 (\%)};
\node at (5,2.65) {Maximum slots for recent cells};
\draw[referenceRed!85!black,dashed,thick] (0,12.848509887638041) -- (10,12.848509887638041) node[right] {2B 12.85};
\draw[referenceRed!85!black,thick] plot coordinates {(0,7.1644) (1,9.3425) (2,10.2988) (3,10.3576) (4,10.5741) (5,10.7615) (6,10.7636) (7,10.7449) (8,10.7219) (9,10.3132) (10,10.0288)};
\fill[referenceRed!85!black] (0,7.1644) circle (1.35pt);
\fill[referenceRed!85!black] (1,9.3425) circle (1.35pt);
\fill[referenceRed!85!black] (2,10.2988) circle (1.35pt);
\fill[referenceRed!85!black] (3,10.3576) circle (1.35pt);
\fill[referenceRed!85!black] (4,10.5741) circle (1.35pt);
\fill[referenceRed!85!black] (5,10.7615) circle (1.35pt);
\fill[referenceRed!85!black] (6,10.7636) circle (1.35pt);
\fill[referenceRed!85!black] (7,10.7449) circle (1.35pt);
\fill[referenceRed!85!black] (8,10.7219) circle (1.35pt);
\fill[referenceRed!85!black] (9,10.3132) circle (1.35pt);
\fill[referenceRed!85!black] (10,10.0288) circle (1.35pt);
\node[anchor=west,text=referenceRed!85!black,font=\sffamily\footnotesize\bfseries] at (10,10.0288) {Order};
\draw[tableMethod,dashed,thick] (0,7.814239719373782) -- (10,7.814239719373782) node[right] {2B 7.81};
\draw[tableMethod,thick] plot coordinates {(0,6.1911) (1,6.1272) (2,6.0232) (3,5.8968) (4,5.7857) (5,5.6978) (6,5.5644) (7,5.5100) (8,5.4122) (9,5.2743) (10,5.1243)};
\fill[tableMethod] (0,6.1911) ++(-1.2pt,-1.2pt) rectangle ++(2.4pt,2.4pt);
\fill[tableMethod] (1,6.1272) ++(-1.2pt,-1.2pt) rectangle ++(2.4pt,2.4pt);
\fill[tableMethod] (2,6.0232) ++(-1.2pt,-1.2pt) rectangle ++(2.4pt,2.4pt);
\fill[tableMethod] (3,5.8968) ++(-1.2pt,-1.2pt) rectangle ++(2.4pt,2.4pt);
\fill[tableMethod] (4,5.7857) ++(-1.2pt,-1.2pt) rectangle ++(2.4pt,2.4pt);
\fill[tableMethod] (5,5.6978) ++(-1.2pt,-1.2pt) rectangle ++(2.4pt,2.4pt);
\fill[tableMethod] (6,5.5644) ++(-1.2pt,-1.2pt) rectangle ++(2.4pt,2.4pt);
\fill[tableMethod] (7,5.5100) ++(-1.2pt,-1.2pt) rectangle ++(2.4pt,2.4pt);
\fill[tableMethod] (8,5.4122) ++(-1.2pt,-1.2pt) rectangle ++(2.4pt,2.4pt);
\fill[tableMethod] (9,5.2743) ++(-1.2pt,-1.2pt) rectangle ++(2.4pt,2.4pt);
\fill[tableMethod] (10,5.1243) ++(-1.2pt,-1.2pt) rectangle ++(2.4pt,2.4pt);
\node[anchor=west,text=tableMethod,font=\sffamily\footnotesize\bfseries] at (10,5.1243) {Click/cart};
\end{tikzpicture}
\caption{Type2 recall with future-filtered histories. Solid lines
reserve slots for recent cells and fill to ten with DSSM. Dashed
lines use constrained beam ten. See Table~\ref{tab:asof} for
histories available at prediction time.}
\label{fig:copybudget}
\Description{With five recent cells, order recall rises from 7.16 to
10.76 percent while click and cart recall falls from 6.19 to 5.70
percent. The 2B model recovers 12.85 and 7.81 percent respectively.}
\end{figure}
\paragraph{Recent audience reuse with a two-tower model.}
For each Type2 row we take up to $r$ distinct cells in reverse
chronological order from the displayed history. We then fill to ten
from full-data DSSM, skipping duplicates. Figure~\ref{fig:copybudget}
sweeps every $r$ from 0 to 10. At the midpoint, order recall rises
from $7.16$ to $10.76\%$, closing nearly two thirds of the gap to
constrained beam ten. The remaining gap is $2.09$ pp ($[1.15,3.07]$).
Click/cart recall instead drops from $6.19$ to $5.70\%$.
See \S\ref{sec:snapshots} for the as-of test.

\paragraph{Product dependence.}
Ranking action labels by frequency under the exact product title
across all training rows gives Type1 order and click/cart recall of
$1.99$ and $2.79\%$ (empty list on misses). By first linked product
ID, order recall on seen products is $7.46\%$ for natural
SFT and $6.18\%$ for DSSM. Both miss all seven unseen and all
missing-ID cases. On click/cart natural SFT gets $6.04\%$ on seen
products, $5.88\%$ on unseen products and $0.69\%$ without
an ID. Evidence for new products remains limited.

\section{Training Objective}\label{app:loss}
\paragraph{Preserving behavioural overlap.}

For each selected audience $s$, we retain its order and click/cart membership indicators.
An order membership creates an \texttt{[ORDER]} branch; a click or cart membership creates
an \texttt{[CLICK]} branch. If both hold, both branches are retained. Keeping only the
highest-value behaviour would discard valid click supervision. Each branch takes the form
\begin{equation}
\label{eq:task_branch}
[\mathrm{assistant\ prefix}]\,[\kappa]\,[\mathrm{uga}_a]\,[\mathrm{ugb}_b]\,[\mathrm{ugc}_c].
\end{equation}
The task token is inside the branch, so different behaviours share the same content context.
Including the three-token assistant prefix gives seven tokens per branch.

\paragraph{Shared context, isolated targets.}
\label{sec:prefix_share}
Prefix-Share (Figure~\ref{fig:mask}c) places the common context $z_v$ once in the physical sequence and appends the
target branches. Every branch can read the context and its own causal prefix, but no other
branch. If $\sigma_q$ denotes query $q$'s segment ($0$ for context, $j>0$ for branch $j$),
and $\pi_q$ is its position, visibility is
\begin{equation}
\label{eq:mask}
M_{qk}=\ind[\sigma_k=0\ \vee\ \sigma_k=\sigma_q]\,
\ind[\sigma_k<\sigma_q\ \vee\ \pi_k\le\pi_q].
\end{equation}
Each branch restarts its position IDs immediately after the context. Thus a target is
conditioned independently of other targets, irrespective of their physical order. We maximise the likelihood of each target separately.
A deterministic branch-perturbation check leaves the context and other branches' logits
unchanged. Context sharing avoids repeated context encoding; branch computation still grows
with target count.

\paragraph{Supervised objective.}
Let $\mathcal J_v$ be the expanded branches, with behaviour $\kappa_j$ and identifier $s_j$.
We train the shared model using
\begin{align}
\label{eq:task_loss}
\mathcal L_{\mathrm{task}}=-\frac{1}{Z_{\mathrm{task}}}
\sum_{v\in\mathcal D_{\mathrm{mb}}}\sum_{j\in\mathcal J_v}w_{vj}
\biggl[&\eta\log p_\theta(\kappa_j\mid z_v)\nonumber\\[-2pt]
&+\sum_{\ell=1}^{3}\log p_\theta(s_{j,\ell}\mid z_v,\kappa_j,s_{j,<\ell})\biggr],
\end{align}
where $Z_{\mathrm{task}}=(3+\eta)\sum_{v,j}w_{vj}$ and $\eta=0.5$.
The auxiliary task position and the three identifier positions receive weights
$\eta w_{vj}$ and $w_{vj}$, respectively. Task probabilities reflect the sampling and weighting of branches.

\paragraph{Natural training recipe.}
\label{sec:value}
For $n_v$ selected original targets, $w_{vj}=\lambda_{\tau(v,j)}n_v^{-1/2}$;
the count precedes behavioural branch expansion. Our revised recipe uses uniform tier weights
$(1,1,1)$ and retains the natural label mix.
Up to $16$ original targets expand into at most $32$
branches. The original-data comparison uses $(8,3,1)$ tier weights for order, cart, and click.
We examine order-resampled recipes in
\S\ref{sec:sampling}.

\paragraph{Behaviour-conditioned training.}
On the original data, adding task tokens, overlapping branches and task
supervision to text-only SFT changes order recall by $+0.40$ pp
($[-0.54,1.38]$) on Type1 and $+1.57$ pp ($[0.70,2.51]$) on Type2.
All three Type1 metric intervals include zero for both actions.

\paragraph{Sampling.}
Natural sampling leads NDCG@10 in all four settings. Enriching orders
raises Type1 purchase Hit@1 from $3.26\%$ to $3.72\%$ but reduces all
three click/cart metrics.

\section{Diagnostics on the Label-Selected Subset}
\label{app:priority}
These diagnostics preserve an earlier evaluation panel to show
how selection changes absolute numbers. They condition eligibility
on observed outcomes. The main comparison in
Table~\ref{tab:joint} includes all inputs.

From the 79,679 records we draw a reservoir sample of 56,000
with a follow-up action, covering 45,005 videos.
The click and order subsets can overlap.
Only 11,485 reach 24 hours of follow-up. We use the checkpoints
and stored histories of \S\ref{sec:snapshots}.

\begin{table}[!t]
\centering\small
\caption{\textbf{From prediction to lookup.} Recall (\%) with as-of histories. Copy5 reserves up to five of ten slots for recent cells, then fills from DSSM. Gaps are Adapted minus DSSM (pp), with paired 95\% intervals clustered by video.}
\label{tab:asof}
\setlength{\tabcolsep}{2pt}
\begin{tabular*}{\columnwidth}{@{\extracolsep{\fill}}lrrrrr@{}}
\toprule
\rowcolor{tableHeader}Target & DSSM & Copy5 & Base & Adapted & Gap [95\% CI]\\
\midrule
\multicolumn{6}{@{}l}{\textit{A. Top ten before inversion, up to 24 h of follow-up}}\\
Order & 4.91 & 4.65 & 5.91 & \textbf{7.48} & \gain{2.58} [1.98, 3.17]\\
Click & 4.61 & 4.54 & 5.33 & \textbf{6.84} & \gain{2.23} [2.13, 2.33]\\
\midrule
\multicolumn{6}{@{}l}{\textit{B. Next-hour clicks after inversion, by videos per cell}}\\
No cap & 5.51 & 4.92 & 6.33 & \textbf{8.04} & \gain{2.54} [2.46, 2.61]\\
20 & 3.46 & 3.47 & 4.40 & \textbf{5.88} & \gain{2.42} [2.35, 2.49]\\
5 & 1.89 & 2.15 & 2.70 & \textbf{3.62} & \gain{1.73} [1.67, 1.79]\\
\rowcolor{methodHighlight}
5, equal & 1.86 & 1.19 & 2.20 & \textbf{2.63} & \gain{0.77} [0.73, 0.81]\\
\bottomrule
\end{tabular*}
\end{table}

\paragraph{Temporal transfer of recent audience reuse.}
Copy5 changes order recall by $-0.25$ pp ($[-0.61,0.10]$).
The gain in Figure~\ref{fig:copybudget} does not recur, though
target selection and windows also differ. On order rows
reaching 24 hours, Adapted leads DSSM by $2.18$ pp ($[1.35,3.01]$).
Training budgets differ.

\paragraph{Storage variation under a common cell cap.}
Table~\ref{tab:asof} uses a rolling 24-hour direct index for each method on the
click-labelled snapshots. At each hour, keep the newest
batch per video. Each cell ranks videos by timestamp (newest first),
then predicted rank and video ID. After warmup, we score distinct
next-hour click cells per video over 168 hours (309,236 video-hours).
Videos without observed clicks are missing from competition.

Copy5 trails DSSM without a cap but leads by $0.26$ pp at five
($[0.22,0.29]$). At this cap, Copy5 and Adapted use
$1.78$ and $1.35$ times as much storage as DSSM. To isolate
occupancy, we uniformly subsample each index to the smallest
hourly count across all eight runs. Expected recall equals each
hour's recall times its retained fraction, weighted by video-hours.
Copy5 now trails DSSM by $0.67$ pp. Even before adaptation,
Base leads DSSM by $0.34$ pp ($[0.30,0.38]$).

\paragraph{Deterministic storage allocation.}
After the cap of five, we also fill the same hourly budget
newest first, breaking ties by rank then video ID. In the click
index, Base gains $0.53$ pp over DSSM on clicks ($[0.50,0.57]$)
and $0.36$ pp on observed order audiences ($[0.10,0.63]$). This comparison excludes the adaptation epoch.
When the latest input has no history (15,302 click video-hours),
Base recovers $0.59\%$ versus $0.38\%$ for DSSM. 
\paragraph{Displacement of unchanged videos.}
On those same empty histories, Copy5 and DSSM emit identical
lists. When global trimming prioritises rank before freshness,
Copy5 recovers $0.21\%$ versus $0.38\%$ for DSSM. Other videos
change which postings survive. With freshness first, this gap
shrinks to $-0.02$ pp ($[-0.06,0.03]$, Appendix~\ref{app:priority}).
The full index therefore matters even for videos with empty histories.

\begin{table}[t]
\centering\small
\caption{\textbf{One click index, two outcomes.} Next-hour recall
(\%) after trimming to the same hourly posting count. The final
column compares the unadapted generator with DSSM in pp.}
\label{tab:priority}
\begin{tabular*}{\columnwidth}{@{\extracolsep{\fill}}lrrrrr@{}}
\toprule
\rowcolor{tableHeader}Priority & DSSM & Copy5 & Base & Adapted & Gap\\
\midrule
\multicolumn{6}{@{}l}{\textit{Click audiences}}\\
Uniform & 1.86 & 1.19 & 2.20 & 2.63 & \gain{0.34}\\
Rank & 1.87 & 0.87 & 2.37 & 3.01 & \gain{0.50}\\
\rowcolor{methodHighlight}Newest & 1.87 & 1.60 & 2.41 & 3.03 & \gain{0.53}\\
\midrule
\multicolumn{6}{@{}l}{\textit{Order audiences}}\\
Uniform & 1.72 & 1.25 & 1.90 & 2.25 & \gain{0.18}\\
Rank & 1.73 & 1.08 & 2.05 & 2.63 & \gain{0.32}\\
\rowcolor{methodHighlight}Newest & 1.73 & 1.80 & 2.09 & 2.76 & \gain{0.36}\\
\bottomrule
\end{tabular*}
\end{table}

Table~\ref{tab:priority} compares three priority rules. We first retain up to five entries per cell as in Table~\ref{tab:asof}.
Each hour all eight indexes receive the same number of slots, equal
to the smallest retained count that hour. Uniform trimming takes the
expected value over subsets of that size. The two deterministic
rules sort all retained postings globally by either timestamp
(descending) then rank (ascending), or rank then timestamp. Video
ID breaks remaining ties. No rule observes future outcomes.

We evaluate the same click index against each video's distinct
next-hour clicking and buying audiences separately. Order recovery
measures how often an audience associated with a purchase could
find the video through this route. The pointwise intervals cluster by video and hold other videos' scores fixed.

\paragraph{Competition even without history.}
All click-labelled snapshots with empty history have identical
pre-inversion lists for Copy5 and DSSM within each seed. Yet on
15,302 click video-hours where the latest input has empty history,
rank-first storage recovers $0.21\%$ for Copy5 and $0.38\%$
for DSSM ($-0.17$ pp, $[-0.22,-0.12]$). Changing other videos'
lists alone can displace a cold video. With newest-first storage
the gap shrinks to $-0.02$ pp ($[-0.06,0.03]$).

\paragraph{Time sensitivity.}
Over the final 48 hours, newest-first Base leads DSSM by
$0.50$ pp on clicks ($[0.43,0.57]$)
and $0.32$ pp on orders ($[-0.26,0.89]$).
This slice falls within the main replay period.

\section{Direct Lookup and Candidate Coverage}
\label{app:triggers}
A lookup on a full three-coordinate code can miss videos assigned
to a neighbouring cell. Looking up the first two coordinates instead
admits all 32 possible suffixes, including unrelated ones. A middle
option retains the original code, fixes its first two coordinates and
queries its five nearest alternative suffixes. The original code
gets the largest weight. We decrease the weight with neighbour rank
and multiply it by the action weight before merging.
Table~\ref{tab:triggers} compares candidate shares within each block.
Using six keys captures over half the increase in retrieval share
obtained with the full prefix.
The comparison covers candidates before final ranking.

\begin{table}[ht]
\centering\small
\caption{Changes in candidate shares relative to the first row
of each block. Relative changes are rounded to multiples of 10\%.
Exclusive refers to candidates credited only to this route.}
\label{tab:triggers}
\begin{tabular*}{\columnwidth}{@{\extracolsep{\fill}}lrr@{}}
\toprule
\rowcolor{tableHeader}Configuration & Retrieval & Exclusive\\
\midrule
Exact key & Ref. & Ref.\\
Exact plus five neighbours & +40\% & +40\%\\
Two-coordinate prefix & +70\% & +70\%\\
\midrule
Without preliminary ranking & Ref. & Ref.\\
With preliminary ranking & +60\% & +50\%\\
\bottomrule
\end{tabular*}
\end{table}

\section{Indexing Every Sampled Test Input}
\label{app:all}
The test split contains all sampled input records for its videos,
including records with no observed future action. It covers part
of production traffic. Missing subsequent observations can mean
incomplete follow-up. We initialise the index with the first
23 hours, score the next 168 and leave the last hour for follow-up.
A new record supersedes
the last one even when it has no subsequent click. DSSM and Copy5 each
write ten distinct codes per record. We checked a fresh scoring
pass against stored rankings on 256 overlapping inputs for all three
seeds. Each DSSM and Copy5 pair shares weights and histories.

Table~\ref{tab:all} scores the mean share of each video's distinct
next-hour clicking audiences retaining that video. Only the scoring
denominator requires an observed click. We average over 335,090
video-hours from 46,311 videos. Each seed builds an independent
index. The smallest hourly posting count across the six
indexes determines their shared budget. The policies in Appendix~\ref{app:priority}
allocate that budget. In the final 48 hours, the gap at cap five
is $+0.25$ pp ($[0.19,0.32]$), falling to $-0.62$ pp
($[-0.68,-0.57]$) at equal storage under uniform trimming.
Videos may recur across windows.

\paragraph{Coverage at fixed storage.}
Table~\ref{tab:reach} counts video-hours with at least one posting
over all active video-hours in the 24-hour index. For round robin,
sort each video's surviving entries by predicted rank. Allocate first
entries across videos before second entries and so on, breaking ties
by freshness, original rank and video ID. With $B$ available slots
and $V$ videos surviving the cell cap, this retains exactly
$\min(B,V)$ distinct videos, the largest possible number.
We average each seed's coverage across the same active video-hours.
In the last 48 hours, newest-first
and rank-first Copy5 attain $38.48$ and $88.07\%$ coverage,
respectively. Click recall on 96,791 video-hours falls from
$1.29$ to $0.69\%$. DSSM coverage moves from $63.26$ to
$63.87\%$ with recall near $1.53\%$ under both rules.
No per-user request frequencies enter these estimates.

\paragraph{Minimum replacements at a coverage target.}
Let $P$ list all surviving postings in newest-first order,
with rank and video ID breaking ties. Let $J$ be the positions
of each video's first occurrence, in that order. Each item in
$J$ refers to one video even if the video occurs in several
cells. With zero-based positions, $D=|\{j\in J:j<B\}|$.
Clip an infeasible target to $F'=\min(F,B,|J|)$ and report
the deficit $F-F'$. Use the following procedure after the cell cap.

\begin{quote}
\small\ttfamily
keep = set(range(B))\\
need = max(0, F' - D)\\
drop = sorted(keep - set(J), reverse=True)\\
for i in range(need):\\
\hspace*{1em}keep.remove(drop[i])\\
\hspace*{1em}keep.add(J[D+i])
\end{quote}

Dropping an unprotected posting leaves its video represented.
Every admission adds a distinct video, so the output covers
$\max(D,F')$ videos in exactly $B$ slots. A subset of the
capped list cannot violate any local cap. With a fixed count
of swaps, keeping earlier positions and admitting the earliest
possible first occurrences gives the lexicographically earliest
feasible position vector. A forward scan finds the first occurrences
and a backward scan finds the evictions in expected linear time
using a hash set. The rule optimises retention of the original
priority order.

For example, if the ordered video IDs are $(a,a,b,a,c,d)$ and
$B=4$, a target of three changes only the fourth slot, giving
$(a,a,b,c)$. A target of five yields $(a,b,c,d)$ and a reported
shortfall of one. We verified budget, feasibility, minimum swaps
and priority against exhaustive subset search in 35,540 cases
(up to six positions, three video IDs, all budgets, targets zero
through four).

\paragraph{Feasibility varies by scorer.}
Take the ceiling of the target fraction times
active videos every hour. Check mean capacity across seeds. At $80\%$, all 168 hours are feasible
for Copy5 and none for DSSM. With the former, replacing
$17.19\%$ of retained postings yields $80.00\%$ coverage at
$1.27\%$ recall. At $90\%$, the number of feasible hours
is 165. Average coverage alone can hide hourly misses.

\paragraph{Completing the competition set.}
The label-selected panel in Table~\ref{tab:asof} supports
per-input scoring but drops competitors. For the main replay,
we reconstruct the two messages from stored fields and past
events. All 56,000 message pairs match the archived prompts
exactly. We reuse existing click rankings and run each
frozen checkpoint on the remaining inputs. On 16 hash-selected prompts we compare reruns with stored rankings. Both checkpoints reproduce all ranked lists,
including short lists. The two models use the original text-only
beam engine in bfloat16. We keep the first ten distinct
valid triples or fewer if necessary. No label is included in a
prompt and we never substitute a baseline for a short list.
We use batch size one here. The inputs and engine differ from the batch-16
benchmark in \S\ref{sec:probe}.

\paragraph{Splits and time.}
The 65,177 test videos have zero intersection with the
32,584,707 distinct video IDs in the natural training export,
562,385 in adaptation training or 12,566 in adaptation validation.
The Base checkpoint predates the first recorded input in
the replay window. Adapted trains on other videos from the replay
period. The temporal comparison uses model checkpoint dates.

\paragraph{Scoring.}
For each hour $t$, let $A_t$ contain the active videos and
$Y_{vt}$ their distinct recorded click cells in $(t,t+1\,\mathrm{h}]$.
Deduplicate by video, hour and cell across overlapping label
windows. Write $H_{vt}$ for the intersection of $Y_{vt}$ with
the cells retaining $v$. For recall, average
$|H_{vt}|/|Y_{vt}|$ over nonempty targets. For hits per thousand,
use $1000\sum_{vt}\ind[|H_{vt}|>0]/\sum_t |A_t|$. Repeat the
recall calculation for order cells without changing the click
index. Unobserved events receive no credit. A purchase match is
an opportunity for lookup, irrespective of the actual route
that served the video. Follow-up is incomplete and logging
depends on historical exposure.

\paragraph{Routing under a call limit.}
Before inference at each hour with $m$ new input records, route
$\lfloor m/4\rfloor$ to Adapted and the others to DSSM. Sort by
the SHA-256 hash of the input ID (Hash), or first by the number
of past events in ascending (Short) or descending (Long) order
with that hash breaking ties. Each policy rebuilds the index
using its own earlier choices. We sum prefill lengths before
appending the behaviour token, including chat formatting, for
the routed inputs. These lengths exclude beam expansion, decoding
and baseline work. The policies are simulated using cached
scores. Token volume is a workload indicator.

\begin{table}[!t]
\centering\small
\caption{\textbf{Capacity sensitivity.} Next-hour click recall (\%) over
335,090 video-hours. The upper block uses only a cell cap.
The last row sets one global slot per active video, assigned
newest first. Other global rules share the smallest hourly
post-cap count.}
\label{tab:fullscan}
\begin{tabular*}{\columnwidth}{@{\extracolsep{\fill}}lrrrr@{}}
\toprule
\rowcolor{tableHeader}Cap or rule & DSSM & Copy5 & Base & Adapted\\
\midrule
1 & 0.57 & 0.78 & 0.93 & 1.22\\
5 & 1.64 & 1.90 & 2.38 & 3.20\\
6 & 1.82 & 2.05 & 2.61 & 3.48\\
20 & 3.12 & 3.18 & 4.09 & 5.42\\
50 & 4.11 & 3.95 & 5.02 & 6.68\\
No cap & 5.52 & 4.94 & 6.34 & 8.07\\
\midrule
\multicolumn{5}{@{}l}{\textit{After cap five and global trimming}}\\
Uniform & 1.61 & 0.96 & 1.84 & 2.20\\
Rank & 1.63 & 0.75 & 2.04 & 2.57\\
Newest & 1.63 & 1.36 & 2.07 & 2.61\\
Protect & 1.63 & 1.23 & 2.09 & 2.59\\
Fixed & 0.87 & 0.74 & 1.09 & 1.39\\
\bottomrule
\end{tabular*}
\end{table}

\begin{table}[!t]
\centering\small
\caption{\textbf{Cost, coverage and timing.} Generator input tokens
as a percentage of full Adapted, then coverage and click recall
(\%) protecting every feasible video. Last two columns show
newest-first recall (\%) in the final 48 hours.}
\label{tab:robust}
\begin{tabular*}{\columnwidth}{@{\extracolsep{\fill}}lrrrrr@{}}
\toprule
\rowcolor{tableHeader}Policy & Tokens & Cover & Click & Late click & Late order\\
\midrule
DSSM & 0.00 & 65.50 & 1.63 & 1.53 & 1.38\\
Copy5 & 0.00 & 91.63 & 1.23 & 1.29 & 1.33\\
Base & 100.00 & 74.61 & 2.09 & 1.92 & 1.73\\
Adapted & 100.00 & 82.35 & 2.59 & 2.41 & 2.20\\
\midrule
Hash & 24.81 & 72.29 & 1.92 & 1.78 & 1.75\\
Short & 17.76 & 72.63 & 1.61 & 1.53 & 1.49\\
Long & 33.92 & 71.10 & 2.35 & 2.21 & 2.16\\
\bottomrule
\end{tabular*}
\end{table}

Of 79,679 ranked lists, 58,609 for Base and 59,236 for Adapted
contain ten valid unique codes. See Tables~\ref{tab:fullscan} and~\ref{tab:robust}. At cap five, Base and Adapted
retain $1.27$ and $1.43$ times as many postings as DSSM. Even
with uniform trimming the Adapted advantage over DSSM is
$0.59$ pp ($[0.55,0.62]$). At an illustrative $80\%$ coverage
floor, Copy5 and Adapted both meet the target every hour.
The latter replaces $13.36\%$ of newest-first slots for $2.60\%$
click recall versus $1.27\%$ for Copy5.

The token-capped follow-up uses 12.84M prompt tokens for Long,
12.94M for Hash and 12.87M for Short, out of 52.16M for full
generation. The rounding residual is less than one additional
prompt per hour. Looking only at empty histories, Long trails
Hash by $0.15$ pp ($[-0.20,-0.09]$). The seven time blocks reuse videos. In the final
48 hours Adapted gains $0.87$ pp on 96,791 click video-hours
($[0.79,0.95]$) and $0.82$ pp on order video-hours
($[0.11,1.53]$) over DSSM.

\subsection{Routing Under a Compute Budget}
\label{app:route}
\paragraph{Routing a fixed number of calls.}
Each hour we route a quarter of inputs, rounded down, to
Adapted and the rest to DSSM. Hash selects by input hash.
Short and Long prefer fewer and more history events respectively,
breaking ties by hash. With 19,848 calls each, Long beats Hash
by $0.43$ pp on clicks ($[0.40,0.47]$), but trails by $0.16$ pp
on empty histories ($[-0.22,-0.10]$). Long consumes $33.92\%$
of full generator input tokens versus $24.81\%$ for Hash.

\paragraph{Matching the input token budget.}
Under Hash's hourly input token allowance, Long reaches
$2.21\%$ versus $1.92\%$ for Hash ($+0.29$ pp, $[0.26,0.33]$).
The order interval crosses zero. Short reaches $1.65\%$ overall
but $0.74\%$ on empty histories versus $0.30\%$ for Long.
Decoding and batching costs can still differ.

\paragraph{Common list lengths.}
For each pair in Table~\ref{tab:common}, we apply the cell cap and
shared hourly storage limit before matching individual cells.
We construct three pairs for each comparison, pairing Copy5 with
its own tower seed and each generator with all three seeds.
We truncate before loading outcomes. We average the three recalls
for each video-hour and cluster paired differences by video.
The retained fraction sums common lengths over seeds, hours and
cells and divides by the original total across the same units.

For Base, positions beyond the common prefixes contribute
$0.503$ pp of click recall versus $0.270$ pp for DSSM.
The difference is $0.233$ pp ($[0.209,0.257]$).
Within the common lengths, Copy5 loses $0.071$ pp
($[-0.089,-0.053]$) on clicks. The order difference is
$+0.060$ pp ($[-0.091,0.211]$).
Each row compares a pair of models on its own common prefix.

\paragraph{Contemporaneous baseline adaptation.}
To test whether access to the adaptation examples suffices,
we start from DSSM seed 42. We freeze its towers and optimise
an affine map $Wq+b$ of the normalised 64-dimensional click
query $q$. Initialise $W=I$ and $b=0$, normalise the output
again and retain the document vectors, scale of 30 and cell biases.
This adds 4,160 parameters. The source is the same 900,000
records used for Adapted. We use records with at least one
click or cart cell. Give each distinct target in their union
equal mass within a record. Minimise full-vocabulary cross-entropy
for one shuffled pass using AdamW (learning rate $10^{-3}$,
weight decay $0.01$, batch 384, gradient norm cap one, seed 42).
We evaluate the final update.

The additional scorer can fill the same hourly budgets as
Table~\ref{tab:joint} in all 168 hours. Click recall improves
by $0.15$ pp ($[0.12,0.18]$) with coverage changing from
$62.43\%$ to $60.54\%$. Base leads the adjusted scorer by
$0.30$ pp ($[0.26,0.34]$). For orders, the adjusted scorer
moves from $1.53\%$ to $1.56\%$ ($+0.03$ pp, $[-0.20,0.26]$).
Adapted leads it by $0.93$ pp ($[0.57,1.28]$).

\subsection{Counting Videos and Merging Channels}
\label{app:supply}
\paragraph{One observation per video.}
We keep all competitors when building the index. For the video
comparison, the first sampled cutoff must fall within the first
145 of 168 scored hours. This leaves 24 consecutive retrieval
opportunities for every included video. We do not require a
second input or any future event. The original posting batch
remains eligible for 24 hours unless a more recent batch
replaces it. At each hour we match list lengths separately
against each DSSM seed, as in Table~\ref{tab:common}.

We average binary indicators over seeds within each video,
then compute paired differences across videos. Intervals
condition on fitted models, competitors and sampled cutoffs.
Missing outcomes count as misses. A match may follow an
earlier sale.

Of 65,177 videos, 49,172 first appear in this range. The
source marks 9,342 of these as new and 39,830 as updates.
Across all 49,172 videos, matching list lengths gives Base
$12.59\%$ with at least one click match versus $11.17\%$
for DSSM. On the new-video subset, the three seed comparisons
yield 104, 110 and 118 videos with a match only under Base,
against 63, 55 and 57 only under DSSM. 
\paragraph{Auditing the expiry time.}
We cross-check all sampled test inputs against the original
hourly records by video ID and business hour. All are present.
For each of the 9,342 new-video triggers, the first
sampled input is also its first input in this export.
Of 7,235 initially empty videos, 4,167 have another recorded
input within 24 hours. Only 333 have a sampled update in that
window. Full timestamps determine when we stop credit. We
have no model predictions for the missing updates and do not
fill them with a baseline.

Let the first input have age zero, the next input arrive at age
$u$ (infinite if absent), and $d$ be the publication delay.
A list built at age $a$ is scored on clicks in the hour after
age $a+d$. We require $a+d<24$ and either $a+d<u$ for early
expiry or $a<u$ for replacement. Ages before publication
earn no credit. A video with no eligible hour stays in the
denominator. Both scorers have the same prefix limits when
their delays are equal. The comparison with immediate DSSM
uses different snapshots, so it need not match per-request
lengths.

\begin{table}[!ht]
\centering\small
\caption{\textbf{Incremental recall after removing duplicates.}
Entries are the additional matches in percentage points of
next-hour recall over an unchanged DSSM index. Matched lists
add the same count to each cell. Capped lists also limit the
merged length to five.}
\label{tab:merge}
\begin{tabular*}{\columnwidth}{@{\extracolsep{\fill}}lrrrr@{}}
\toprule
&\multicolumn{2}{c}{Click}&\multicolumn{2}{c}{Order}\\
\cmidrule(lr){2-3}\cmidrule(lr){4-5}
\rowcolor{tableHeader}Additions & DSSM & Base & DSSM & Base\\
\midrule
All remaining & 0.578 & 1.121 & 0.489 & 0.871\\
\rowcolor{methodHighlight}Matched & 0.413 & 0.542 & 0.350 & 0.505\\
Capped & 0.143 & 0.185 & 0.095 & 0.184\\
\bottomrule
\end{tabular*}
\end{table}

\paragraph{Incremental candidates.}
Table~\ref{tab:merge} reports additional recall before
and after the following controls.
We first build each index independently under the hourly
storage budget of Table~\ref{tab:joint}. One DSSM seed supplies
all incumbent candidates. For each alternative, remove every
video already present in the same incumbent cell. Let $n_s$ be
the incumbent count in cell $s$, and let $a_s,b_s$ be the two
residual lengths in that cell. Append the first
$\min(a_s,b_s)$ remaining postings, preserving order.
The stricter version appends $\min(a_s,b_s,5-n_s)$.
The two resulting lists have the same length for every cell
and retain all incumbents. All quotas are set before reading
labels. We score only new matches, keeping every original
target in the denominator. The six ordered seed pairs share
videos, so we average them within video-hour before computing
paired intervals. The comparison covers direct lookup before filtering and ranking.

\begin{figure}[!ht]
\centering
\begin{tikzpicture}[x=1cm,y=.63cm,font=\footnotesize\sffamily,every node/.style={inner sep=1pt}]
\fill[methodHighlight] (0,2.06) rectangle (8.29,3.24);
\foreach \x in {0,0.2,0.4,0.6}{
 \draw[gridGray] (2.2+7.3*\x,.64)--(2.2+7.3*\x,4.57);
 \node[below] at (2.2+7.3*\x,.63) {$\x$};}
\foreach \y/\name in {3.95/All residuals,2.65/Matched,1.35/Final cap}
 \node[anchor=west] at (.02,\y) {\name};
\foreach \y/\v/\lo/\hi in {
4.16/0.543/0.514/0.573,2.86/0.129/0.113/0.145,1.56/0.042/0.034/0.050}{
 \draw[tableMethod,thick] (2.2+7.3*\lo,\y)--(2.2+7.3*\hi,\y);
 \fill[tableMethod] (2.2+7.3*\v,\y) circle(1.95pt);
 \node[anchor=east,text=tableMethod] at (8.17,\y) {$+\v$};}
\foreach \y/\v/\lo/\hi in {
3.74/0.382/0.186/0.577,2.44/0.156/0.027/0.284,1.14/0.089/0.024/0.154}{
 \draw[gainInk,thick] (2.2+7.3*\lo,\y)--(2.2+7.3*\hi,\y);
 \fill[gainInk] (2.2+7.3*\v,\y) ++(-1.8pt,-1.8pt) rectangle ++(3.6pt,3.6pt);
 \node[anchor=east,text=gainInk] at (8.17,\y) {$+\v$};}
\fill[tableMethod] (2.2,5.05) circle(2pt);
\node[right] at (2.38,5.05) {Click};
\fill[gainInk] (3.88,5.05) ++(-1.8pt,-1.8pt) rectangle ++(3.6pt,3.6pt);
\node[right] at (4.06,5.05) {Order};
\node[anchor=east] at (8.17,5.05) {Gain (pp)};
\end{tikzpicture}
\caption{\textbf{Incremental recall above an existing two-tower index.}
Base versus a second DSSM after deduplication. The three policies
admit all remaining entries, equalise additions per cell, or
also limit the combined list to five. Lines show paired 95\%
intervals for video-hours with clicks or orders, respectively.}
\Description{The incremental lead narrows for both outcomes as the
number of additional entries is restricted.}
\label{fig:increment}
\end{figure}
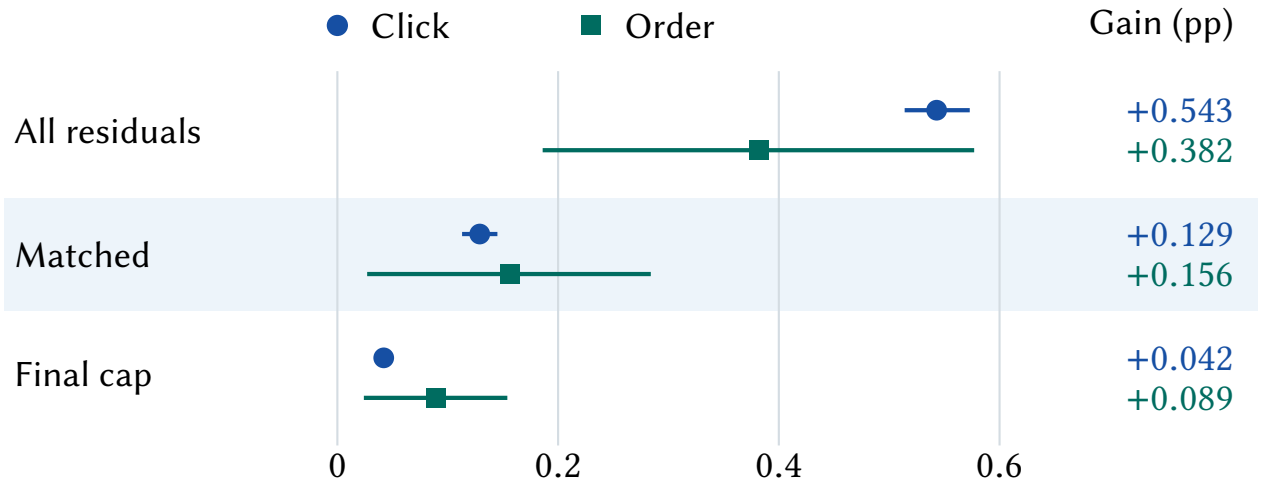
\paragraph{Sensitivity to the incremental budget.}
Figure~\ref{fig:increment} separates the effect of adding more
entries from the quality of the added entries. For clicks,
matching the number of additions reduces the advantage from
$0.543$ to $0.129$ pp. Restricting each merged list to five
leaves $0.042$ pp. For orders, the corresponding estimates are
$0.382$, $0.156$ and $0.089$ pp. Their intervals are wider
because far fewer video-hours contain orders.

The empty-history slice contains 16,714 video-hours with clicks.
Matching additions gives a click gain of $0.060$ pp with a
paired interval of $[0.016,0.103]$. The final cap reduces
the estimate to $0.007$ pp ($[-0.012,0.026]$). Orders are rare in this slice. The matched order
difference is $-0.074$ pp ($[-0.220,0.072]$).

\begin{table}[!ht]
\centering\small
\caption{\textbf{Replacement budget sensitivity.}
Net recall gains in pp with paired 95\% intervals. At most
$k$ entries per cell change, affecting $15.72\%$, $24.07\%$
and $28.29\%$ of incumbent postings, respectively. The second
tower replaces the same positions as Base.}
\label{tab:swap_detail}
\setlength{\tabcolsep}{2pt}
\begin{tabular*}{\columnwidth}{@{\extracolsep{\fill}}llrr@{}}
\toprule
\rowcolor{tableHeader}Target & $k$ & Base vs.\ original & Base vs.\ tower\\
\midrule
\rowcolor{methodHighlight}Click & 1 & $+0.034\ [0.020,0.048]$ & $+0.067\ [0.056,0.078]$\\
 & 2 & $+0.038\ [0.021,0.056]$ & $+0.098\ [0.084,0.111]$\\
 & 5 & $+0.043\ [0.024,0.061]$ & $+0.110\ [0.095,0.125]$\\
\rowcolor{methodHighlight}Click, empty & 1 & $+0.066\ [0.031,0.101]$ & $+0.042\ [0.007,0.077]$\\
 & 2 & $+0.064\ [0.024,0.105]$ & $+0.041\ [0.001,0.081]$\\
 & 5 & $+0.070\ [0.025,0.115]$ & $+0.053\ [0.011,0.095]$\\
\rowcolor{methodHighlight}Order & 1 & $+0.158\ [0.040,0.275]$ & $+0.130\ [0.023,0.237]$\\
 & 2 & $+0.138\ [-0.008,0.284]$ & $+0.133\ [0.012,0.255]$\\
 & 5 & $+0.126\ [-0.025,0.277]$ & $+0.136\ [0.010,0.261]$\\
\bottomrule
\end{tabular*}
\end{table}

\paragraph{Fixed-length replacement.}
The addition experiment preserves every incumbent, leaving
no opportunity to improve a full list. In a separate replay,
let $q_s=\min(k,n_s,a_s,b_s)$ for $k\in\{1,2,5\}$.
Both challengers replace the last $q_s$ incumbent entries with
their first $q_s$ distinct residuals. They retain the same
incumbent prefix. Empty cells and cells with no common offer
remain unchanged. We verify equal lengths and replacement
counts in every cell, hour and ordered seed pair before scoring.
All outcome rows remain in the denominator. Gains are net of
lost matches on displaced videos.

The one-position comparison was motivated by the weak result
for filling vacancies on empty histories. Table~\ref{tab:swap_detail} reports
all three exploratory comparisons with pointwise intervals.
Against the unmodified index, the order recall gain at one
replacement is $0.158$ pp ($[0.040,0.275]$). At two or five,
the intervals include zero. On empty-history order rows, neither challenger changes recall at one replacement.
The index stores the same number of entries after replacement,
but producing and comparing both alternatives requires extra
work. The matched quotas are an offline diagnostic.

\paragraph{Retaining historical predictions.}
For each of the 168 index snapshots, gather predictions
from the preceding 24 input hours including the current one.
Rank each video's batches from latest to earliest. Deduplicate
video--cell pairs in favour of their newest occurrence.
Within each cell, prefer lower batch layer, then better
predicted rank. To approximate the deployed rule, we break ties by
freshness and video ID.

Each index keeps up to five entries per cell. Match the two
lengths in each cell and hour, without a separate global trim.
On average the shared index is about $0.9\%$ larger than
with only the newest layer under the same
rank-first ordering. For each video, score any match over the
same 24-hour horizon, allowing later batches. We replay updates at the sampled cutoffs.
At two hours of delay, across all 9,342 new videos, the click
advantage is $0.80$ pp ($[0.55,1.05]$). The order difference
is $+0.004$ pp ($[-0.028,0.036]$).

\begin{table}[!ht]
\centering\small
\caption{\textbf{A day of retrieval with two hours of delay.}
Among initially empty videos, the share with at least one
click match (\%) under alternative layer rules. Rank and time
are priorities within a layer. Paired intervals compare Base
with DSSM in pp.}
\label{tab:layers}
\begin{tabular*}{\columnwidth}{@{\extracolsep{\fill}}llrrr@{}}
\toprule
\rowcolor{tableHeader}Layers & Priority & DSSM & Base & Gap [95\% CI]\\
\midrule
Latest & Rank & 1.193 & 1.774 & $+0.581\ [0.347,0.814]$\\
All & Rank & 1.193 & 1.774 & $+0.581\ [0.347,0.814]$\\
All & Time & 1.571 & 2.018 & $+0.447\ [0.220,0.674]$\\
\bottomrule
\end{tabular*}
\end{table}

\paragraph{Sensitivity to within-layer ordering.}
In Table~\ref{tab:layers}, switching from predicted rank to
freshness within each layer raises both rates. It also reduces
the difference between scorers. The matched lengths can change
when we retain older batches. Compare methods within each row.
The top two rows coincide to three decimals on this subset.
The extra historical postings have little effect on whether
an initially empty video ever matches.

The first prediction and the full day answer different
questions. With early expiry and two hours of delay, using
rank within layers gives a first-prediction difference of
$0.166$ pp ($[0.038,0.294]$). Using freshness gives $0.101$
pp ($[-0.024,0.226]$). The latter interval crosses zero, as
in Table~\ref{tab:refresh}.

\subsection{Allocation During a Refresh Delay}
\label{app:lag_extra}
\begin{table}[!t]
\centering\small
\caption{\textbf{Serving while generation is pending.} Next-hour click
recall (\%). Wait uses the last available batch. Insert and Fill
use the same provisional lists. First denotes first sampled
appearances, where waiting always gives zero.}
\label{tab:lag}
\begin{tabular*}{\columnwidth}{@{\extracolsep{\fill}}lrrrrr@{}}
\toprule
\rowcolor{tableHeader}Model, lag & Wait & Insert & Fill & First, insert & First, fill\\
\midrule
Base 1h & 1.16 & 1.11 & 1.18 & 3.66 & 0.46\\
Base 2h & 1.10 & 1.06 & 1.15 & 3.65 & 0.44\\
\midrule
Adapted 1h & 1.44 & 1.35 & 1.48 & 3.66 & 0.59\\
Adapted 2h & 1.39 & 1.28 & 1.46 & 3.65 & 0.59\\
\bottomrule
\end{tabular*}
\end{table}

We fix the budget before any model runs. For $N$ active videos
we store $2N$ postings, cap each cell at five and initially read
the first two. We publish each batch zero, one or two hours
after the input cutoff. These scenarios vary a single delay.
The operational estimate also includes waiting for the next cutoff.

\paragraph{The cost of waiting.}
Wait retains the last published batch until replacement or expiry,
counting unavailable videos as misses. Even with a two-hour delay,
Base recovers $1.10\%$ of next-hour clicking cells versus $0.86\%$
for immediate DSSM. But Wait misses every first sampled appearance
(17,104 scored video-hours). We therefore issue an immediate
DSSM list for videos without a valid published batch.

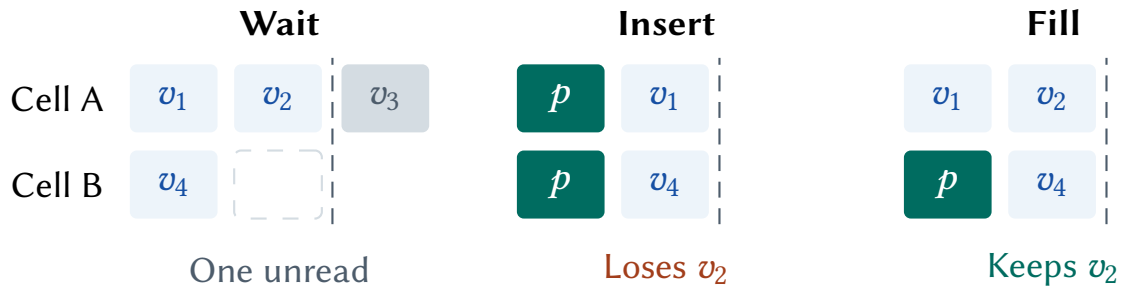
\begin{figure}[!t]
\centering
\begin{tikzpicture}[x=1cm,y=.57cm,font=\footnotesize\sffamily,
 chip/.style={minimum width=.58cm,minimum height=.45cm,rounded corners=1.3pt,inner sep=0pt,fill=methodHighlight,text=tableMethod},
 new/.style={chip,fill=gainInk,text=white},
 tail/.style={chip,fill=gridGray,text=plotGray}]
\foreach \x/\str in {0/Wait,2.56/Insert,5.12/Fill}{
\node[font=\bfseries\footnotesize\sffamily] at (\x+.7,2.88) {\str};
\draw[densely dashed,plotGray] (\x+1.05,.54)--(\x+1.05,2.47);}
\node[left] at (-.35,2) {Cell A};
\node[left] at (-.35,1) {Cell B};
\foreach \x/\y/\s in {0/2/1,.69/2/2,0/1/4,3.25/2/1,3.25/1/4,5.12/2/1,5.81/2/2,5.81/1/4}{
\node[chip] at (\x,\y) {$v_{\s}$};}
\node[tail] at (1.4,2) {$v_3$};
\foreach \x/\y in {2.56/2,2.56/1,5.12/1}{\node[new] at (\x,\y) {$p$};}
\node[chip,fill=white,draw=gridGray,dashed] at (.69,1) {};
\node[text=plotGray] at (.7,.02) {One unread};
\node[text=lossInk] at (3.26,.02) {Loses $v_2$};
\node[text=gainInk] at (5.82,.02) {Keeps $v_2$};
\end{tikzpicture}
\caption{\textbf{Four postings, two reads per cell.} Dashed lines
mark the read limit. A provisional video $p$ targets both cells
ahead of $v_1,v_4,v_2,v_3$ in priority order. Fill replaces only
the unread $v_3$ with a posting in B.}
\Description{Insertion displaces a readable video from A. Fill preserves both entries in A and admits the provisional video only to B.}
\label{fig:fill}
\end{figure}
\paragraph{Allocation of provisional postings.}
Insert lets provisional postings compete by input time.
At two hours Insert recovers $3.65\%$ on first appearances but costs
$0.43$ pp on videos with a published batch. Overall Base recall
falls by $0.033$ pp ($[-0.053,-0.013]$, Table~\ref{tab:lag}).

Fill protects the readable prefix of every cell. In priority order,
admit a provisional posting to a vacant read position and remove
one unread posting elsewhere. Stop when either supply runs out
(Figure~\ref{fig:fill}). Fill preserves all original direct matches
and recovers $0.44\%$ on first appearances. The overall gain is
$0.052$ pp ($[0.047,0.057]$).

\begin{figure}[!t]
\centering
\begin{tikzpicture}[x=.88cm,y=.55cm,font=\footnotesize\sffamily,
 every node/.style={inner sep=1pt}]
\fill[methodHighlight] (2.91,-.3) rectangle (4.05,5.1);
\foreach \x/\a/\b in {1/4.69/.027,2/5.93/.052,3/6.93/.077,4/7.62/.099,5/0.00/.000}{
\pgfmathsetmacro{\xx}{1.15*\x+1.18}
\node[font=\bfseries\footnotesize\sffamily] at (\xx,4.8) {\x};
\fill[tableMethod!75] (\xx-.33,2.45) rectangle (\xx+.33,2.45+.19*\a);
\node[above] at (\xx,2.46+.19*\a) {$\a$};
\fill[gainInk!85] (\xx-.33,.02) rectangle (\xx+.33,.02+15*\b);
\node[above] at (\xx,.03+15*\b) {$0\b$};}
\foreach \y in {0,2.43}{\draw[plotGray] (1.82,\y)--(7.47,\y);}
\node[anchor=west,font=\bfseries\footnotesize\sffamily] at (-1.32,4.8) {Read depth};
\node[align=left,anchor=west,text=tableMethod] at (-1.32,3.51) {Extra readable\\postings (\%)};
\node[align=left,anchor=west,text=gainInk] at (-1.32,1.06) {Click recall\\gain (pp)};
\end{tikzpicture}
\caption{\textbf{Read cost of filling vacancies.} Base with a
two-hour delay. Each bar compares Fill with Wait at the same
depth. At depth five every stored entry is readable, leaving
nothing to exchange.}
\Description{Additional readable postings rise from 4.69 percent at depth one to 7.62 at four. Recall gains range from 0.027 to 0.099 points, falling to zero at depth five.}
\label{fig:depth}
\end{figure}
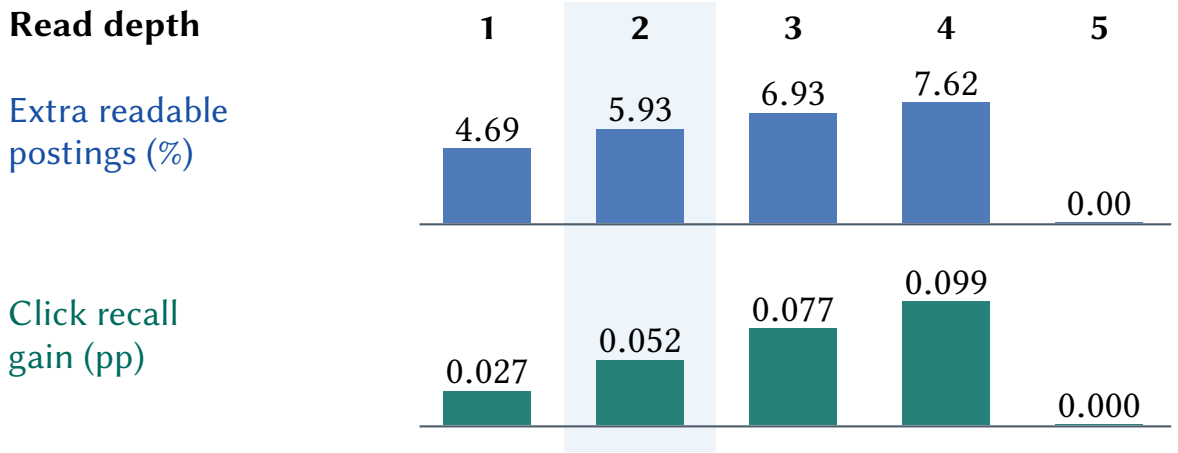
\paragraph{Candidate volume and selection quality.}
At depth two, Fill exposes $5.93\%$ more readable postings
across cells and hours (Figure~\ref{fig:depth}). Each posting counts once, regardless of request traffic. To isolate selection, we fix the number of
additions in \emph{each cell, hour and seed}. Both alternatives
keep the same published prefixes. This matches direct result counts for any fixed traffic mix.

Uniform samples pending offers within each cell.
With $q$ slots for $m$ offers, we score each offer with probability
$q/m$ to compute expected recall. The difference between Fill
and Uniform is
$-0.0002$ pp ($[-0.0011,0.0008]$). In $89.10\%$ of cell-hours
receiving additions, every offer fits. Restore gives priority to trimmed generator postings in freshness order
and uses provisional offers for the remainder. This reallocates $53.90\%$ of additions to already
published videos. Fill leads by $0.0102$ pp
($[0.0054,0.0150]$). Access matters more here than the order of pending offers.

\begin{table}[!ht]
\centering\small
\caption{\textbf{Allocation at fixed read volume.} Click recall (\%) starting at depth two. Uniform and
Restore match Fill within every cell. Deep matches the hourly
total. $w^*$ is the first-appearance weight at which Fill and
Deep tie.}
\label{tab:match}
\begin{tabular*}{\columnwidth}{@{\extracolsep{\fill}}lrrrrr@{}}
\toprule
\rowcolor{tableHeader}Model, lag & Fill & Uniform & Restore & Deep & $w^*$\\
\midrule
Base 1h & 1.183 & 1.183 & 1.179 & \textbf{1.203} & 1.85\\
\rowcolor{methodHighlight}Base 2h & 1.149 & 1.149 & 1.139 & \textbf{1.168} & 1.82\\
Adapted 1h & 1.477 & 1.476 & 1.478 & \textbf{1.564} & 3.88\\
Adapted 2h & 1.460 & 1.459 & 1.457 & \textbf{1.589} & 5.24\\
\bottomrule
\end{tabular*}
\end{table}

\paragraph{Comparison with deeper retrieval.}
If the per-cell limit can vary, Deep spends the same hourly
total as Fill by reading further into published lists, newest
unread entry first. This changes where reads occur and can
raise peak request cost. Deep wins across both checkpoints,
both delays and all four depths with spare entries. For Base at two hours and depth two, Deep gains $0.0186$ pp
($[0.0104,0.0268]$). Taking the shallowest unread entries first,
then breaking ties by freshness, also yields $1.168\%$.

Deep always misses first appearances. Let $p$ be their share
of scored video-hours, $r$ their recall under Fill, and $d$ the
overall recall advantage of Deep. Weighting first appearances
by $w$ and all others by one gives Fill the lead when
$(w-1)pr>d$. For Base at two hours, $p=5.10\%$ and $r=0.4445\%$,
so the crossover is $w^*=1.82$ (Table~\ref{tab:match}).
These weights express a preference over logged outcomes.
First appearance in the sample can follow actual publication
by many hours.

\paragraph{Separating input time from serving time.}
An hour $t$ in the replay represents an input cutoff. For the
delayed stress test let $A_t$ contain every video with an input
in $(t-24\,\mathrm{h},t]$. For delay $d$ hours take the most recent
input in $(t-24\,\mathrm{h},t-d\,\mathrm{h}]$ for each member
of $A_t$. This leaves earlier batches in use until superseded
or expired. A video without such a batch stays in the denominator.
At one and two hours, $4.00\%$ and $8.00\%$ of active video-hours
respectively have no available batch. An earlier batch substitutes
for a pending one on $0.48\%$ and $0.91\%$ of active video-hours.

We always evaluate the same 335,090 outcome-bearing video-hours.
Moving the evaluation hour along with the model output would
silently change the target. Here, first arrival means the first
recorded input in the sample. The video may already have existed
elsewhere. Empty history refers to the current input, regardless
of which batch is available. The first-arrival and empty-history
slices thus need not coincide. We keep the same cap of five, trim
to $2|A_t|$ entries globally, and take the first two remaining
videos per cell. We vary the read depth separately.
The total budget is an illustrative
round number below the reference mean of 2.37 slots per active
video, independent of any scorer's realised allocation.

At two hours Base still leads equally delayed DSSM by $0.30$ pp
($[0.27,0.32]$). On 16,714 video-hours with empty history this
narrows to $0.09$ pp ($[0.03,0.16]$). Among the 7,762 scored
video-hours using an earlier batch, the gap is $0.36$ pp
($[0.19,0.52]$). For Base, protecting the first posting before
the two-entry read increases coverage in cells active on other
videos from $30.87\%$ to $38.44\%$. At immediate publication
the corresponding figures are $30.86\%$ and $40.33\%$.

\paragraph{Making room for pending videos.}
Given the delayed generator index, let $K_s$ be the postings
in cell $s$, $R$ the read depth, and $U_s$ the first
$\min(R,|K_s|)$ postings. Let $B$ be total stored entries.
Protect $U=\bigcup_s U_s$. For each video without a published
batch, obtain a temporary DSSM list from its latest input. In
freshness, rank and ID order accept at most $R-|U_s|$ temporary
postings into cell $s$, stopping after $B-|U|$ admissions in
total. Evict one lowest-priority posting outside $U$ for each
admission. Replace temporary batches when their generated lists
arrive. Recompute the protected set on every rebuild.

Every cell receiving an addition was below its read limit.
Its original postings all remain readable, and it stays within
the write cap because $R$ does not exceed that cap. All removed
postings were beyond the original read depth in other cells.
The final size is exactly $B$. With fixed lists, any test that
only asks whether a target pair occurs among these reads can
only maintain or improve its score. The guarantee applies to the
first $R$ entries at lookup, before filtering and candidate merging.

We simulate two uses of the same provisional lists. Ordinary
insertion pools them with the generated lists before sorting.
Protected insertion uses the rule above. Each run assumes the
tower can complete within the cutoff hour and uses one of the
three DSSM seeds. The provisional stage incurs extra scoring
and index work.

\paragraph{Activity on disjoint videos.}
For each scoring hour, form a set of cells with at least one
logged click on a video outside the test split during the outcome
hour. The training and validation inputs with observed
follow-up events supply these clicks. Collapse overlapping
observations by cell and hour. The sets are computed separately
from each test index and never used to allocate slots. The
videos are disjoint, although users can overlap and Adapted
trained on examples from this period. This check measures
whether a cell shows any contemporaneous commerce activity.

\begin{table}[!t]
\centering\small
\caption{\textbf{Coverage under limited read depth.}
For Adapted, take the first $R$ retained postings per cell.
Active coverage (\%) requires at least one readable posting in a
cell with a click on a non-test video. Hits per thousand count test video-hours
where a recorded clicking cell for the same video retains it.
Both measures include zero-outcome video-hours.}
\label{tab:activity}
\begin{tabular*}{\columnwidth}{@{\extracolsep{\fill}}rrr rr@{}}
\toprule
\rowcolor{tableHeader}&\multicolumn{2}{c}{Active coverage}&\multicolumn{2}{c}{Click hits per 1,000}\\
$R$ & Newest & Protect & Newest & Protect\\
\midrule
5 & 46.66 & 69.26 & 15.36 & 15.24\\
2 & 38.71 & 49.32 & 10.25 & 10.11\\
1 & 30.67 & 35.05 & 6.89 & 6.74\\
\bottomrule
\end{tabular*}
\end{table}

\paragraph{Effect of read depth on coverage.}
Table~\ref{tab:activity} keeps the five-entry write cap fixed.
At full depth, $72.65\%$ of newly searchable video-hours
have a cell active on a different video. Others retain only
cells without observed activity in that slice. Some previously
searchable videos lose active cells even though none lose
their last posting. Per 1,000 active video-hours, newly
searchable videos contribute 1.20 additional click hits while
other videos lose a net 1.32. Total click hits decline in four
of seven consecutive 24-hour blocks and increase in three.
Active coverage grows in every block.

Among video-hours with empty histories, protection increases
ordinary coverage from $26.82\%$ to $44.31\%$. Of newly
searchable video-hours in this group, $71.47\%$ have a cell
active on another video. Observed click hits per 1,000 move
from 1.18 to 1.19 across all empty histories. Coverage grows while click hits remain nearly flat.
\subsection{Sensitivity to Competition and Timing}
\begin{table}[!ht]
\centering\small
\caption{\textbf{Increasing competition.} Seed 42, first with 79,679
inputs and then with one million. Click recall (\%) uses the same
335,090 test video-hours. Equal uses newest-first allocation,
Protect reserves one posting per surviving video first.}
\label{tab:density}
\begin{tabular*}{\columnwidth}{@{\extracolsep{\fill}}rlrrr@{}}
\toprule
\rowcolor{tableHeader}Cap & Scorer & Cap only & Equal & Protect\\
\midrule
6 & DSSM & 1.82 & 1.82 & 1.82\\
6 & Copy5 & 2.05 & 1.54 & 1.44\\
70 & DSSM & 1.81 & 1.81 & 1.81\\
70 & Copy5 & 2.04 & 1.53 & 1.42\\
\bottomrule
\end{tabular*}
\end{table}

\paragraph{Load and capacity.}
Increasing the input sample by a factor of $12.55$ while
retaining the same scored outcomes preserves the ranking
reversal. At the larger load, Copy5 leads DSSM seed 42 by
$0.23$ pp at the cap and trails by $0.28$ pp at equal storage.
We vary the number of competing inputs and the list cap
together, keeping approximately the same capacity per input
up to integer rounding. These are offline stress tests.
Sampling precedes expiry, replacement and cell assignment,
so the fraction of entries that survive can change even with
proportional budgets.

We repeat the test using all one million sampled inputs. The extra
920,321 records compete for space but contribute no labels to
scoring. We freeze DSSM seed 42 for both policies and both loads.
The smaller experiment in Table~\ref{tab:density} uses six slots
instead of the five in Table~\ref{tab:all}. The larger uses 70.
The global budget is the smaller of the two hourly survivor counts.
These runs omit serving filters, vector retrieval and request
frequencies.

\paragraph{Input and publication timestamps.}
An input update records an opportunity to regenerate a list.
Only publication of its output can replace an existing batch
under the replacement rule. In the replay we vary the expiry rule
while keeping the simulated delay fixed.

\subsection{Displacement in a Shared Index}
\label{app:displacement}
\begin{table}[!ht]
\centering\small
\caption{\textbf{Displacement across one million inputs.}
Changes in click recall (pp) relative to DSSM. Test uses
335,090 video-hours, Other uses 3,869,234. Offset is the
fraction of the test gain lost elsewhere. Pooled weights every
video-hour equally. Wait is in hours.}
\label{tab:bulk}
\setlength{\tabcolsep}{1.5pt}
\begin{tabular*}{\columnwidth}{@{\extracolsep{\fill}}rrrrrr@{}}
\toprule
\rowcolor{tableHeader}Cap & Wait & Test & Other & Offset & Pooled\\
\midrule
5 & 0 & $+0.192$ & $-0.0118$ & 71\% & \gain{0.0044}\\
5 & 2 & $+0.120$ & $-0.0089$ & 85\% & \gain{0.0014}\\
\midrule
70 & 0 & $+0.417$ & $-0.0111$ & 31\% & \gain{0.0230}\\
\rowcolor{methodHighlight}70 & 2 & $+0.339$ & $-0.0125$ & 43\% & \gain{0.0155}\\
\bottomrule
\end{tabular*}
\end{table}

Table~\ref{tab:bulk} extends the evaluation to both pools of
videos. The background uses DSSM seed 42 in both arms.
We average over three tower seeds for the test videos.
For each video we keep the latest sampled input in the past
24 hours. In the delayed comparison the tower serves a test
video until its input is two hours old. An update restarts
the wait. We sort by input time, predicted rank and video ID.
After the cell cap we match list lengths in each cell and
hour without a separate global trim.

Let $n_T,n_B$ count video-hours with clicks in the test and
background pools and let $\Delta R_T,\Delta R_B$ denote
their mean recall changes. We measure the fraction of the
test gain offset by background losses as
\[
  \mathrm{Offset} = -\frac{n_B\Delta R_B}{n_T\Delta R_T}.
\]
With immediate indexing
at cap five, summed recall rises by 642 in the test pool and
falls by 456 in the background pool. Pooled recall rises by
only $0.0044$ percentage points. With a two-hour delay at
the same cap the pooled interval nearly touches zero
($[0.00002,0.00278]$ pp). Paired 95\% intervals cluster by
video, holding models and competition fixed.

\paragraph{Protecting background positions.}
In each DSSM list, fill test positions with the top distinct
Base predictions for test videos, then backfill from the original
test entries in order. A single offer $t_3$ changes
$[b_1,t_1,b_2,t_2]$ to $[b_1,t_3,b_2,t_1]$. List lengths and
background ranks $b_i$ stay fixed before filtering and ranking.
After a two-hour wait, test click recall changes by $+0.066$ pp
($[0.034,0.098]$) at cap 70 and $-0.007$ pp
($[-0.021,0.008]$) at cap five relative to intact DSSM.
We developed and tested this rule on the same replay sample.

\paragraph{Use of generative tools.}
OpenAI Codex assisted with writing, LaTeX, analysis scripts
including the fixed-storage replay, and simulated reviews.
Replay combines logged interactions with offline predictions,
including new inference on archived inputs. Online results
come from production reports.

\end{document}